\documentclass[pra,aps,twocolumn,10pt,floatfix,superscriptaddress,nofootinbib,longbibliography]{revtex4-2}
\usepackage{amsmath,amssymb}  \usepackage{txfonts}  \usepackage{txfontsb}  \usepackage{graphicx}  \usepackage{dcolumn}  \usepackage{bm,bbm}  \usepackage{epsfig}  \usepackage{indentfirst}  \usepackage{psfrag}  \usepackage{xcolor}  \usepackage[T1]{fontenc}  \usepackage{microtype}  \usepackage{comment}
\usepackage[colorlinks,linkcolor=blue!75!black!85!yellow,citecolor=blue!75!black!85!yellow,urlcolor=blue!75!black!85!yellow]{hyperref}

\def\ii{{\rm i}}  \def\ee{{\rm e}}
\def\me{m_{\rm e}}  
  
\def\Ab{{\bf A}}    \def\Bb{{\bf B}}    \def\Eb{{\bf E}}                                    \def\Rb{{\bf R}}  \def\rb{{\bf r}}      
\def\kpar{k_\parallel}   
  \def\eps{\epsilon} 
\def\Hh{\hat{\mathcal{H}}}    
\def\ah{\hat{a}}  \def\bh{\hat{b}}  \def\ahd{\ah^{\dagger}} \def\bhd{\bh^{\dagger}}
  \def\Sh{\hat{\mathcal{S}}} 
        
\def\Uh{\hat{\mathcal{U}}}  \def\Wh{\hat{\mathcal{W}}}  \def\Dh{\hat{\mathcal D}}  \def\Kh{\hat{\mathcal K}}  \def\Pih{\hat{\Pi}}  \def\sh{\hat{s}}  \def\zh{\hat{z}}  \def\nh{\hat{n}}  \def\Nh{\hat{N}}  \def\rhoe{\hat{\rho}_{\rm e}}  \def\rhol{\hat{\rho}}  \def\thg{\theta_{\rm g}}
\def\Rh{\hat{\mathcal R}}  \def\Oh{\hat{\mathcal O}}  \def\Th{\hat{\mathcal T}}  \def\qh{\hat{q}}  \def\Ec{E}  \def\nv{{\bf n}}  \def\Lint{L_{\rm int}}  \def\EDC{E_{\rm DC}}  \def\xe{x_{\rm e}}

\begin{document}

\title{Deterministic generation of quantum light by single free electrons}

\author{Andrea~Alessandrini}
\affiliation{ICFO--Institut de Ciencies Fotoniques, The Barcelona Institute of Science and Technology, 08860 Castelldefels (Barcelona), Spain}

\author{Cruz~I.~Velasco}
\affiliation{ICFO--Institut de Ciencies Fotoniques, The Barcelona Institute of Science and Technology, 08860 Castelldefels (Barcelona), Spain}

\author{Valerio~Di~Giulio}
\affiliation{Catalan Institute of Nanoscience and Nanotechnology (ICN2), CSIC and BIST, Campus UAB, Bellaterra, 08193, Barcelona, Catalonia, Spain}

\author{Hao~Jeng}
\affiliation{Department of Ultrafast Dynamics, Max Planck Institute for Multidisciplinary Sciences, G\"ottingen, Germany}
\affiliation{4th Physical Institute, University of G\"ottingen, G\"ottingen, Germany}

\author{F.~Javier~Garc\'{\i}a~de~Abajo}
\email{javier.garciadeabajo@nanophotonics.es}
\affiliation{ICFO--Institut de Ciencies Fotoniques, The Barcelona Institute of Science and Technology, 08860 Castelldefels (Barcelona), Spain}
\affiliation{ICREA--Instituci\'o Catalana de Recerca i Estudis Avan\c{c}ats, Passeig Llu\'{\i}s Companys 23, 08010 Barcelona, Spain}

\begin{abstract}
The generation of designated multiphoton states of light on demand holds great potential for quantum sensing, metrology, and information processing. However, the weak optical nonlinearity of conventional materials limits the efficiency of their generation. Here, we propose a scheme for the deterministic generation of multiphoton quantum light that exploits the effective optical nonlinearity provided by the intrinsic dispersion of free electrons. Specifically, by combining successive interactions of a single electron with one or two optical waveguides under conditions of matched electron and light propagation times between interaction regions, we predict five-photon Fock and NOON states with fidelities of 99.8\% and 93\%, respectively, in the single-mode limit. We further examine the feasibility of our approach in realistic dielectric waveguides, including the effect of coupling to undesired optical modes. Our approach does not require external illumination, pre-shaping of the incident electron wave function, or post-selection of the inelastically scattered electrons, thus opening the possibility of generating such states at high rates in laser-free configurations using sub-nanoampere electron beams.

\end{abstract}

\date{\today}
\maketitle

\section{Introduction}\label{introduction}

Multiphoton states of light underpin a wide range of photonic quantum technologies \cite{WSL2020}. In particular, Fock states of a well-defined photon number $N$ are central to quantum optics, while their two-mode NOON superpositions $(|N,0\rangle+|0,N\rangle)/\sqrt{2}$ enable phase estimation approaching the Heisenberg limit through the $N$-fold increase in the accumulated relative phase compared with single-photon states \cite{D2008,GLM2011}.

The weak optical nonlinearity of conventional materials complicates the generation of these states on demand at optical frequencies \cite{CVL2014}. Consequently, the generation of multiphoton Fock and NOON states generally relies on heralding or post-selection \cite{AAS2010,TBH2019}, with success probabilities that decrease rapidly with photon number. While single photons and even sequences of entangled photons can be generated on demand by quantum emitters \cite{SSW2017,CSK2023}, their combination to produce single-mode Fock or two-mode NOON states generally relies on probabilistic schemes, although alternative schemes have been proposed based on waveguide quantum electrodynamics \cite{GPC2015,XLW2024}. In contrast, at microwave frequencies, interaction with Rydberg atoms has enabled the generation of designated Fock states \cite{VBW2000,BVW2001}, while control over microwave quantum states has been achieved by combining displacements with selective number-dependent arbitrary phase (SNAP) gates in superconducting circuits \cite{HVH2015,KAS2015,KKS2022}. Along these lines, the combination of displacements and Kerr nonlinearities has recently been proposed to generate high-photon-number Fock states \cite{MPS2026,LCH2026}. Despite recent proposals to generate designated Fock states in nonlinear optical cavities \cite{ZWT2025}, a similar level of control over propagating optical photons remains a major challenge.

Free electrons offer a radically different approach to the generation of quantum light \cite{RKK2025,proc058,LZL2026}. Upon interaction of a monochromatic electron with an initially unpopulated optical mode of frequency $\omega_0$, the electron and light evolve into an entangled state comprising electron energy components separated by $\hbar\omega_0$ and correlated with the number of generated photons \cite{K2019,paper339}. Entanglement between free electrons and photons has been experimentally demonstrated in different degrees of freedom \cite{HJS2025,PBB2025}, while the correlation between the electron energy and the number of generated photons has been proposed for single-photon generation \cite{paper180} and experimentally demonstrated through electron--photon coincidences \cite{FHA2022}, with two-photon coincidences also observed upon selection of electrons that have lost two energy quanta \cite{AHF2025}. These ideas have been extended to the generation of designated Fock states \cite{HRN2021,HEK2023}, entangled photonic states \cite{BRG2022,paper430,paper455}, and more general nonclassical states using suitably shaped electrons \cite{DBG2023,DHR2025}. In particular, electron dispersion has recently been exploited to generate nonclassical light by combining electron wave function shaping with post-selection of the inelastically scattered electrons \cite{ZZP2026}.

In the nonrecoil approximation, the interaction of a monochromatic electron with an initially unpopulated optical mode yields Poissonian photon statistics \cite{K2019,paper339,paper402,DHR2025}. Upon tracing out the entangled electron, the optical density matrix is diagonal in the Fock basis and describes a phase-averaged coherent state. Nonclassical states of light can nevertheless be obtained by post-selecting the final electron energy, although this renders state generation probabilistic and generally requires both the incident electron energy width and the spectrometer resolution to be well below $\hbar\omega_0$. Deterministic generation of individual polaritons has been proposed through free-electron interaction with nonlinear optical cavities \cite{KTY2024}. Alternatively, electron recoil within the interaction region is predicted to enable the deterministic generation of single photons and photon pairs by slow electrons \cite{KF2023,KRR2024,SRC2026}, as well as nonclassical lasing and the generation of high-fidelity multiphoton Fock states upon interaction of successive low-energy electrons with an optical cavity \cite{ZWZ2026}. Now, the question arises whether the effect of recoil, which is generally small upon interaction of swift electrons with light, can accumulate during free-space electron propagation to provide a sufficiently large effective optical nonlinearity to enable deterministic generation of multiphoton states.

Here, we show that free-electron dispersion can be exploited to deterministically generate designated multiphoton states of light through successive interactions of a single electron with one or two optical waveguides. To understand this effect, we note that interaction with an initially unpopulated optical mode yields an electron--photon wave function in which the electron energy is correlated with the photon number. Different electron energy components propagate with different velocities, accumulating phases that depend nonlinearly on the photon number and affect subsequent interactions with the same mode. In order for the electron to interact repeatedly with the same propagating optical mode, the propagation times of the electron and the light between consecutive interaction regions need to be matched. The resulting effective Kerr nonlinearity allows us to generate high-photon-number Fock states with nearly unit fidelity by optimizing the coupling coefficients and propagation distances. Likewise, interaction with two waveguides enables the deterministic generation of multiphoton NOON states. Neither pre-shaping of the incident electron wave function nor post-selection of the inelastically scattered electrons is required. The proposed configurations operate without external illumination or synchronization with a light source, while the electron flux attainable with sub-nanoampere beams opens the possibility of generating such states at high rates.

\section{Results}\label{Results}

\subsection{Engineering optical nonlinearities through free-electron dispersion}\label{sec_kerr}

\begin{figure*}[tbp]\centering\includegraphics[width=1\textwidth]{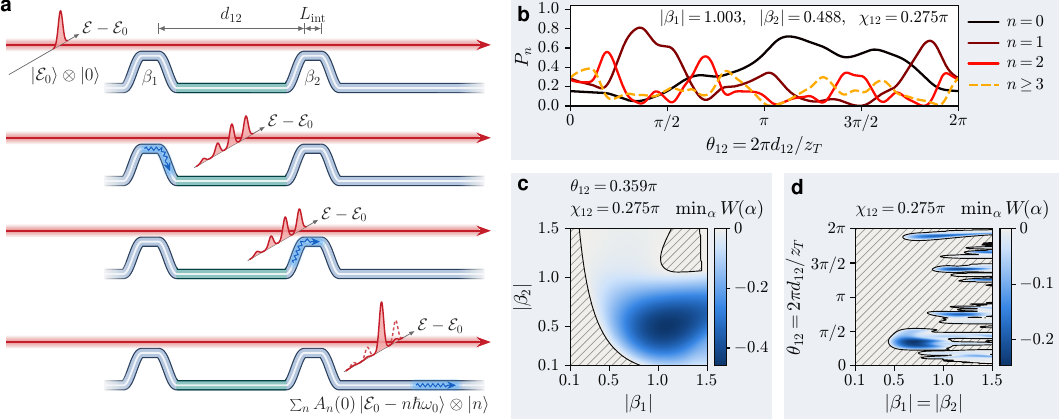}
\caption{\textbf{Generation of nonclassical light through two successive interactions with a single free electron.} \textbf{a}, A monochromatic electron of kinetic energy $\mathcal{E}_0$ interacts with an optical mode of frequency $\omega_0$ initially in its ground state at two interaction regions of length $L_{\rm int}$ separated by a distance $d_{12}\gg L_{\rm int}$ and characterized by electron--light coupling coefficients $\beta_1$ and $\beta_2$, respectively. The connecting waveguide is designed to match the propagation times of the electron and the light between interaction regions. Red peaks represent the electron energy distribution at $\mathcal{E}_0-n\hbar\omega_0$, with intensities proportional to the probabilities $P_n$ of generating $n$ photons. These probabilities follow a Poisson distribution after the first interaction, while subsequent electron propagation over $d_{12}$ imparts a phase $-\theta_{12}n^2$ in each electron--photon wave function component, with $\theta_{12}=2\pi d_{12}/z_T$, where $z_T$ is the electron Talbot distance. This phase plays the role of an effective Kerr phase for the light, thus affecting the interference between different photon-emission pathways upon interaction in the second region. The resulting electron--photon state $\sum_{n\geq 0}A_n(0)|\mathcal{E}_0-n\hbar\omega_0\rangle\otimes|n\rangle$ reduces to a mixture of Fock states $\sum_{n\geq 0}P_n|n\rangle\langle n|$ upon tracing out the electron, with $P_n=|A_n(0)|^2$. In \textbf{a}, we illustrate the configuration optimized to yield the single-photon probability $P_1\approx0.81$ (see parameters in \textbf{b}). Dashed curves indicate the electron energy distribution before the second interaction. \textbf{b}, Probabilities $P_n$ as a function of the propagation phase $\theta_{12}$ for the values of $|\beta_1|$, $|\beta_2|$, and $\chi_{12}=\arg\{\beta_2\}-\arg\{\beta_1\}$ indicated by labels and optimized to maximize $P_1$ at $\theta_{12}=0.359\,\pi$. Values of $P_1$ and $P_2$ exceeding the respective upper bounds $n^n\ee^{-n}/n!$ ($n=1,2$) for classical light are obtained at intermediate distances, while Poissonian statistics are recovered for $\theta_{12}$ equal to a multiple of $\pi$. \textbf{c}, Minimum of the Wigner function $W(\alpha)$ of the guided light (see Sec.~\ref{methods}), where $\alpha$ is a dimensionless complex variable parametrizing the phase space of the optical mode, as a function of the coupling coefficients $|\beta_1|$ and $|\beta_2|$ for fixed values of $\theta_{12}$ and $\chi_{12}$ (see labels). Negative values (blue regions) cannot be obtained through a single electron--light interaction within the nonrecoil approximation for monochromatic electrons and an initially unpopulated optical mode. In the hatched regions, the Wigner function is positive or zero for all values of $\alpha$. \textbf{d}, Same as \textbf{c}, but as a function of $\theta_{12}$ and the coupling coefficients under the condition $|\beta_1|=|\beta_2|$, with $\chi_{12}$ maintained at the same value as in \textbf{c}.}
\label{Fig1}
\end{figure*}

We consider a swift free electron propagating in vacuum with velocity $v$ [kinetic energy $\mathcal{E}_0=\me c^2(\gamma-1)$, where $\me$ is the electron mass and $\gamma=1/\sqrt{1-(v/c)^2}$ is the relativistic Lorentz factor] and interacting with an optical mode of frequency $\omega_0$ supported by a waveguide and initially prepared in the ground state. The electron couples to the same optical mode at $M$ spatially separated regions (see Fig.~\ref{Fig1}a for $M=2$). We assume phase matching between the electron and the guided light within each interaction region \cite{DNS2020,HRF2021}, as well as matching of their propagation times between consecutive regions to ensure that the electron interacts repeatedly with the same optical wavepacket (see Appendices~\ref{app_length} and \ref{app_branches}). Within the nonrecoil approximation, interaction in region $m=1,\cdots,M$ is described, up to an immaterial phase (see Appendix~\ref{app_region}), by the operator $\Uh(\beta_m)=\exp\{\beta^*_m\bh\ahd-\beta_m\bhd\ah\}$, where $\ah$ annihilates a photon in the guided mode, and $\bh$ reduces the electron energy by $\hbar\omega_0$. The coupling coefficient $\beta_m$ is proportional to the Fourier component of the electric field associated with a single photon in the guided mode, evaluated along the electron trajectory at a longitudinal wave vector $\omega_0/v$ \cite{paper371} [see Eq.~(\ref{eq_Ub}) in Sec.~\ref{methods}]. Free electron propagation between regions $m$ and $m+1$, separated by a center-to-center distance $d_{m,m+1}$ much longer than the interaction length $L_{\rm int}$, introduces a phase quadratic in the electron energy offset relative to $\mathcal{E}_0$, described by the operator $\Wh(\theta_m)=\ee^{-\ii\theta_m\sh^2}$, where $\sh$ acts on the electron energy eigenstates $|s\rangle$ as $\sh|s\rangle=s|s\rangle$, with $s$ denoting the electron energy offset relative to $\mathcal{E}_0$ in units of $\hbar\omega_0$, and
\begin{align}\label{eq_theta}
\theta_m=\frac{2\pi d_{m,m+1}}{z_T},\qquad z_T=\frac{4\pi\me\gamma^3v^3}{\hbar\omega_0^2}.
\end{align}
Here, $z_T$ is the so-called Talbot distance \cite{paper360}. The quadratic phase in $\Wh(\theta_m)$, referred to a frame moving with the unperturbed electron velocity $v$, accounts for the different propagation velocities of electron energy components due to the curvature of the electron dispersion relation. Combining these elements and dismissing overall phases, we obtain the scattering operator
\begin{align}\label{eq_S}
\Sh=\Uh(\beta_M)\,\Wh(\theta_{M-1})\,\Uh(\beta_{M-1})\cdots\Wh(\theta_1)\,\Uh(\beta_1)
\end{align}
describing the evolution of the electron--photon state across the structure.

\begin{figure}\centering\includegraphics[width=1\columnwidth]{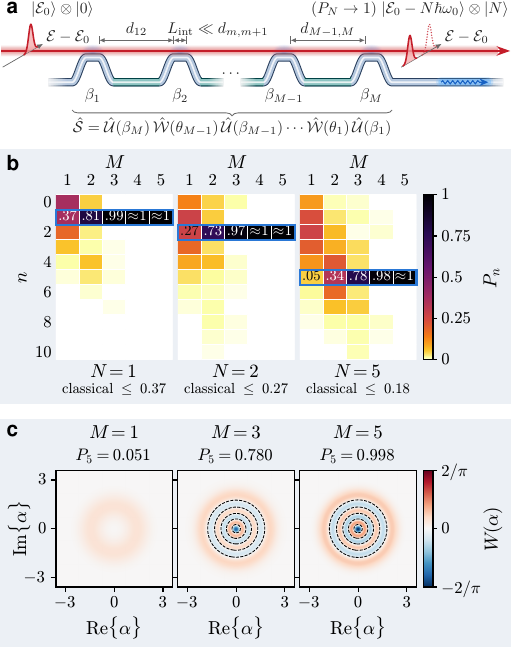}
\caption{\textbf{Deterministic generation of multiphoton Fock states through multiple electron--light interactions.} \textbf{a}, A monochromatic electron of kinetic energy $\mathcal{E}_0$ interacts with an initially unpopulated optical mode at $M$ spatially separated regions of a waveguide, characterized by electron--light coupling coefficients $\beta_1,\cdots,\beta_M$ and separated by distances $d_{m,m+1}$. We optimize the evolution of the combined electron--photon state, described by the operator $\Sh$ (see main text), by adjusting the coupling coefficients and propagation distances to maximize the probability $P_N$ of generating $N$ photons in the guided mode. In the $P_N\to1$ limit, the electron and the light emerge in the factorized state $|\mathcal{E}_0-N\hbar\omega_0\rangle\otimes|N\rangle$, as illustrated. \textbf{b}, Probabilities $P_n$ of generating $n$ photons upon optimization of $P_N$ for $N=1$, 2, and 5 (see lower labels) as a function of the number $M$ of interaction regions. Labels in the outlined rows give $P_N$, while the classical upper bounds $N^N\ee^{-N}/N!$ are indicated below the maps. The latter are attained for a single interaction with $|\beta_1|=\sqrt{N}$, which exceeds the maximum coupling strength considered here ($|\beta_m|\leq1.5$) for $N=5$. \textbf{c}, Wigner function $W(\alpha)$ corresponding to optimization of $P_5$ for $M=1$, 3, and 5 interaction regions (see upper labels). Dashed curves delimit regions of negative Wigner function. In both \textbf{b} and \textbf{c}, we restrict $|\beta_m|\leq1.5$.}
\label{Fig2}
\end{figure}

\begin{figure*}[tbp]\centering\includegraphics[width=1\textwidth]{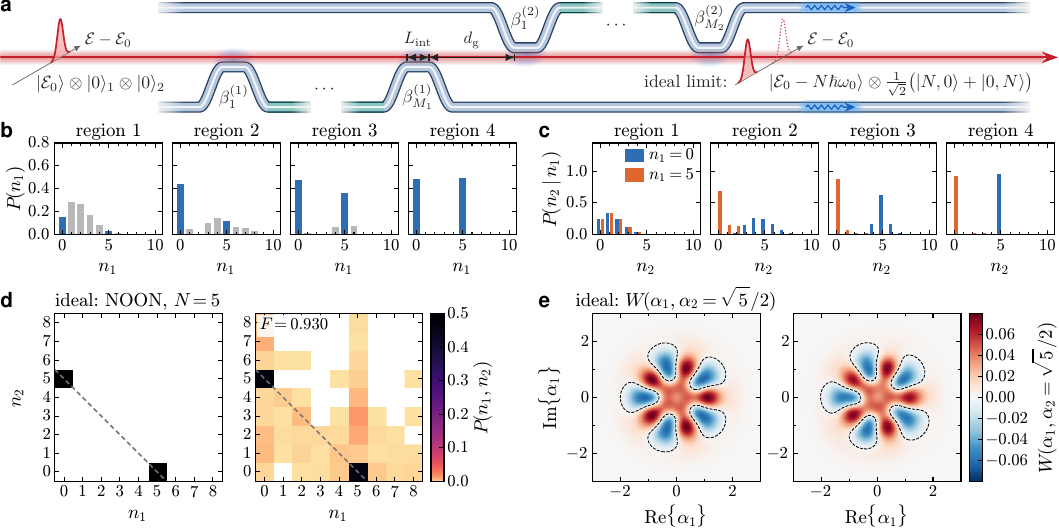}
\caption{\textbf{Deterministic generation of multiphoton NOON states.} \textbf{a}, A monochromatic electron of kinetic energy $\mathcal{E}_0$ interacts sequentially with two initially unpopulated guided modes of the same frequency $\omega_0$. The electron first interacts with one of the modes at $M_1$ regions, characterized by coupling coefficients $\beta^{(1)}_1,\cdots,\beta^{(1)}_{M_1}$, and subsequently with the second mode at $M_2$ regions, with coupling coefficients $\beta^{(2)}_1,\cdots,\beta^{(2)}_{M_2}$. The interaction with the second mode depends on the electron energy loss in the first. By adjusting the interaction parameters, the combined electron--photon state approaches the factorized form $|\mathcal{E}_0-N\hbar\omega_0\rangle\otimes(|N,0\rangle+|0,N\rangle)/\sqrt2$. \textbf{b}, Probability $P(n_1)$ for generating $n_1$ photons in the first waveguide after each of its four interaction regions. The probabilities for generating zero and five photons are highlighted in blue. \textbf{c}, Probability $P(n_2|n_1)$ for generating $n_2$ photons in the second waveguide after interaction at each of its four interaction regions, conditioned on the number $n_1$ of photons generated in the first waveguide. Results are shown for the electron--photon wave function components with $n_1=0$ (blue) and $n_1=5$ (orange), with $M_1=M_2=4$ and no intermediate measurement. \textbf{d}, Joint photon-number distributions $P(n_1,n_2)$ of the ideal five-photon NOON state (left) and the state of light generated in the configuration considered in \textbf{b} and \textbf{c} (right). The dashed line indicates the condition $n_1+n_2=N$. \textbf{e}, Two-mode Wigner functions $W(\alpha_1,\alpha_2)$ of the two states in \textbf{d}, evaluated at $\alpha_2=\sqrt5/2$ (see Sec.~\ref{methods}), where $\alpha_1$ and $\alpha_2$ are the complex variables parametrizing the phase spaces of the respective optical modes. Dashed curves delimit regions of negative Wigner function. The fidelity of the generated NOON state is $F\approx0.930$. We impose $|\beta^{(\nu)}_m|\leq1.5$ ($\nu=1,2$).}
\label{Fig3}
\end{figure*}

Energy conservation correlates the electron energy with the number of generated photons. Consequently, starting with a monochromatic electron of kinetic energy $\mathcal{E}_0+s\hbar\omega_0$, the final electron--photon state reads (see Appendix~\ref{app_amplitudes})
\begin{align}\label{eq_joint}
\Sh\,|s\rangle\otimes|0\rangle=\sum_{n\ge0}A_n(s)\,|s-n\rangle\otimes|n\rangle,
\end{align}
where $A_n(s)$ is the amplitude for generating $n$ photons in the optical mode. Within the subspace of electron--photon states $|s-n\rangle\otimes|n\rangle$ accessible from the incident state $|s\rangle\otimes|0\rangle$, the electron--light interaction operator $\Uh(\beta_m)$ reduces to the displacement operator $\Dh(\beta_m^*)$ of a quantum harmonic oscillator, with $\Dh(\alpha)=\ee^{\alpha\ahd-\alpha^*\ah}$, whereas free electron propagation introduces a phase that depends quadratically on the photon number $n$. Writing $\beta_m=|\beta_m|\ee^{\ii\varphi_m}$, we obtain the amplitudes (see derivation in Appendix~\ref{app_amplitudes})
\begin{align}\label{eq_An}
A_n(s)=&\;\ee^{-\ii\Theta s^2}\,\ee^{-\ii\varphi_Mn}
\\\nonumber
&\times\,\langle n|\Dh(|\beta_M|)\,\Kh_{M-1}(s)\cdots\Dh(|\beta_2|)\,\Kh_1(s)\,\Dh(|\beta_1|)|0\rangle.
\end{align}
Here, $\Theta=\sum_{m=1}^{M-1}\theta_m$ and we have introduced the Ramsey phases $\chi_m=\varphi_{m+1}-\varphi_m$ associated with consecutive interactions \cite{EFS2016}. We further define $\Kh_m(s)=\Kh(\theta_m,\chi_m+2\theta_ms)$, expressed in terms of the Kerr-nonlinearity operator \cite{KRR2024}
\begin{align}\label{eq_Kerr}
\Kh(\theta,\xi)=\ee^{\ii\xi\nh-\ii\theta\nh^2},
\end{align}
where $\nh=\ahd\ah$ is the photon-number operator, while $\xi$ and $\theta$ determine the linear and quadratic phases in the photon number, respectively. The Kerr nonlinearity in Eq.~(\ref{eq_Kerr}) originates in the propagation phase $\ee^{-\ii\theta_m(s-n)^2}$ acquired by the electron energy component $\mathcal{E}_0+(s-n)\hbar\omega_0$ correlated with $n$ photons in the guided mode. Apart from an overall phase and a phase proportional to $n$ (the latter also containing the Ramsey phase associated with consecutive interactions), the electron dispersion introduces a phase proportional to $n^2$. We remark that these phases are imprinted on the combined electron--photon wave function and, although not directly reflected in the optical density matrix, they affect the interference between pathways leading to the same final photon number upon subsequent interaction with the same mode. The evolution within this electron--photon subspace is thus equivalent to a sequence of displacements and Kerr nonlinearities, analogous to schemes for quantum-state engineering based on displacements and photon-number-dependent phase shifts \cite{HVH2015,KAS2015,MPS2026,LCH2026}, but without requiring any nonlinear material. Since an overall rotation of the phase of the optical mode does not affect the photon-number distribution, $3M-2$ independent real parameters ($M$ coupling strengths $|\beta_m|$, $M-1$ Ramsey phases $\chi_m$, and $M-1$ dispersive phases $\theta_m$) can in principle be adjusted to control the generated light.

Tracing out the electron in Eq.~(\ref{eq_joint}) yields the optical density matrix $\rhol$. For a monochromatic electron of energy $\mathcal{E}_0$ (i.e., $s=0$), the orthogonality of the scattered electron states gives
\begin{align}\label{eq_rho_mono}
\rhol= \sum_{n\ge 0}P_n\,|n\rangle\langle n|,\qquad P_n=|A_n(0)|^2.
\end{align}
Although the optical density matrix lacks coherence between different Fock components, their populations depend on interference between electron--photon scattering pathways, as determined by Eq.~(\ref{eq_An}). For a single interaction ($M=1$), Eq.~(\ref{eq_An}) reduces to the well-known Poisson distribution $P_n=\ee^{-|\beta_1|^2}|\beta_1|^{2n}/n!$ \cite{paper402,DHR2025}, whereas we find substantial departures for $M>1$, as we show below.

\subsection{Generation of nonclassical light through two electron--light interactions}\label{sec_double}

We first consider the interaction of a monochromatic electron with an initially unpopulated optical mode at two regions of a waveguide, as illustrated in Fig.~\ref{Fig1}a. After the first interaction, the electron--photon wave function comprises components with $k$ emitted photons, whose populations follow a Poisson distribution. Upon propagation over the distance $d_{12}$, each component acquires a phase $-\theta_{12}k^2$ due to electron dispersion, where we use $\theta_{12}\equiv\theta_1$ and $\chi_{12}\equiv\chi_1$ for the dispersive and Ramsey phases, respectively. For $\theta_{12}$ equal to an integer multiple of $\pi$, we have $\ee^{-\ii\theta_{12}k^2}=\ee^{-\ii\theta_{12}k}$, so the propagation phase reduces to an optical phase rotation. The two displacement operators can then be combined, up to an overall phase, into a single displacement operator of argument $\beta_1^*\ee^{-\ii\theta_{12}}+\beta_2^*$, again yielding Poissonian photon statistics (see Fig.~\ref{Fig1}b). For classical light (i.e., a statistical mixture of coherent states), the probability of finding a designated number $n\geq1$ of photons in an optical mode cannot exceed $n^n\ee^{-n}/n!$, which is attained for coherent light with an average photon population $n$ \cite{RL2009}. In contrast, for intermediate values of $\theta_{12}$, the probability of generating a designated number of photons can be substantially increased at the expense of the remaining photon-number probabilities. In particular, optimizing the coupling coefficients and propagation distance (see parameters in the caption of Fig.~\ref{Fig1}) yields a single-photon probability $P_1\approx0.81$ [Fig.~\ref{Fig1}b], well above the maximum value $1/{\rm e}\approx0.37$ attainable with classical light. Likewise, for the same values of $\beta_1$ and $\beta_2$, but a different propagation distance, we find a two-photon probability $P_2\approx0.56$, well above the classical bound of $\approx0.27$. The quantum nature of the generated light is also revealed by negative values of the Wigner function $W(\alpha)$ over an extended range of coupling coefficients and propagation distances (Fig.~\ref{Fig1}c,d), where $\alpha$ is a dimensionless complex variable parametrizing the phase space of the optical mode (see Sec.~\ref{methods}). In contrast, negative values of the Wigner function are not attainable upon a single interaction within the nonrecoil approximation of a monochromatic electron with an initially unpopulated mode, which yields a phase-averaged coherent state. The emergence of nonclassical light in Fig.~\ref{Fig1} thus directly reveals the role of electron dispersion in the interference between consecutive electron--light interactions.

\subsection{Deterministic generation of multiphoton Fock states}\label{sec_fock}

Increasing the number of electron--light interactions beyond those considered in Fig.~\ref{Fig1} provides additional degrees of freedom to control the photon statistics and, in particular, to maximize the probability of generating a designated number of photons. In Fig.~\ref{Fig2}, we consider an electron interacting with the same optical mode at $M$ spatially separated regions of a waveguide [Fig.~\ref{Fig2}a]. Upon optimizing the coupling coefficients and propagation distances, we find that the probability $P_N$ of generating $N$ photons increases substantially with $M$ (Fig.~\ref{Fig2}b for $N=1$, 2, and 5). Remarkably, for coupling strengths of the order of unity ($|\beta_m|\leq1.5$), five interaction regions suffice to generate five photons with $P_5\approx0.998$. The parameters of the configurations considered in Fig.~\ref{Fig2} are given in Table~\ref{tab_fock_params}. As $P_N$ approaches unity, the combined electron--photon wave function in Eq.~(\ref{eq_joint}) approaches the factorized form $|{-N}\rangle\otimes|N\rangle$, so that the electron and light become nearly disentangled despite the entanglement established during the interaction. We refer throughout this work to the generation of light without electron post-selection as deterministic, while using the fidelity to quantify the departure from the designated state.

Figure~\ref{Fig2}c illustrates through the Wigner function how the generated optical state gets closer to the designated Fock state as we increase $M$ upon optimizing $P_5$ for $M=1$, 3, and 5, revealing pronounced oscillations between positive and negative values of $W(\alpha)$ like those characteristic of the designated Fock state $|5\rangle$ with increasing $M$. The rotational symmetry of $W(\alpha)$ reflects the lack of coherence between different Fock components in the optical density matrix.

We next examine the effect of a finite incident electron energy spread. According to Eq.~(\ref{eq_An}), neglecting variations in the coupling coefficients and dispersive phases $\theta_m$ with electron energy, an energy offset from $\mathcal{E}_0$ of $s\hbar\omega_0$ introduces, apart from an overall phase, a change in the Ramsey phases $\chi_m$ by $2\theta_ms$. For a given number $n$ of generated photons, different incident energies correspond to different final electron energies, so their contributions add incoherently upon tracing out the electron. Consequently, we find $P_n=\int ds\,p_0(s)\,|A_n(s)|^2$, where $p_0(s)$ is the distribution of the dimensionless incident energy offset $s$, normalized as $\int ds\,p_0(s)=1$ (see Appendix~\ref{app_energyform}).

For illustration, we consider a Gaussian distribution $p_0(s)=\ee^{-s^2/2\sigma^2}/(\sqrt{2\pi}\,\sigma)$ with a standard deviation in electron energy $\sigma\hbar\omega_0=40$\,meV (e.g., $\sigma=0.05$ for a photon energy $\hbar\omega_0=0.8$\,eV), corresponding to an electron energy width (full width at half maximum) of $\approx94$\,meV. Although this considerably exceeds the few-meV energy resolutions demonstrated in state-of-the-art monochromated electron microscopes \cite{KLD2014,KDH2019}, we obtain $P_5\approx0.969$ and 0.983 for $M=4$ and 5, respectively, using the parameters optimized for monochromatic electrons (see Appendix~\ref{app_trace} and Table~\ref{tab_fock_params}).

The above results are obtained within the single-mode approximation. For a continuum of optical modes, the incoherent sum over incident electron energies still yields the total photon-number probabilities, whereas optical spectral coherence depends on the coherence between different incident electron energies (see Appendices~\ref{app_mm_light} and \ref{app_mm_fock}).

We remark that, because the optical density matrix is diagonal in the Fock basis for monochromatic incident electrons, their arrival time relative to an external reference does not affect the photon statistics. Neither optical modulation of the incident electrons nor synchronization with an external light source is required.

\subsection{Deterministic generation of multiphoton NOON states}\label{sec_two}

Interaction with several waveguides allows us to extend the above considerations to entangled states of light shared among different optical modes. For simplicity, we consider two waveguides supporting mutually uncoupled optical modes of the same frequency $\omega_0$, both initially unpopulated. Upon interaction of a monochromatic electron of kinetic energy $\mathcal{E}_0+s\hbar\omega_0$ with both waveguides, energy conservation yields the final electron--photon state
\begin{align}\label{eq_joint_two}
\Sh\,|s\rangle\otimes|0,0\rangle=\sum_{n_1,n_2\geq0}\psi_s(n_1,n_2)\,|s-n_1-n_2\rangle\otimes|n_1,n_2\rangle,
\end{align}
where $\psi_s(n_1,n_2)$ is the amplitude for generating $n_1$ and $n_2$ photons in the first and second waveguides, respectively (see Appendix~\ref{app_two_ladder}). Unlike the single-mode configuration, tracing out the electron now preserves coherence between Fock components with the same total photon number distributed differently between the waveguides. In particular, this applies to the two components $|N,0\rangle$ and $|0,N\rangle$ of a NOON state, both of which leave the electron in the same energy state within the adopted description.

In the configuration considered in Fig.~\ref{Fig3}a, the electron first interacts with an optical mode at $M_1$ regions of one waveguide and subsequently with a second optical mode at $M_2$ regions of another waveguide. We denote the corresponding electron--light coupling coefficients as $\beta^{(1)}_m$ and $\beta^{(2)}_m$, respectively, while the facing edges of the last interaction region of the first waveguide and the first region of the second waveguide are separated by a distance $d_{\rm g}$ associated with a dispersive phase $\thg=2\pi d_{\rm g}/z_T$. Using the single-waveguide coefficients $A_n(s)$, we obtain the coefficients in Eq.~(\ref{eq_joint_two}) as (see Appendix~\ref{app_seq})
\begin{align}\label{eq_seq}
\psi_s(n_1,n_2)=A^{(1)}_{n_1}(s)\,\ee^{-\ii\thg(s-n_1)^2}\,A^{(2)}_{n_2}(s-n_1),
\end{align}
where $A^{(\nu)}_n(s)$ denotes the amplitude for generating $n$ photons in waveguide $\nu=1,2$ by an incident electron of energy $\mathcal{E}_0+s\hbar\omega_0$, obtained from Eq.~(\ref{eq_An}) using the parameters of that waveguide. The formalism in Sec.~\ref{methods} also applies to configurations in which the electron interacts alternately or simultaneously with the two modes. In the sequential configuration of Fig.~\ref{Fig3}a, we exploit the energy loss experienced by the electron in the first waveguide to control its subsequent interaction with the second one. Coherence between Fock components of the same total photon number does not by itself imply entanglement between the two optical modes. Indeed, in the absence of electron dispersion, tracing out the electron leaves the light in a statistical mixture of products of coherent states (see Appendix~\ref{app_two_ladder}). In contrast, electron dispersion enables optical entanglement without electron post-selection. In Fig.~\ref{Fig3}a, this possibility is exploited through the dependence of the amplitude $A^{(2)}_{n_2}(s-n_1)$ on the number of photons $n_1$ generated in the first waveguide. The electron energy loss in the first waveguide affects the relative phases accumulated between consecutive interaction regions in the second [see Eq.~(\ref{eq_An})]. In particular, the generation of $n_1$ photons in the first waveguide amounts to introducing an additional contribution $-2\theta^{(2)}_mn_1$ to the Ramsey phases associated with the second waveguide, where $\theta^{(2)}_m$ are the corresponding dispersive phases. We can thus control photon emission in the second waveguide through the photon population generated in the first one. We adjust the coupling coefficients and propagation distances to approach the ideal sequence
\begin{align}\nonumber
&|0\rangle\otimes|0,0\rangle
\\\nonumber
&\xrightarrow{(1)}\frac{|0\rangle\otimes|0,0\rangle+\ee^{\ii\phi_1}|{-N}\rangle\otimes|N,0\rangle}{\sqrt2}
\\\label{eq_noon_steps}
&\xrightarrow{(2)}|{-N}\rangle\otimes\frac{|N,0\rangle+|0,N\rangle}{\sqrt2},
\end{align}
where we dismiss overall phases and assume that the relative phase $\phi_1$ acquired upon interaction with the first waveguide is compensated by the relative phases introduced upon subsequent electron propagation and interaction with the second waveguide. According to Eq.~(\ref{eq_seq}), the phase $\thg$ can be adjusted to control the relative phase between the two NOON-state components without affecting their populations. Alternatively, this relative phase can be adjusted by introducing a phase shift in either of the two guided modes.

Figure~\ref{Fig3}b,c illustrates an approximation to Eq.~(\ref{eq_noon_steps}) for $N=5$ using four interaction regions in each waveguide. Upon optimizing the first waveguide, the probabilities for generating zero and five photons approach 0.5, while the remaining Fock components are scarcely populated [Fig.~\ref{Fig3}b]. The joint state thus predominantly comprises two components with electron energies correlated with either zero or five photons in the first waveguide. We optimize the second waveguide to generate five photons with high probability for the zero-loss electron component and nearly no net emission for the component that has already lost five energy quanta. As illustrated by the photon-number distribution in Fig.~\ref{Fig3}c, the latter component can generate photons in the first regions of the second waveguide that are nearly fully reabsorbed in the remaining regions.

The two designated NOON-state components leave the electron with the same energy $\mathcal{E}_0-N\hbar\omega_0$, so their coherence is preserved upon tracing out the electron. While the first waveguide entangles the electron with the light, the second yields a dominant joint-state component in which the electron is disentangled from the light and the two optical modes are entangled. For the parameters used in Fig.~\ref{Fig3} (see Table~\ref{tab_noon_params}), we obtain a five-photon NOON state with a fidelity $F\approx0.930$ (see Sec.~\ref{methods} and Appendix~\ref{app_noon}), as also illustrated by the joint photon-number distributions and Wigner functions of the generated and ideal states in Fig.~\ref{Fig3}d,e. The summed probability of the two designated NOON-state components is also $\approx0.930$, thus indicating that the departure from unit fidelity mainly originates in a residual population of undesired Fock components. This fidelity considerably exceeds the maximum value of 0.5 attainable with a separable state of the two optical modes, thus providing a direct signature of their entanglement.

The relative NOON-state phase is insensitive to the electron arrival time relative to an external reference because both components have the same energy $N\hbar\omega_0$. As for Fock states, no synchronization of the electron with an external light source is required. These considerations can be extended to waveguides supporting several optical modes, for which tracing out the electron preserves coherence between optical configurations of equal total energy (see Appendix~\ref{app_mm_noon}).

\subsection{Prospects for experimental realization}\label{sec_feasibility}

An experimental realization of the above ideas requires sufficiently large electron--light coupling strengths, while minimizing the coupling to undesired optical modes and ensuring that the electron interacts repeatedly with the same optical wavepacket. We exploit the different evanescent decay lengths of the guided modes to preferentially couple to one of them, while we attain large coupling strengths by considering grazing electron trajectories controlled by static electric fields \cite{paper455,PAV2026}. Since the optimized dimensionless interaction parameters are independent of the electron and photon energies within the single-mode description, we consider for illustration the interaction of 150\,keV electrons with a dielectric waveguide of rectangular cross section, obtaining an integrated coupling strength $|\beta_0|=1.3$ for a dominant guided branch at $\hbar\omega_0=1.5$\,eV that accounts for 88.5\% of the emitted photons associated with resolved guided branches (Appendix~\ref{app_waveguide} and Fig.~\ref{FigS_coupling}). Upon incorporating coupling to the remaining guided branches and reoptimizing the interaction parameters, we obtain five-photon Fock- and NOON-state fidelities of 0.88 and 0.65, respectively, assuming that the electron interacts with the same optical mode of the dominant branch at all regions and accounting for the different group delays and uncontrolled propagation phases of the remaining branches upon neglecting the spectral width of the modes in each branch when calculating the electron energy loss (Appendix~\ref{app_branches} and Table~\ref{tab_br_results}). Higher fidelities of 0.99 and 0.84, respectively, are predicted if the group delays and phases of all branches can be suitably controlled. For a continuum of modes in a given waveguide branch, correlations between the optical frequencies and the final electron energy can reduce the fidelity with respect to a designated propagating multiphoton state \cite{HEK2023,paper433}. The narrow phase-matching bandwidth of the dominant guided branch (photon energy width of $\approx1$\,meV, see Table~\ref{tab_br_branches}) is favorable for minimizing these correlations, provided that the coherent energy width of the individual electrons is sufficiently large (Appendix~\ref{app_mm_light}).

We stress that the electron needs to interact repeatedly with the same optical wavepacket. In a uniform waveguide, the difference between the electron velocity and the optical group velocity can render the optical modes sampled at consecutive interaction regions nearly orthogonal, even under phase-matching conditions. We can circumvent this problem by either connecting the interaction regions through suitably designed waveguides or introducing electron-optics elements to delay the electron (e.g., through suitable deflections) \cite{TN1990,PCG2016}. Upon matching the two propagation times, successive interaction with the same optical wavepacket is possible provided that optical group-velocity dispersion is sufficiently small (Appendix~\ref{app_mode_overlap} and Fig.~\ref{FigS_overlap}). For the dominant guided branch, the mode-overlap amplitude between two interaction regions exceeds 0.99 for residual group delays below 0.22\,ps in the absence of group-delay dispersion, or for an accumulated group-delay dispersion below 0.47\,ps$^2$ under perfect group-delay matching. In addition, it is convenient to maintain the same longitudinal coupling profiles in all interaction regions and adjust the coupling strengths through the electron--waveguide separation, which can be approximately achieved by retaining the same applied static field in the configuration of Fig.~\ref{FigS_coupling}.

The configurations under consideration also require electron-optics elements to refocus the beam at consecutive interaction regions, where we require a lateral extent of the electron wave function much smaller than the characteristic length of spatial variation of the optical field. These elements can further be used to adjust the electron propagation times between regions, for example, by increasing the electron path length through suitable deflections. Alternatively, the interaction regions can be connected through adiabatic transitions to low-loss optical waveguides \cite{LJC2022} with a larger group velocity. In either case, the Ramsey and dispersive phases need to be adjusted to their designated values without substantially modifying the spectral profiles of the optical wavepackets (Appendices~\ref{app_distances} and \ref{app_mode_overlap}). The electron propagation distances between consecutive interaction regions can be substantially reduced by decreasing the electron energy or increasing the photon energy, owing to the dependence of the Talbot distance $z_T$ on these parameters [Eq.~(\ref{eq_theta}) and Fig.~\ref{FigS_Talbot}]. The fact that the wavelength of the guided light is much smaller than $z_T$ allows us to independently control to a large extent the Ramsey and dispersive phases through tunable optical elements. Incidentally, for monochromatic incident electrons of kinetic energy $\mathcal{E}_0$, we have $\Kh(\theta+\pi,\xi+\pi)=\Kh(\theta,\xi)$, which allows us to restrict the dispersive phases $\theta_m$ to the range $0\leq\theta_m<\pi$, provided that the Ramsey phases can be independently adjusted. The distances separating consecutive interaction regions can thus be chosen to be smaller than $z_T/2$. Additionally, a reduction in the propagation distances in this way also renders the configurations under consideration less sensitive to variations in the incident electron energy, as illustrated in Fig.~\ref{FigS_flights}. For 100\,keV electrons and 0.8\,eV photons, we have $z_T\approx558$\,mm, while the separation between the two regions optimized for single-photon generation in Fig.~\ref{Fig1} is $\approx100$\,mm. For five-photon Fock and NOON states in Figs.~\ref{Fig2} and \ref{Fig3}, the sums of the center-to-center electron propagation distances amount to $\approx170$ and 484\,mm, respectively, not including the gap separating the two waveguides in the latter configuration (see Tables~\ref{tab_fock_params} and \ref{tab_noon_params}). For the electron and photon energies considered in Fig.~\ref{FigS_coupling}, we have $z_T\approx311$\,mm, so that these propagation distances are reduced to $\approx56$, 95, and 270\,mm for the single-photon, five-photon Fock, and five-photon NOON configurations, respectively. The five-photon configurations reoptimized in model L, in which the light emitted into the remaining guided branches does not participate in subsequent interactions with the electron, have total electron propagation lengths of $\approx87$ and 310\,mm for the Fock and NOON states, respectively. The corresponding lengths for the configurations optimized in model C, assuming that the electron interacts with the same optical mode of each branch at all regions, are $\approx88$ and 1083\,mm (Tables~\ref{tab_br_fock} and \ref{tab_br_noon}).

Upon incorporating electron dispersion within the interaction regions, we find that, for 100\,keV electrons and 0.8\,eV photons, fidelities similar to those obtained in Figs.~\ref{Fig2} and \ref{Fig3} can be attained for interaction lengths of several millimeters (see Appendix~\ref{app_robust_recoil} and Fig.~\ref{FigS_robust}d). We also find a relatively weak dependence of the fidelities on small static variations in the interaction parameters, provided that, for NOON states, the relative phase between the two guided modes can be readjusted. Specifically, independent variations in the coupling strengths by several percent and in the Ramsey phases by a few tens of milliradians produce an average reduction in fidelity of $\sim0.01$, corresponding to nanometer-scale variations in the electron--waveguide separations and optical propagation lengths (Appendix~\ref{app_robust_dev} and Fig.~\ref{FigS_robust}a-c).

In addition, we incorporate optical losses during propagation between consecutive interaction regions in the description of the evolution of the combined electron--photon state (see Appendix~\ref{app_losses} and Fig.~\ref{FigS_losses}). For the five-photon configurations optimized within the single-mode description, fidelities above 0.90 are maintained for losses per propagation section below $\sim0.6$\% for the Fock states and $\sim0.25$\% for the NOON state. We can further increase the fidelities by optimizing the interaction parameters in the presence of optical losses.

Finally, we examine the degree of electron monochromation required to attain large Fock- and NOON-state fidelities in the configurations optimized within the single-mode approximation (Fig.~\ref{FigS_flights}). For 0.8\,eV photons, fidelities above 0.90 are maintained for electron energy widths (full width at half maximum) of up to $\sim260$\,meV for the five-photon Fock state with $M=5$ and $\sim26$\,meV for the five-photon NOON state in the limit of a negligible gap between the two waveguides. Within the single-mode description, these widths scale linearly with the photon energy for fixed dimensionless interaction parameters, thus increasing to $\sim490$ and $\sim49$\,meV, respectively, at the photon energy considered in Fig.~\ref{FigS_coupling}. These requirements are compatible with the few-meV energy resolutions demonstrated in state-of-the-art monochromated electron microscopes \cite{KLD2014,KDH2019}. However, as discussed above, the coherent energy width of the individual electrons needs to be sufficiently large compared with the uncertainty in the total photon energy to preserve the spectral coherence of the generated light. Electron currents of 0.1\,nA and 10\,pA correspond to electron fluxes of $\sim6\times10^8$ and $6\times10^7$\,s$^{-1}$, respectively. These values open the possibility of generating entire multiphoton states at high rates, provided that successive electrons generate light in mutually orthogonal temporal modes and that the required electron-beam characteristics are preserved under these conditions.

\section{Discussion}\label{conclusions}

In conclusion, we have shown that free-electron dispersion provides an effective optical nonlinearity for controlling the statistics and quantum state of light. By exploiting the accumulation of dispersive phases during free-space electron propagation, rather than relying on recoil within the interaction region, our approach can be implemented with swift electrons. While the first interaction entangles the electron with the light, interference between electron--photon scattering pathways can lead to their nearly complete disentanglement at the end of the sequence, with the light emerging in a designated quantum state. Neither pre-shaping of the incident electron wave function nor post-selection of the inelastically scattered electrons is required.

Our results suggest that additional interaction regions could enable Fock and NOON states with larger photon numbers. The number of interaction regions that can be effectively exploited is, however, limited in practice by optical losses, the attainable coupling strengths, coupling to undesired optical modes, and the degree of control over optical group delays and phases. The high electron flux attainable with sub-nanoampere beams, combined with integrated photonics, opens the possibility of generating entire multiphoton quantum states rather than individual photons at high rates, provided that different electrons generate light in mutually orthogonal optical modes.

The interaction of monochromatic electrons with several optical modes opens additional possibilities for generating entangled states of light. By energy conservation, tracing out the electron can preserve coherence between Fock components of equal total optical energy associated with the same final electron state. This opens the possibility of generating Fock-state superpositions beyond NOON states, including states shared among several optical modes and those encoding logical qubits protected against photon loss \cite{CLY1997}. Modes of different frequencies could also yield coherent superpositions involving different total numbers of photons, such as $(|2,0\rangle+|0,1\rangle)/\sqrt{2}$ for two modes of frequencies $\omega_0$ and $2\omega_0$, respectively. Combining our approach with suitably shaped incident electron wave functions could yield coherent superpositions of Fock states of different total energies without electron post-selection. More generally, our results illustrate how free-electron dispersion can be exploited to produce effective interactions between photons, thus opening additional avenues for the generation and manipulation of quantum states of light.

\section{Methods}\label{methods}

\subsection{Electron--light interaction and dispersive electron propagation}\label{sec_methods_UW}

We consider a paraxial electron beam propagating along the positive $z$ direction with a central kinetic energy $\mathcal{E}_0$ and corresponding wave vector $q_0=\me v\gamma/\hbar$. We express the longitudinal electron wave function in terms of states $|s\rangle$ of kinetic energy $\mathcal{E}_0+s\hbar\omega_0$, which, to lowest order in the electron energy offset $s\hbar\omega_0$, correspond to a longitudinal wave vector $q_0+s\omega_0/v$. In the figure captions, we alternatively label these states by their kinetic energies. Within this approximation, we introduce the electron energy-lowering operator \cite{paper339,DHR2025} $\bh=\ee^{-\ii\omega_0\zh/v}$, where $\zh$ is the longitudinal electron position operator, so that $\bh\,|s\rangle=|s-1\rangle$, which reduces the electron energy by $\hbar\omega_0$. Likewise, the Hermitian conjugate operator $\bhd$ increases the electron energy by the same amount. Within the range of energy offsets considered here, we can dismiss the fact that the electron kinetic energy is bounded from below and thus extend the energy ladder indefinitely in both directions and take $\bh\bhd=\bhd\bh=1$.

We assume the electron beam to be sufficiently well collimated as to dismiss the lateral extent of the electron wave function compared with the characteristic length of spatial variation of the optical field in each interaction region. For an electron trajectory of transverse coordinates $\Rb_0=(x_0,y_0)$ and a mode of frequency $\omega_0$ and annihilation operator $\ah$, the interaction is described by the scattering operator (apart from an overall phase; see Appendix~\ref{app_region})
\begin{subequations}\label{eq_U}
\begin{align}\label{eq_Ua}
&\Uh(\beta_m)=\exp\big\{\beta^*_m\,\bh\ahd-\beta_m\,\bhd\ah\big\},
\\\label{eq_Ub}
&\beta_m=\frac{e}{\hbar\omega_0}\int_{{\rm region}\;m}\!dz\;E_z(\Rb_0,z)\,\ee^{-\ii\omega_0z/v}.
\end{align}
\end{subequations}
Here, $e$ is the elementary charge and $E_z(\Rb_0,z)$ is the $z$ component of the electric field associated with a single photon in the guided mode, defined through the field operator $\hat{\Eb}(\rb,t)=\Eb(\rb)\ah\,\ee^{-\ii\omega_0t}+\Eb^*(\rb)\ahd\,\ee^{\ii\omega_0t}$. We normalize the mode fields to yield the Hamiltonian $\hbar\omega_0(\ahd\ah+1/2)$, which, for a lossless, nonmagnetic, and nondispersive medium, requires $\int d^3\rb\,\epsilon(\rb)|\Eb(\rb)|^2=2\pi\hbar\omega_0$ in Gaussian units, where $\epsilon(\rb)$ is the relative dielectric permittivity (see Appendix~\ref{app_assump}). Equations~(\ref{eq_U}) follow from the minimal-coupling Hamiltonian under the nonrecoil approximation, in which the electron velocity is taken as constant within each region \cite{paper339,paper371}. For interaction with a single optical mode under phase-matching conditions, Eq.~(\ref{eq_Ub}) yields a coupling coefficient $\beta_m$ proportional to the length of the interaction region, assuming a fixed normalized optical field amplitude along the electron trajectory. In contrast, an infinitely extended waveguide generally involves a continuum of modes, for which the mean photon number, integrated over their frequencies, increases linearly with interaction length for sufficiently long regions and nondegenerate phase matching \cite{KRR2024} (see Appendix~\ref{app_length}).

To account for electron dispersion between consecutive regions, we expand the electron wave vector $q$ to second order around its value $q_0$ at the central kinetic energy $\mathcal{E}_0$. The relativistic energy--momentum relation yields for the electron state $|s\rangle$ the longitudinal wave vector $q_s=q_0+s\omega_0/v-2\pi s^2/z_T+\cdots$, where $z_T$ is defined in Eq.~(\ref{eq_theta}). Upon propagation over the distance $d_{m,m+1}$, the quadratic term introduces a phase $-\theta_ms^2$ relative to nondispersive propagation at velocity $v$. Electron dispersion is thus described by
\begin{align}\label{eq_W}
\Wh(\theta_m)=\ee^{-\ii\theta_m\sh^2},
\end{align}
with $\theta_m$ and $z_T$ given by Eq.~(\ref{eq_theta}) (see Appendix~\ref{app_flight}). The magnitude of the cubic term in the expansion of $q_s$ relative to the quadratic one is $|s|\omega_0/q_0v\approx4\times10^{-6}|s|$ for 100\,keV electrons and 0.8\,eV photons, so higher-order terms can be neglected for the energy losses considered here.

Successive interactions with the same optical mode at $M$ regions separated by free-space electron propagation are described by the scattering operator in Eq.~(\ref{eq_S}). In the calculations of Figs.~\ref{Fig1}--\ref{Fig3}, we neglect optical losses and electron recoil within each interaction region. We further examine the validity of these approximations in Appendices~\ref{app_losses} and \ref{app_robust_recoil}. We further assume that the kinetic energy is large compared with the electron energy loss and incident energy spread, and that the regions are short enough to neglect recoil-induced departures from phase matching. Under these conditions, the electron--light coupling coefficients can be calculated for the central velocity $v$ (see Appendices~\ref{app_assump} and \ref{app_length}).

For two guided modes of the same frequency $\omega_0$ and annihilation operators $\ah_1$ and $\ah_2$, we replace the interaction operator in Eq.~(\ref{eq_Ua}) by
\begin{align}\nonumber
\Uh_m=\exp\bigg\{\sum_{\nu=1,2}\big(\beta^{(\nu)*}_m\bh\ahd_\nu-\beta^{(\nu)}_m\bhd\ah_\nu\big)\bigg\},
\end{align}
where $\beta^{(\nu)}_m$ is the coupling coefficient for mode $\nu$ in region $m$, as obtained by replacing the single-photon field in Eq.~(\ref{eq_Ub}) by that of the corresponding mode. The propagation operator remains that of Eq.~(\ref{eq_W}). This formalism applies to both simultaneous and sequential interactions of the electron with the two guided modes. In Fig.~\ref{Fig3}, the electron interacts exclusively with the first waveguide over $M_1$ regions and with the second waveguide over the remaining $M_2$ regions (see Appendix~\ref{app_seq}). We restart the index $m$ at 1 for the second waveguide in the main text and Fig.~\ref{Fig3}.

\subsection{Optical density matrix, Wigner function, and fidelity}\label{sec_methods_WF}

For an incident electron described by a density matrix $\rhoe$ and an initially unpopulated optical mode, tracing out the electron yields the optical density matrix $\rhol={\rm Tr}_{\rm e}\{\Sh(\rhoe\otimes|0\rangle\langle0|)\Sh^\dagger\}$. Using Eq.~(\ref{eq_joint}), we obtain the matrix elements $\rho_{nn'}=\langle n|\rhol|n'\rangle=\int ds'\;\rho_{\rm e}(s'+n-n',s')\;A_n(s'+n-n')\,A^*_{n'}(s')$, where $\rho_{\rm e}(s,s')=\langle s|\rhoe|s'\rangle$, with the normalization $\langle s|s'\rangle=\delta(s-s')$ for the continuous electron energy variable. For monochromatic incident electrons of kinetic energy $\mathcal{E}_0$, we recover the Fock-diagonal optical density matrix given by Eq.~(\ref{eq_rho_mono}), whereas for an incident energy distribution $p_0(s)=\rho_{\rm e}(s,s)$, we find $P_n=\int ds\,p_0(s)|A_n(s)|^2$. This expression holds irrespective of the coherence between incident electron energy states, while coherences between different photon numbers are negligible for electron energy distributions much narrower than $\hbar\omega_0$.

For a monochromatic electron of kinetic energy $\mathcal{E}_0$ interacting with two guided modes, tracing out the electron in Eq.~(\ref{eq_joint_two}) yields
\begin{align}\nonumber
\rho_{n_1n_2,n'_1n'_2}=\;\psi_0(n_1,n_2)\psi_0^*(n'_1,n'_2)\;\delta_{n_1+n_2,n'_1+n'_2},
\end{align}
where the coefficients $\psi_0(n_1,n_2)$ follow from Eq.~(\ref{eq_seq}) for the configuration considered in Fig.~\ref{Fig3}. In both cases, we calculate the coefficients $A_n(s)$ using the fact that the Kerr operators in Eq.~(\ref{eq_An}) are diagonal in the Fock basis, while the displacement matrix elements read \cite{CG1969}
\begin{align}\nonumber
\langle n|\Dh(\alpha)|n'\rangle=\ee^{-|\alpha|^2/2}
\begin{cases}
\displaystyle\sqrt{\frac{n'!}{n!}}\,\alpha^{n-n'}L_{n'}^{n-n'}(|\alpha|^2), & n\ge n',\\[6pt]
\displaystyle\sqrt{\frac{n!}{n'!}}\,(-\alpha^*)^{n'-n}L_n^{n'-n}(|\alpha|^2), & n<n',
\end{cases}
\end{align}
where $L_n^m$ are associated Laguerre polynomials (see Appendix~\ref{app_displacement} for further details).

We calculate the Wigner function from the optical density matrix as \cite{R1977}
\begin{align}\nonumber
W(\alpha)=\frac{2}{\pi}\,{\rm Tr}\big\{\rhol\,\Dh(2\alpha)\,\Pih\big\}=\frac{2}{\pi}\sum_{n,n'}(-1)^n\rho_{nn'}\,\langle n'|\Dh(2\alpha)|n\rangle,
\end{align}
where $\Pih=(-1)^{\nh}$ is the photon-number parity operator and $\alpha$ is a dimensionless complex variable parametrizing the phase space of the optical mode, normalized so that $|\alpha|^2$ is the average photon number in a coherent state $|\alpha\rangle$. For a Fock-diagonal optical density matrix [Eq.~(\ref{eq_rho_mono})], such as that considered in Figs.~\ref{Fig1} and \ref{Fig2}, this reduces to
\begin{align}\nonumber
W(\alpha)=\frac{2}{\pi}\,\ee^{-2|\alpha|^2}\sum_{n\ge 0}(-1)^nP_n\,L_n(4|\alpha|^2),
\end{align}
where $L_n$ are Laguerre polynomials. For two optical modes, we have
\begin{align}\nonumber
W(\alpha_1,\alpha_2)=(4/\pi^2) {\rm Tr}\big\{\rhol\,\Dh_1(2\alpha_1)\Pih_1 \Dh_2(2\alpha_2)\Pih_2\big\},
\end{align}
where subscripts 1 and 2 refer to the respective optical modes. Negative values of the Wigner function reveal the nonclassical nature of the generated light.

We quantify the overlap of the generated light with a designated quantum state $|T\rangle$ through the fidelity $F=\langle T|\rhol|T\rangle$. For a Fock state $|T\rangle=|N\rangle$, the fidelity is the probability $P_N$ for generating $N$ photons in the optical mode. For a NOON state $|T\rangle=(|N,0\rangle+|0,N\rangle)/\sqrt2$, tracing out the electron in Eq.~(\ref{eq_joint_two}), we find $F=(1/2)\int ds\,p_0(s) \big|\psi_s(N,0)+\psi_s(0,N)\big|^2$, which, for monochromatic incident electrons of energy $\mathcal{E}_0$, reduces to $F=|\psi_0(N,0)+\psi_0(0,N)|^2/2$. We numerically optimize the fidelity by varying the electron--light coupling coefficients (subject to the condition $0.1\leq|\beta_m|\leq1.5$) as well as the dispersive and Ramsey phases between consecutive regions. For NOON states, we include a penalty favoring nearly equal populations of the two designated components (see Appendix~\ref{app_numerics}). We employ the gradient-based method (L-BFGS-B), starting from 512 quasi-random configurations sampled over $0.1\le|\beta_m|\le1.5$ and $0\le\theta_m,\chi_m<2\pi$. We also start from configurations derived from optima with fewer interaction regions and, for NOON states, from separate optimizations of the two waveguides (see Appendix~\ref{app_numerics}). In this way, we explore a wider range of local maxima in the fidelity. In calculating $A_n(s)$, we truncate the Fock basis at a photon number sufficiently large to ensure convergence of the fidelity. We corroborate the results of Eq.~(\ref{eq_An}) by direct evolution of the joint electron--photon state using Eqs.~(\ref{eq_U}) and (\ref{eq_W}). We provide further details on the optimization procedure in Appendix~\ref{app_numerics}, and the optimized coupling coefficients, Ramsey phases, and propagation distances are given in Tables~\ref{tab_fock_params} and \ref{tab_noon_params}.

\subsection{Use of AI tools}\label{sec_AI_tools}

The large language models Claude (Anthropic; Claude Opus 5.5, November--December 2026) and ChatGPT (OpenAI; GPT models including GPT-6.2, November--December 2026) were used as research tools under the supervision of the authors. Both tools assisted in developing and verifying the analytical results presented in the main text
and appendices, as well as in examining the literature and clarifying concepts. The information and bibliographic references obtained in this way were checked against the original sources. Starting from the theoretical formalism of the manuscript, Claude was used to write the Python codes for the optimizations of Figs.~\ref{Fig1}--\ref{Fig3} and the multibranch simulations of Appendix~\ref{app_waveguide} (see Tables~\ref{tab_br_results}--\ref{tab_br_noon}), as well as the scripts used to plot the corresponding results. The codes employed to produce the remaining appendix figures were obtained by adapting and extending these codes with the assistance of Claude, except for Fig.~\ref{FigS_coupling}, for which we used pre-existing codes developed by the authors. The schematic panels of Figs.~\ref{Fig1}--\ref{Fig3} and Fig.~\ref{FigS_overlap} were produced in TikZ using code written by Claude from designs provided by the authors.

\begin{acknowledgments}
This work has been supported in part by the European Research Council (101141220-QUEFES), the Spanish MICIU (PID2024-157421NB-I00 and Severo Ochoa program grants CEX2024-001490-S and CEX2021-001214-S), and the CERCA program. A.A. acknowledges support from an FI predoctoral fellowship by Generalitat de Catalunya (2026 FI-Y 00138). V.D.G. acknowledges support from the "la Caixa" Foundation (ID 100010434, grant LCF/BQ/PR26/12130018).
\end{acknowledgments}

\appendix
\section{Electron--light interaction and dispersive electron propagation}\label{app_model}

In this appendix, we derive the interaction and propagation operators of Eqs.~(\ref{eq_U}) and (\ref{eq_W}) and examine their range of validity. Appendix~\ref{app_ladder} treats a single guided mode, Appendix~\ref{app_two} extends the formalism to two modes, and Appendix~\ref{app_params} gives the optimized parameters and device dimensions.

\subsection{Electron--photon Hamiltonian and approximations}\label{app_assump}

An electron of mass $\me$ and charge $-e$ moves along $z$ with a central wave vector $q_0$, velocity $v$, kinetic energy $\mathcal{E}_0$, and dispersion relation $\mathcal{E}(q)$. The guided mode has frequency $\omega_0$, annihilation operator $\ah$, and electric-field operator ${\bf E}(\rb)\,\ah+{\bf E}^*(\rb)\,\ahd$, where ${\bf E}(\rb)$ is the single-photon field. For an electron trajectory of transverse coordinates $\Rb_0$, the minimal-coupling Hamiltonian, expanded to first order in the optical field, reads \cite{paper339,paper371}
\begin{align}\label{eq_H}
\Hh=\hbar\omega_0\,\nh+\mathcal{E}(\qh)+\frac{\ii ev}{\omega_0}\Big[\Ec^*_z(\Rb_0,\zh)\,\ahd-\Ec_z(\Rb_0,\zh)\,\ah\Big],
\end{align}
where $\zh$ and $\qh$ are the electron position and wave-vector operators along the beam direction, and $\nh=\ahd\ah$ is the photon-number operator. In Gaussian units, the coupling term is $(ev/c)A_z$, with the single-photon vector potential $\Ab(\rb)=-(\ii c/\omega_0)\Eb(\rb)$ in a gauge with vanishing scalar potential. We discuss the validity of the approximations in Appendices~\ref{app_length} and \ref{app_robust_recoil}.

We normalize the single-photon electric and magnetic fields to yield the Hamiltonian $\hbar\omega_0(\nh+1/2)$. For a lossless, nonmagnetic, nondispersive, and isotropic medium, this condition reduces in Gaussian units to
\begin{align}\nonumber
\int d^3\rb\,\big[\epsilon(\rb)|\Eb(\rb)|^2+|\Bb(\rb)|^2\big]=4\pi\hbar\omega_0.
\end{align}
Here, $\epsilon(\rb)$ is the relative dielectric permittivity, and $\Eb(\rb)$ and $\Bb(\rb)$ are the single-photon electric and magnetic fields, respectively. Using the equality of the spatially integrated electric and magnetic energies of the mode, we obtain
\begin{align}\label{eq_field_norm}
\int d^3\rb\,\epsilon(\rb)|\Eb(\rb)|^2=2\pi\hbar\omega_0,
\end{align}
which is the normalization adopted in the main text.
\\

We adopt the following assumptions in describing the electron--waveguide interaction:
\begin{itemize}
\item[{\it (i)}] Within each interaction region, the electron velocity is constant (nonrecoil approximation), and ponderomotive terms are negligible.
\item[{\it (ii)}] We consider the interaction with a single electron and neglect optical losses.
\item[{\it (iii)}] During free electron propagation between consecutive interaction regions, we retain terms up to second order in the expansion of the electron dispersion relation.
\item[{\it (iv)}] The electron beam is paraxial and narrow compared with the characteristic length of the transverse field variations.
\item[{\it (v)}] The interaction with the light in each waveguide can be described in terms of a single optical mode, requiring adequate suppression of other modes and spectral overlap of the optical modes sampled at consecutive interaction regions (Appendices~\ref{app_length} and \ref{app_branches}).
\item[{\it (vi)}] The incident electron is characterized by a narrow energy distribution, with a full width at half maximum (FWHM) much smaller than $\hbar\omega_0$. The electron state can be either pure or mixed.
\end{itemize}
Below, we discuss the effect of relaxing some of these assumptions.

\subsection{Electron energy states and ladder operators}\label{app_states}

Let $|q\rangle$ denote a plane wave of wave vector $q$ along $z$, with $\langle z|q\rangle=\ee^{\ii qz}/\sqrt{2\pi}$. We denote by $|s\rangle$ an electron energy eigenstate of kinetic energy $\mathcal{E}_0+s\hbar\omega_0$, which, to lowest order in the energy offset $s$, is given by
\begin{widetext}
\begin{align}\label{eq_s_states}
|s\rangle=\sqrt{\omega_0/v}\;|q_0+s\omega_0/v\rangle,\qquad \langle z|s\rangle=\sqrt{\frac{\omega_0}{2\pi v}}\;\ee^{\ii q_0z}\,\ee^{-\ii s\phi},\qquad \phi=-\frac{\omega_0z}{v},
\end{align}
\end{widetext}
with the normalization $\langle s|s'\rangle=\delta(s-s')$. At a given time, $z$ denotes the electron position relative to a reference point moving with velocity $v$. Relative to an electron located at $z=0$, an electron at position $z$ reaches a given plane with a relative arrival time $\tau=-z/v$, corresponding to an arrival phase $\phi=\omega_0\tau=-\omega_0z/v$.
To first order in the expansion of the dispersion relation around $q_0$, we have $\mathcal{E}\simeq \mathcal{E}_0+\hbar v(q-q_0)=\mathcal{E}_0+s\hbar\omega_0$, so that, to lowest order in the energy offset, the state $|s\rangle$ has energy $\mathcal{E}_0+s\hbar\omega_0$, and the operator $\sh=(\qh-q_0)v/\omega_0$ measures the dimensionless energy offset within this approximation. We use this linear relation to describe the electron--light interaction, whereas, during propagation between interaction regions, we retain the quadratic term in the expansion of the electron wave vector as a function of its kinetic energy (Appendix~\ref{app_flight}). The operator $\bh=\ee^{-\ii\omega_0\zh/v}$ multiplies $\langle z|s\rangle$ by $\ee^{-\ii\omega_0z/v}$. This operator thus reduces the electron wave vector by $\omega_0/v$, yielding
\begin{align}\label{eq_b_action}
\bh\,|s\rangle=|s-1\rangle,\qquad \bh^\dagger|s\rangle=|s+1\rangle.
\end{align}
The ladder operator $\bh$ is unitary and commutes with $\bhd$ in the nonrecoil approximation \cite{K2019,paper339,paper373}. We denote by $\rho_{\rm e}(s,s')=\langle s|\rhoe|s'\rangle$ the electron density matrix elements and by $p_0(s)=\rho_{\rm e}(s,s)$ the corresponding energy distribution.

\subsection{Electron--light scattering operator}\label{app_region}

Within each interaction region, we adopt the linear dispersion relation $\mathcal{E}(\qh)\simeq \mathcal{E}_0+\hbar v(\qh-q_0)$, according to assumption {\it (i)}. In the interaction picture, the optical mode evolves at frequency $\omega_0$, and the electron moves with velocity $v$, leading to the transformations $\ah\to\ah\,\ee^{-\ii\omega_0t}$ and $\zh\to\zh+vt$. The coupling term in Eq.~(\ref{eq_H}) becomes
\begin{align}\nonumber
\Hh_I(t)=\frac{\ii ev}{\omega_0}\Big[\Ec^*_z(\Rb_0,\zh+vt)\,\ee^{\ii\omega_0t}\,\ahd-\Ec_z(\Rb_0,\zh+vt)\,\ee^{-\ii\omega_0t}\,\ah\Big],
\end{align}
which we can write as $\Hh_I(t)=\hbar\big[g(t)\,\ahd+g^\dagger(t)\,\ah\big]$ in terms of the electron--light coupling operator
\begin{align}\label{goft}
g(t)=\frac{\ii ev}{\hbar\omega_0}\,\Ec^*_z(\Rb_0,\zh+vt)\,\ee^{\ii\omega_0t},
\end{align}
which depends only on $\zh$. Consequently, $g(t)$ and $g^\dagger(t')$ commute with one another at any two times, as well as with $\ah$ and $\ahd$. The interaction operator is the time-ordered exponential of $-(\ii/\hbar)\int dt\,\Hh_I(t)$, which we evaluate using the Magnus expansion \cite{M1954}
\begin{widetext}
\begin{align}\nonumber
{\rm T}\bigg[\exp\bigg\{-\frac{\ii}{\hbar}\int_{-\infty}^\infty dt\,\Hh_I(t)\bigg\}\bigg]=\ee^{\Omega_1+\Omega_2+\Omega_3+\cdots},\qquad
\Omega_1=-\frac{\ii}{\hbar}\int_{-\infty}^\infty dt\,\Hh_I(t),\qquad
\Omega_2=-\frac{1}{2\hbar^2}\int_{-\infty}^\infty dt\int_{-\infty}^{t}dt'\,\big[\Hh_I(t),\Hh_I(t')\big],
\end{align}
where $\Omega_2$ accounts for the noncommutativity of $\Hh_I$ at different times, and $\Omega_3,\Omega_4,\dots$ contain nested commutators. Since the electron operators commute, the only contribution stems from $[\ah,\ahd]=1$, yielding
\begin{align}\nonumber
\big[\Hh_I(t),\Hh_I(t')\big]=\hbar^2\,\Big\{g(t)\,g^\dagger(t')\,[\ahd,\ah]+g^\dagger(t)\,g(t')\,[\ah,\ahd]\Big\}=\hbar^2\,\Big[g^\dagger(t)\,g(t')-g(t)\,g^\dagger(t')\Big].
\end{align}
Because this commutator depends only on $\zh$, it commutes with $\Hh_I(t'')$ at every time $t''$. Nested commutators such as $[\Hh_I(t''),[\Hh_I(t),\Hh_I(t')]]$ therefore vanish, as do the terms $\Omega_3,\Omega_4,\dots$. The Magnus expansion thus terminates at $\Omega_2$. Inserting $g(t)$ from Eq.~(\ref{goft}), we find
\begin{align}\nonumber
g(t)\,g^\dagger(t')=\frac{e^2v^2}{\hbar^2\omega_0^2}\,\Ec^*_z(\Rb_0,\zh+vt)\,\Ec_z(\Rb_0,\zh+vt')\,\ee^{\ii\omega_0(t-t')},
\end{align}
while $g^\dagger(t)\,g(t')$ is its Hermitian conjugate, so that
\begin{align}\nonumber
\Omega_2=-\frac12\int_{-\infty}^\infty dt\int_{-\infty}^{t}dt'\,\Big[g^\dagger(t)\,g(t')-g(t)\,g^\dagger(t')\Big]=\ii\int_{-\infty}^\infty dt\int_{-\infty}^{t}dt'\;{\rm Im}\Big\{g(t)\,g^\dagger(t')\Big\}.
\end{align}
For an eigenvalue $z_0$ of $\zh$, we change the integration variables from $t$ and $t'$ to $z=z_0+vt$ and $z'=z_0+vt'$ along the electron trajectory. Using $dt\,dt'=dz\,dz'/v^2$, $t-t'=(z-z')/v$, and the equivalence between $t'<t$ and $z'<z$, we obtain
\begin{align}\nonumber
\Omega_2=\ii\Phi,\qquad
\Phi=\frac{e^2}{\hbar^2\omega_0^2}\int_{-\infty}^\infty dz\int_{-\infty}^{z}dz'\;{\rm Im}\Big\{\Ec^*_z(\Rb_0,z)\,\Ec_z(\Rb_0,z')\,\ee^{\ii\omega_0(z-z')/v}\Big\},
\end{align}
where the integrals extend over the interaction region in which the field is nonzero. The real number $\Phi$ is independent of $z_0$. Consequently, $\Omega_2$ is a c-number and $\ee^{\Omega_2}=\ee^{\ii\Phi}$ constitutes an overall phase. Since this factor commutes with $\Omega_1$, the evolution operator in the interaction region reduces to $\ee^{\ii\Phi}\,\ee^{\Omega_1}$.
Unlike $\Omega_2$, $\Omega_1$ depends on the absolute time through $\ee^{\ii\omega_0t}=\ee^{\ii\omega_0(z-\zh)/v}$ with $z=\zh+vt$. With $dt=dz/v$,
\begin{align}\nonumber
\Omega_1=-\frac{\ii}{\hbar}\int_{-\infty}^\infty dt\,\Hh_I(t)=\frac{e}{\hbar\omega_0}\int_{-\infty}^\infty dz\;\Ec^*_z(\Rb_0,z)\,\ee^{\ii\omega_0(z-\zh)/v}\,\ahd-{\rm h.c.}=\beta_m^*\,\bh\ahd-\beta_m\,\bhd\ah,
\end{align}
\end{widetext}
where $\ee^{\ii\omega_0z/v}$ is the phase of the field when the electron passes $z$, $\ee^{-\ii\omega_0\zh/v}=\bh$, and $\beta_m$ is defined in Eq.~(\ref{eq_Ub}). We thus recover Eq.~(\ref{eq_Ua}). For an electron at a definite position $z$, $\Uh(\beta_m)$ displaces the mode by $\beta_m^*\ee^{-\ii\omega_0z/v}$, so that the electron arrival time determines the phase of the emitted field.

\subsection{Dispersive electron propagation}\label{app_flight}

Between interaction regions, the field vanishes, and the electron evolves under the action of the Hamiltonian $\mathcal{E}(\qh)$ alone. Expanding the dispersion relation to second order around $q_0$, we have
\begin{align}\nonumber
 \mathcal{E}(q)\simeq \mathcal{E}_0+\hbar v(q-q_0)+\frac{\hbar^2(q-q_0)^2}{2m^*},\qquad \frac{1}{m^*}=\frac{\partial^2 \mathcal{E}}{\partial(\hbar q)^2}\bigg|_{q_0},
\end{align}
which, for $ \mathcal{E}(q)=\sqrt{m_{\rm e}^2c^4+\hbar^2q^2c^2}-m_{\rm e}c^2$, gives the longitudinal effective mass $m^*=\gamma^3\me$, where $\gamma=1/\sqrt{1-v^2/c^2}$ is the relativistic Lorentz factor. The linear term vanishes from the evolution operator in a frame moving with velocity $v$. During the propagation time $d_{m,m+1}/v$, the quadratic term multiplies the state $|s\rangle$ of wave vector $q_0+s\omega_0/v$ by the phase factor
\begin{widetext}
\begin{align}\nonumber
\exp\bigg\{-\frac{\ii}{\hbar}\,\frac{\hbar^2(s\omega_0/v)^2}{2m^*}\,\frac{d_{m,m+1}}{v}\bigg\}=\exp\bigg\{-\ii\,\frac{\hbar\omega_0^2d_{m,m+1}}{2m^*v^3}\,s^2\bigg\}=\ee^{-\ii\theta_ms^2},
\end{align}
\end{widetext}
with $\theta_m=2\pi d_{m,m+1}/z_T$ and $z_T=4\pi\me\gamma^3v^3/\hbar\omega_0^2$, in agreement with Eqs.~(\ref{eq_theta}) and (\ref{eq_W}). The same propagation phase is obtained by expanding the electron wave vector as a function of its kinetic energy to second order, as discussed in Sec.~\ref{methods}. 

For $M$ interaction regions separated by $M-1$ free electron propagation regions, the scattering operator is given by Eq.~(\ref{eq_S}). For an incident electron described by a density matrix $\rhoe$ (pure or mixed) and an initially unpopulated optical mode, the final optical density matrix reads
\begin{align}\label{eq_rho_def}
\rhol={\rm Tr}_{\rm e}\big\{\Sh\,\big(\rhoe\otimes|0\rangle\langle0|\big)\,\Sh^\dagger\big\}.
\end{align}
Appendices~\ref{app_ladder}-\ref{app_trace} evaluate this expression for monochromatic and arbitrary incident electron states.

\subsection{Conditions for single-mode coupling and negligible recoil}\label{app_length}

A waveguide supports a continuum of modes, but efficient electron--light interaction requires phase matching to the electron velocity $v$ \cite{DNS2020,HRF2021,paper433}. For a guided branch of dispersion $\omega=\omega_{\rm g}(k_\parallel)$, the phase-matching condition determines the frequency $\omega_0$ at which the branch crosses the electron line $\omega=vk_\parallel$, as determined by the condition $\omega_0=\omega_g(\omega_0/v)$. In an extended waveguide, the finite interaction length leads to coupling over a spectral range around $\omega_0$ (see below). The transverse field profile should vary little across the optical bandwidth, while the complex spectral profiles of the electron--light coupling coefficients at consecutive interaction regions must be approximately proportional. The latter condition requires matching the propagation times of the electron and the light between consecutive regions, while minimizing optical dispersion (see Appendices~\ref{app_branches} and \ref{app_mode_overlap}). In addition, correlations between the final electron energy and the optical frequencies must be sufficiently small to preserve the spectral coherence of the light (Appendix~\ref{app_mm_light}). Under these conditions, the interaction can be approximately described in terms of a single optical mode $\ah$ (see Appendix~\ref{app_mm}). Within this approximation, the operators in Appendices~\ref{app_region} and \ref{app_flight} do not depend on frequency, and every photon carries the energy $\hbar\omega_0$ (see also Ref. \cite{HEK2023}).

Other guided branches can also cross the electron line, but their coupling, as determined by the longitudinal field component along the electron trajectory, can be suppressed by suitably choosing the geometry \cite{paper433}. In particular, the field of a phase-matched mode decays evanescently outside the waveguide over a characteristic distance $v\gamma/\omega$. We illustrate this effect and estimate the attainable coupling strengths for grazing electron trajectories in Appendix~\ref{app_waveguide}.

The incident electron is monochromated to an energy distribution with standard deviation $\sigma\hbar\omega_0$ with $\sigma\ll1$, so that, within the single-mode approximation, the number of exchanged quanta is unambiguously determined by the electron energy loss. According to Eq.~(\ref{eq_Ub}), $\beta_m$ is the Fourier component of the longitudinal field evaluated at the wave vector $\omega_0/v$. For a guided field with longitudinal component $\Ec_z=\Ec_\perp(\Rb_0)\,\ee^{\ii k_\parallel z}$, where $\Ec_\perp(\Rb_0)$ accounts for its transverse spatial dependence, in an interaction region of length $\Lint\gg 2\pi v/\omega_0$,
\begin{align}\label{eq_beta_sinc}
|\beta_m|=\frac{e}{\hbar\omega_0}\,|\Ec_\perp(\Rb_0)|\,\Lint\,\bigg|{\rm sinc}\frac{(\omega_0/v-k_\parallel)\Lint}{2}\bigg|,
\end{align}
with ${\rm sinc}\,x=\sin x/x$. Consider a guided field of frequency $\omega$ near $\omega_0$ and wave vector $k_\parallel(\omega)$. Since the electron passes the position $z$ at time $z/v$, the integrand in Eq.~(\ref{eq_Ub}) contains the phase $\ee^{-\ii[\omega/v-k_\parallel(\omega)]z}$, and the coupling is obtained from Eq.~(\ref{eq_beta_sinc}) with the mismatch
\begin{align}\label{eq_mismatch}
\Delta\kappa(\omega)=\frac{\omega}{v}-k_\parallel(\omega)\simeq(\omega-\omega_0)\bigg(\frac1v-\frac1{v_{\rm g}}\bigg).
\end{align}
Here, we have used the phase-matching condition at $\omega_0$ [i.e., $k_\parallel(\omega_0)=\omega_0/v$] and expanded the waveguide dispersion relation around this frequency as $k_\parallel(\omega)\simeq k_\parallel(\omega_0)+(\omega-\omega_0)/v_{\rm g}$ using the group velocity $v_{\rm g}=d\omega/dk_\parallel$. The coupling is proportional to $|{\rm sinc}(\Delta\kappa\Lint/2)|$, whose first zeros occur at $|\Delta\kappa|\Lint/2=\pi$, that is, at
\begin{align}\label{eq_bandwidth}
|\omega-\omega_0|=\Delta\omega=\frac{2\pi}{\Lint\,|1/v-1/v_{\rm g}|}.
\end{align}
Fields with $|\omega-\omega_0|\lesssim\Delta\omega$ thus couple appreciably to the electron, where $\Delta\omega$ is the frequency separation from the center to the first zero of the coupling amplitude. The corresponding full width at half maximum of the squared coupling amplitude is $\Delta\omega_{\rm FWHM}\approx5.566/(\Lint|1/v-1/v_{\rm g}|)$.

Upon interaction with an initially unpopulated continuum of guided modes, the mean number of generated photons is obtained by integrating the squared modulus of the coupling coefficient over frequency. Using Eq.~(\ref{eq_beta_sinc}), we can write this quantity as
\begin{align}\nonumber
\mu(\Lint)=\Lint^2\int_{-\infty}^\infty d\omega\,C(\omega)\,{\rm sinc}^2\bigg[\frac{\Lint\Delta\kappa(\omega)}{2}\bigg],
\end{align}
where $C(\omega)$ contains the remaining spectral factors, including the mode normalization. For sufficiently large $\Lint$, we can neglect the variations in $C(\omega)$ over the phase-matching bandwidth and use Eq.~(\ref{eq_mismatch}) to obtain
\begin{align}\nonumber
\mu(\Lint)\approx\frac{2\pi\Lint C(\omega_0)}{|1/v-1/v_{\rm g}|}.
\end{align}
The mean photon number thus increases linearly with the interaction length for nondegenerate phase matching.

Each exchanged quantum changes the electron energy by $\hbar\omega_0$. Since $d\mathcal{E}/dp=v$ and $dv/dp=d^2\mathcal{E}/dp^2=1/m^*$, with $p=\hbar q$ and $m^*=\gamma^3\me$ the longitudinal mass obtained in Appendix~\ref{app_flight}, we find a change in electron velocity
\begin{align}\nonumber
\Delta v=\frac{dv}{dp}\,\frac{dp}{d\mathcal{E}}\,\hbar\omega_0=\frac{\hbar\omega_0}{m^*v}
\end{align}
per quantum. At the central frequency $\omega_0$, the phase-matching wave vector $\omega_0/v$ thus shifts by
\begin{align}\label{eq_dk}
|\Delta k|=\bigg|\frac{\omega_0}{v+\Delta v}-\frac{\omega_0}{v}\bigg|\approx\frac{\omega_0|\Delta v|}{v^2}
=\frac{\hbar\omega_0^2}{m^*v^3}
=\frac{4\pi}{z_T},
\end{align}
where we have used the definition of the Talbot distance $z_T$ in Eq.~(\ref{eq_theta}) \cite{paper360}. More precisely, expansion of the electron wave vector to second order in its energy yields a wave-vector transfer $q_s-q_{s-1}=\omega_0/v-2\pi(2s-1)/z_T$ for emission of a photon by an electron of energy offset $s$. The wave-vector transfers associated with consecutive emission events thus differ by $4\pi/z_T$. The phase-matching frequency then shifts to a value $\omega_0+\delta\omega$ given by $(\omega_0+\delta\omega)/(v+\Delta v)=k_\parallel(\omega_0)+\delta\omega/v_{\rm g}$. To linear order in $\delta\omega$ and $\Delta v$, this gives $\delta\omega\,(1/v-1/v_{\rm g})=\omega_0\Delta v/v^2$, so that $|\delta\omega|=|\Delta k|/|1/v-1/v_{\rm g}|$. According to Eqs.~(\ref{eq_bandwidth}) and (\ref{eq_dk}), each quantum shifts the phase-matched frequency by a fraction $|\delta\omega|/\Delta\omega=|\Delta k|\,\Lint/2\pi=2\Lint/z_T$ of the bandwidth for nondegenerate phase matching ($v_{\rm g}\neq v$). During propagation through an interaction region, an electron component with a dimensionless energy offset $s_{\rm e}$ acquires a phase of order $\theta_{\rm int}s_{\rm e}^2$, with
\begin{align}\nonumber
\theta_{\rm int}=\frac{2\pi\Lint}{z_T}.
\end{align}
Equation~(\ref{eq_Ua}) neglects this propagation phase [Eq.~(\ref{eq_W})] within the interaction region. A sufficient condition for neglecting electron dispersion within the interaction regions is thus $\theta_{\rm int}s_{\rm e}^2\ll1$ for the range of dimensionless electron energy offsets $s_{\rm e}$ transiently populated during the interaction sequence [i.e., $\Lint\ll z_T/(2\pi s_{\rm e}^2)$]. For example, for an electron kinetic energy of 100\,keV, $\hbar\omega_0 = 0.8$ eV, and $|s_{\rm e}|=5$, we obtain $\Lint\ll 3.6$ mm, allowing us to account for recoil only during free electron propagation over the intervening distances of centimeters to tens of centimeters (Appendix~\ref{app_params}).

\section{Interaction of a monochromatic electron with one optical mode}\label{app_ladder}

In this appendix, we derive Eqs.~(\ref{eq_joint})-(\ref{eq_rho_mono}) for a monochromatic electron of energy offset $s$. We retain arbitrary values of $s$ because the amplitudes for $s\neq0$ are needed for the second stage of the two-waveguide configuration (Appendix~\ref{app_two}) and to describe electrons whose energies depart from $\mathcal{E}_0$ (Appendix~\ref{app_trace}).

\subsection{Scattering and propagation operators in the Fock basis}\label{app_product}

We denote by $|n\rangle$ the Fock state of the optical mode containing $n$ photons, so that $|s\rangle\otimes|n\rangle$ represents a product of electron and photon states. Because $\bh$ lowers $s$ by one [Eq.~(\ref{eq_b_action})], the two terms in the exponent of Eq.~(\ref{eq_Ua}) act as
\begin{widetext}
\begin{align}\nonumber
\bh\ahd\,|s\rangle\otimes|n\rangle=\sqrt{n+1}\;|s-1\rangle\otimes|n+1\rangle,\qquad
\bhd\ah\,|s\rangle\otimes|n\rangle=\sqrt{n}\;|s+1\rangle\otimes|n-1\rangle.
\end{align}
Each term exchanges one quantum and conserves $s+n$, with the corresponding amplitudes obtained from $\ahd$ or $\ah$ acting on the light alone, because the electron energy loss is fully determined by the photon number. To account for the exchange of an arbitrary number of energy quanta, we use the position representation, in which $\bh=\ee^{-\ii\omega_0\zh/v}$ is diagonal. For an electron at $z$ with arrival phase $\phi=-\omega_0z/v$ [Eq.~(\ref{eq_s_states})], $\bh$ and $\bhd$ reduce to $\ee^{\ii\phi}$ and $\ee^{-\ii\phi}$, so that Eq.~(\ref{eq_Ua}) takes the form:
\begin{align}\label{eq_U_z}
\Uh(\beta)\,|z\rangle\otimes|n\rangle=|z\rangle\otimes\Dh(\beta^*\ee^{\ii\phi})|n\rangle=\sum_{n'}\ee^{\ii(n'-n)\phi}\,\langle n'|\Dh(\beta^*)|n\rangle\;|z\rangle\otimes|n'\rangle.
\end{align}
Here, $\Dh(\alpha)=\ee^{\alpha\ahd-\alpha^*\ah}$ is the displacement operator, and we have used $\Dh(\beta^*\ee^{\ii\phi})=\Rh(\phi)\Dh(\beta^*)\Rh^\dagger(\phi)$, with $\Rh(\phi)=\ee^{\ii\phi\nh}$. An electron of definite arrival phase thus acts as a classical current, generating a field whose phase is determined by the electron arrival time (Appendix~\ref{app_region}). According to Eq.~(\ref{eq_s_states}), the electron energy state $|s\rangle$ is a plane wave in the position representation, so that the phase factor $\ee^{\ii(n'-n)\phi}$ just shifts the electron energy offset:
\begin{align}\label{eq_shift_z}
\ee^{\ii(n'-n)\phi}\,\langle z|s\rangle=\sqrt{\frac{\omega_0}{2\pi v}}\;\ee^{\ii q_0z}\,\ee^{-\ii[s-(n'-n)]\phi}=\langle z|s-(n'-n)\rangle,\qquad \phi=-\frac{\omega_0z}{v},
\end{align}
which corresponds to $\bh^{\,n'-n}|s\rangle=|s-(n'-n)\rangle$ [Eq.~(\ref{eq_b_action})]. Inserting $1=\int dz\,|z\rangle\langle z|$, applying Eq.~(\ref{eq_U_z}) to each $|z\rangle\otimes|n\rangle$ component, and using Eq.~(\ref{eq_shift_z}), we obtain
\begin{align}\nonumber
\Uh(\beta)\,|s\rangle\otimes|n\rangle
&=\int_{-\infty}^\infty dz\,\langle z|s\rangle\;\Uh(\beta)\,|z\rangle\otimes|n\rangle
\\\nonumber
&=\sum_{n'}\langle n'|\Dh(\beta^*)|n\rangle\int_{-\infty}^\infty dz\;\ee^{\ii(n'-n)\phi}\,\langle z|s\rangle\;|z\rangle\otimes|n'\rangle
\\\nonumber
&=\sum_{n'}\langle n'|\Dh(\beta^*)|n\rangle\int_{-\infty}^\infty dz\;\langle z|s-(n'-n)\rangle\;|z\rangle\otimes|n'\rangle
\\\label{eq_U_product}
&=\sum_{n'}\langle n'|\Dh(\beta^*)|n\rangle\;|s-(n'-n)\rangle\otimes|n'\rangle,
\end{align}
\end{widetext}
where we have used $\int dz\,\langle z|s'\rangle\,|z\rangle=|s'\rangle$ with $s'=s-(n'-n)$. The scattering amplitudes are thus given by the matrix elements of the optical displacement operator, while the electron loses the energy gained by the light. During free electron propagation, $n$ remains unchanged, and Eq.~(\ref{eq_W}) yields
\begin{align}\label{eq_W_product}
\Wh(\theta)\,|s\rangle\otimes|n\rangle=\ee^{-\ii\theta s^2}\,|s\rangle\otimes|n\rangle
\end{align}
(i.e., an electron-energy-dependent phase factor).

\subsection{Electron--photon scattering amplitudes}\label{app_amplitudes}\label{app_V}

We apply the operators in Eq.~(\ref{eq_S}) successively to $|s\rangle\otimes|0\rangle$. The first interaction region yields $\sum_{n_1}\langle n_1|\Dh(\beta_1^*)|0\rangle\,|s-n_1\rangle\otimes|n_1\rangle$. During the ensuing free electron propagation, the electron energy offset $s-n_1$ is determined by the photon number, so each term acquires the phase factor $\ee^{-\ii\theta_1(s-n_1)^2}$. The interaction in the second region takes the state $|s-n_1\rangle\otimes|n_1\rangle$ to $\sum_{n_2}\langle n_2|\Dh(\beta_2^*)|n_1\rangle\,|s-n_2\rangle\otimes|n_2\rangle$. Proceeding in a similar way for the remaining interaction regions, we obtain
\begin{align}\nonumber
\Sh\,|s\rangle\otimes|0\rangle=\sum_{n\ge0}A_n(s)\,|s-n\rangle\otimes|n\rangle,
\end{align}
which is Eq.~(\ref{eq_joint}), with
\begin{widetext}
\begin{align}\label{eq_An_sum}
&A_n(s)=\sum_{n_1,\dots,n_{M-1}}\prod_{m=1}^{M}\langle n_m|\Dh(\beta_m^*)|n_{m-1}\rangle\prod_{m=1}^{M-1}\ee^{-\ii\theta_m(s-n_m)^2}=\langle n|\Oh(s)|0\rangle,
\\\nonumber
&\Oh(s)=\;\Dh(\beta_M^*)\,\ee^{-\ii\theta_{M-1}(s-\nh)^2}\cdots\Dh(\beta_2^*)\,\ee^{-\ii\theta_1(s-\nh)^2}\,\Dh(\beta_1^*),
\end{align}
\end{widetext}
where $n_0=0$ and $n_M=n$. A monochromatic incident electron thus gives rise to a pure combined electron--photon state in which the electron energy and photon number are generally entangled.

In the energy-conserving subspace, propagation between interaction regions $m$ and $m+1$ acts as
\begin{align}\label{eq_flight_kerr}
\ee^{-\ii\theta_m(s-\nh)^2}=\ee^{-\ii\theta_ms^2}\,\Kh(\theta_m,2\theta_ms),
\end{align}
where we have used $(s-\nh)^2=s^2-2s\nh+\nh^2$ and the Kerr operator $\Kh(\theta,\xi)$ of Eq.~(\ref{eq_Kerr}). We note that the coupling phases can be absorbed into these operators. With $\beta_m=|\beta_m|\ee^{\ii\varphi_m}$, we write $\Dh(\beta_m^*)=\Rh(-\varphi_m)\Dh(|\beta_m|)\Rh(\varphi_m)$, where $\Rh(\varphi)=\ee^{\ii\varphi\nh}$ satisfies $\Rh(\varphi)\ah\Rh(-\varphi)=\ee^{-\ii\varphi}\ah$. Rotations commute with $\Kh$ and add to its linear phase: $\Rh(\chi)\Kh(\theta,\xi)=\Kh(\theta,\xi+\chi)$. The rotations $\Rh(\varphi_{m+1})$ and $\Rh(-\varphi_m)$ on either side of the propagation operator following interaction region $m$ yield the Ramsey phase $\chi_m=\varphi_{m+1}-\varphi_m$. In addition, $\Rh(\varphi_1)$ leaves the ground photonic state unchanged, and $\Rh(-\varphi_M)$ gives rise to a final phase factor $\ee^{-\ii\varphi_Mn}$. Collecting the phases $\ee^{-\ii\theta_ms^2}$ into $\ee^{-\ii\Theta s^2}$, with $\Theta=\sum_m\theta_m$, Eq.~(\ref{eq_An_sum}) becomes Eq.~(\ref{eq_An}). The photon-number distribution depends only on the $3M-2$ real parameters $|\beta_m|$, $\theta_m$, and $\chi_m$.

Neglecting variations in the coupling coefficients and dispersive phases with the incident electron energy (Appendix~\ref{app_length}), we find from Eq.~(\ref{eq_An}) that the energy offset $s$ affects the amplitudes only through the linear phases $2\theta_ms$ of the Kerr operators (i.e., through the Ramsey phases) and the overall phase $\ee^{-\ii\Theta s^2}$. Hence
\begin{align}\label{eq_An_ramsey}
A_n(s)=\ee^{-\ii\Theta s^2}\,\tilde A_n(s),\qquad \tilde A_n(s)=A_n(0)\big|_{\chi_m\to\chi_m+2\theta_ms},
\end{align}
where we only perform the substitution in the Ramsey phases entering the Kerr operators of $A_n(0)$ of Eq.~(\ref{eq_An}), while retaining the final coupling phase $\varphi_M$. For a monochromatic incident electron, the effect of an energy offset $s$ on the generated photon statistics is thus equivalent to shifting the Ramsey phases by $2\theta_m s$.

For a monochromatic electron, the final electron states $|s-n\rangle$ are orthogonal for different $n$. Upon tracing out the electron in Eq.~(\ref{eq_joint}), we eliminate coherences between different photon numbers and obtain, for $s=0$, Eq.~(\ref{eq_rho_mono}). For a single interaction region, $A_n(0)=\langle n|\Dh(\beta_1^*)|0\rangle=\ee^{-|\beta_1|^2/2}(\beta_1^*)^n/\sqrt{n!}$, so that $P_n=\ee^{-|\beta_1|^2}|\beta_1|^{2n}/n!$ follows a Poisson distribution. For two interaction regions, Eq.~(\ref{eq_An}) at $s=0$ reads
\begin{widetext}
\begin{align}\nonumber
A_n(0)=\ee^{-\ii\varphi_2n}\,\langle n|\Dh(|\beta_2|)\,\Kh(\theta_1,\chi_1)\,\Dh(|\beta_1|)|0\rangle=\ee^{-\ii\varphi_2n}\sum_{k\ge0}\langle n|\Dh(|\beta_2|)|k\rangle\,\ee^{\ii\chi_1k-\ii\theta_1k^2}\,\ee^{-|\beta_1|^2/2}\frac{|\beta_1|^k}{\sqrt{k!}},
\end{align}
\end{widetext}
where we have inserted $\sum_k|k\rangle\langle k|$ after the Kerr operator. As in the main text, $\chi_{12}\equiv\chi_1$ and $\theta_{12}\equiv\theta_1$. When $\theta_1$ is a multiple of $\pi$, the Kerr phases $\ee^{-\ii\theta_1k^2}$ reduce to 1 or $(-1)^k$ [i.e., to the rotation $\Rh(-\theta_1)$] because $k^2-k$ is even. Consequently, the scattering amplitudes reduce, apart from phase factors, to the matrix elements of a single displacement operator, yielding Poissonian photon statistics for these values of $\theta_1$. For the designated Fock state $|N\rangle$, the fidelity is $F_N=P_N=|A_N(0)|^2$, as shown in Fig.~\ref{Fig2}.

\subsection{Matrix elements of the displacement operator}\label{app_displacement}

Since $[\ah,\ahd]=1$, the Baker-Campbell-Hausdorff formula gives the normally ordered form $\Dh(\alpha)=\ee^{-|\alpha|^2/2}\,\ee^{\alpha\ahd}\,\ee^{-\alpha^*\ah}$. Using $\ah^k|n\rangle=\sqrt{n!/(n-k)!}\,|n-k\rangle$ for $0\leq k\leq n$ and $\langle m|(\ahd)^j|n-k\rangle=\sqrt{m!/(n-k)!}\,\delta_{j,m-n+k}$, we obtain, for $m\ge n$,
\begin{widetext}
\begin{align}\nonumber
\langle m|\Dh(\alpha)|n\rangle=\ee^{-|\alpha|^2/2}\sum_{k=0}^{n}\frac{(-\alpha^*)^k}{k!}\sqrt{\frac{n!}{(n-k)!}}\;\frac{\alpha^{m-n+k}}{(m-n+k)!}\sqrt{\frac{m!}{(n-k)!}}
=\ee^{-|\alpha|^2/2}\,\alpha^{m-n}\sqrt{n!\,m!}\;\sum_{k=0}^{n}\frac{(-|\alpha|^2)^k}{k!\,(n-k)!\,(m-n+k)!}.
\end{align}
The last sum is $L^{(m-n)}_n(|\alpha|^2)/m!$, where $L^{(j)}_n(x)=\sum_{k=0}^n(-1)^k\binom{n+j}{n-k}x^k/k!$ are the associated Laguerre polynomials. Hence \cite{CG1969}
\begin{align}\label{eq_Dmn}
\langle m|\Dh(\alpha)|n\rangle=\sqrt{\frac{n!}{m!}}\;\alpha^{m-n}\,\ee^{-|\alpha|^2/2}\,L^{(m-n)}_n(|\alpha|^2)\qquad(m\ge n).
\end{align}
For $m<n$, we use $\langle m|\Dh(\alpha)|n\rangle=\langle n|\Dh(-\alpha)|m\rangle^*=\sqrt{m!/n!}\,(-\alpha^*)^{n-m}\,\ee^{-|\alpha|^2/2}L^{(n-m)}_m(|\alpha|^2)$. In particular, $\langle n|\Dh(\alpha)|0\rangle=\ee^{-|\alpha|^2/2}\alpha^n/\sqrt{n!}$ are the amplitudes of a coherent state, and $\langle n|\Dh(\alpha)|n\rangle=\ee^{-|\alpha|^2/2}L_n(|\alpha|^2)$, with $L_n=L^{(0)}_n$. For displacements of real argument [Eq.~(\ref{eq_An})], we evaluate the (real) matrix elements at $x=|\alpha|^2$ by introducing the normalized functions $v^{(k)}_n=\ee^{-x/2}x^{k/2}\sqrt{n!/(n+k)!}\,L^{(k)}_n(x)$, which give $\langle n+k|\Dh(|\alpha|)|n\rangle=v^{(k)}_n$ and $\langle n|\Dh(|\alpha|)|n+k\rangle=(-1)^kv^{(k)}_n$. The Laguerre recurrence $(n+1)L^{(k)}_{n+1}=(2n+1+k-x)L^{(k)}_n-(n+k)L^{(k)}_{n-1}$ leads to
\begin{align}\nonumber
v^{(k)}_{n+1}=\frac{(2n+1+k-x)\,v^{(k)}_n-\sqrt{n(n+k)}\,v^{(k)}_{n-1}}{\sqrt{(n+1)(n+1+k)}},\qquad v^{(k)}_0=\ee^{-x/2}\frac{x^{k/2}}{\sqrt{k!}},
\end{align}
\end{widetext}
which is numerically stable upon taking $v^{(k)}_{-1}=0$ as the remaining initial condition.

\section{Interaction of a monochromatic electron with two degenerate optical modes}\label{app_two}

\subsection{Two-mode scattering formalism}\label{app_two_ladder}

For two waveguides supporting degenerate modes of frequency $\omega_0$ described by the ladder operators $\ah_1$ and $\ah_2$, Appendix~\ref{app_region} applies to each waveguide separately, yielding the first-order Magnus term as the sum of the exponents in $\Uh_m$ of Sec.~\ref{methods} when neglecting mode hybridization. These two exponents commute, so that $\Uh_m=\Uh^{(1)}(\beta^{(1)}_m)\,\Uh^{(2)}(\beta^{(2)}_m)$, where $\Uh^{(\nu)}$ is the interaction operator of Eq.~(\ref{eq_Ua}) for waveguide $\nu$. Applying Eq.~(\ref{eq_U_product}) to the two waveguides, we obtain
\begin{widetext}
\begin{align}\nonumber
\Uh_m\,|s\rangle\otimes|n_1,n_2\rangle=\sum_{n'_1,n'_2}\langle n'_1|\Dh_1(\beta^{(1)*}_m)|n_1\rangle\,\langle n'_2|\Dh_2(\beta^{(2)*}_m)|n_2\rangle\;|s-(n'_1+n'_2-n_1-n_2)\rangle\otimes|n'_1,n'_2\rangle.
\end{align}
Consequently, the electron loses one quantum per photon gained by either waveguide. The derivation in Appendix~\ref{app_amplitudes} can then be generalized by replacing the photon number with the total photon number $\Nh=\nh_1+\nh_2$, with $\nh_j=\ahd_j\ah_j$. For an incident electron of energy offset $s$, we find
\begin{align}\nonumber
\Sh\,|s\rangle\otimes|0,0\rangle=\sum_{n_1,n_2}\psi_s(n_1,n_2)\,|s-n_1-n_2\rangle\otimes|n_1,n_2\rangle,\qquad
|\psi_s\rangle=\Dh^{(M)}\,\ee^{-\ii\theta_{M-1}(s-\Nh)^2}\,\Dh^{(M-1)}\cdots\Dh^{(2)}\,\ee^{-\ii\theta_1(s-\Nh)^2}\,\Dh^{(1)}|0,0\rangle,
\end{align}
with $\Dh^{(m)}=\Dh_1(\beta^{(1)*}_m)\Dh_2(\beta^{(2)*}_m)$ and $\psi_s(n_1,n_2)=\langle n_1,n_2|\psi_s\rangle$ [Eq.~(\ref{eq_joint_two})]. Here, $|n_1,n_2\rangle=|n_1\rangle_1\otimes|n_2\rangle_2$ denotes a product of Fock states of the two optical modes, while $|\psi_s\rangle$ is an auxiliary vector in the optical Hilbert space used to calculate the scattering amplitudes, rather than the quantum state of the generated light. The electron energy loss is thus determined by the total photon number $n_1+n_2$, but not its distribution between the guides. Expanding the square in the propagation phase, we obtain
\begin{align}\nonumber
\ee^{-\ii\theta(s-\Nh)^2}=\ee^{-\ii\theta s^2}\,\Rh(2\theta s)\;\ee^{-\ii\theta\nh_1^2}\,\ee^{-\ii\theta\nh_2^2}\;\ee^{-2\ii\theta\nh_1\nh_2},
\end{align}
where $\Rh(\phi)=\ee^{\ii\phi\Nh}$. Within this subspace, propagation introduces a self-Kerr phase in each guide and a cross-Kerr phase between them, which affect the interference between electron--photon scattering pathways upon subsequent interaction.

For a monochromatic incident electron, the final electron states $|s-n_1-n_2\rangle$ associated with different total photon numbers $N=n_1+n_2$ are orthogonal, while configurations with the same $N$ leave the electron in the same state. Tracing out the electron therefore yields an optical density matrix of the form
\begin{align}\nonumber
\rhol=\sum_N|\Phi_N(s)\rangle\langle\Phi_N(s)|,
\qquad
|\Phi_N(s)\rangle=\sum_{n_1+n_2=N}\psi_s(n_1,n_2)|n_1,n_2\rangle,
\end{align}
\end{widetext}
where the squared norm of $|\Phi_N(s)\rangle$ gives the probability of generating $N$ photons in total. Coherences between configurations with the same total photon number, such as $|N,0\rangle$ and $|0,N\rangle$, are thus preserved. However, such coherence does not by itself imply optical entanglement. Indeed, in the absence of electron dispersion, the scattering amplitudes reduce, apart from an overall phase, to
\begin{align}\nonumber
\psi_0(n_1,n_2)=
\ee^{-(|\beta_1|^2+|\beta_2|^2)/2}
\frac{(\beta_1^*)^{n_1}(\beta_2^*)^{n_2}}{\sqrt{n_1!n_2!}},
\end{align}
where $\beta_\nu=\sum_m\beta_m^{(\nu)}$. Expressing the Kronecker delta $\delta_{n_1+n_2,n'_1+n'_2}$ arising from the trace over the electron as an integral over a phase $\phi$, we can recast the optical density matrix as
\begin{align}\nonumber
\rhol=\frac{1}{2\pi}\int_0^{2\pi}d\phi\,|\alpha_1(\phi),\alpha_2(\phi)\rangle\langle\alpha_1(\phi),\alpha_2(\phi)|,
\end{align}
where $|\alpha_1,\alpha_2\rangle=\Dh_1(\alpha_1)\Dh_2(\alpha_2)|0,0\rangle$ is a product of optical coherent states, with $\alpha_\nu(\phi)=\beta_\nu^*\ee^{\ii\phi}$. The density matrix is thus expressed in terms of $\rhol$ after tracing out the electron. The optical density matrix thus admits a decomposition into a statistical mixture of product states and is therefore separable. In contrast, electron dispersion enables optical entanglement without post-selection (see Appendix~\ref{app_noon}).

\subsection{Sequential interaction with two waveguides}\label{app_seq}

In the sequential configuration, $M_1$ interaction regions couple exclusively to waveguide 1, with dispersive phases $\theta^{(1)}_m$, followed by propagation across the gap (phase $\thg$) and by $M_2$ interaction regions coupling exclusively to waveguide 2, with dispersive phases $\theta^{(2)}_m$. During the first stage, waveguide 2 remains in the vacuum state, so $\Nh=\nh_1$, and the evolution is described by Eq.~(\ref{eq_joint}), which produces $\sum_{n_1}A^{(1)}_{n_1}(s)\,|s-n_1\rangle\otimes|n_1,0\rangle$, where $A^{(1)}_n$ are the amplitudes of Eq.~(\ref{eq_An}) for the first stage.
Propagation across the gap multiplies each term by $\ee^{-\ii\thg(s-n_1)^2}$.
During the second stage, the electron no longer interacts with waveguide 1, so that the conserved number $n_1$ labels the components of the combined electron--photon state. For the component labeled by $n_1$, the electron enters the second waveguide with energy offset $s-n_1$, and the propagation operators in the second stage take the form $\ee^{-\ii\theta^{(2)}_m[(s-n_1)-\nh_2]^2}$, as for interaction with a single waveguide by an electron of initial energy offset $s-n_1$. The second stage therefore takes the state $|s-n_1\rangle\otimes|0\rangle_2$ to $\sum_{n_2}A^{(2)}_{n_2}(s-n_1)\,|s-n_1-n_2\rangle\otimes|n_2\rangle_2$, which proves Eq.~(\ref{eq_seq}). Even for $s=0$, interaction with the second waveguide depends on the incident energy offset $-n_1$.

\subsection{Generation of NOON states}\label{app_noon}

The designated NOON state $|T\rangle=(|N,0\rangle+\ee^{\ii\varphi}|0,N\rangle)/\sqrt2$ belongs to the subspace of states containing a total of $N$ photons (Appendix~\ref{app_two_ladder}). For $s=0$, its fidelity is given by
\begin{widetext}
\begin{align}\nonumber
F=\langle T|\rhol|T\rangle=|\langle T|\psi_0\rangle|^2
=\frac12\big|\psi_0(N,0)+\ee^{-\ii\varphi}\psi_0(0,N)\big|^2=\frac12\Big[|\psi_0(N,0)|^2+|\psi_0(0,N)|^2+2\,|\psi_0(N,0)|\,|\psi_0(0,N)|\cos(\varphi_0-\varphi)\Big],
\end{align}
where $\varphi_0=\arg\{\psi_0(0,N)\}-\arg\{\psi_0(N,0)\}$ is the relative phase set by the configuration. Maximizing the fidelity over $\varphi$ yields $\varphi=\varphi_0$ and $F_{\rm max}=(1/2)\big[|\psi_0(N,0)|+|\psi_0(0,N)|\big]^2$. Equation~(\ref{eq_seq}) at $s=0$ gives
\begin{align}\label{eq_psi0_noon}
\psi_0(N,0)=A^{(1)}_N(0)\,\ee^{-\ii\thg N^2}\,A^{(2)}_0(-N),\qquad \psi_0(0,N)=A^{(1)}_0(0)\,A^{(2)}_N(0),
\end{align}
\end{widetext}
which yields
\begin{align}\label{eq_Fnoon}
F_{\rm max}=\frac12\Big[|A^{(1)}_0(0)|\,|A^{(2)}_N(0)|+|A^{(1)}_N(0)|\,|A^{(2)}_0(-N)|\Big]^2.
\end{align}
For monochromatic incident electrons, we can thus optimize the magnitudes of the two NOON-state amplitudes and subsequently adjust their relative phase. According to Eq.~(\ref{eq_psi0_noon}), the dispersive phase $\thg$ of the gap between the waveguides and the phases $\varphi^{(\nu)}_1$ of their first coupling coefficients determine the relative phase of the designated NOON-state components through
\begin{align}\nonumber
\varphi_0=\bar\varphi_0+N^2\thg-N\big(\varphi^{(2)}_1-\varphi^{(1)}_1\big)\quad({\rm mod}\ 2\pi),
\end{align}
where $\bar\varphi_0$ is the value of $\varphi_0$ for $\thg=0$ and $\varphi^{(1)}_1=\varphi^{(2)}_1$ at fixed coupling strengths, dispersive phases, and Ramsey phases within each waveguide. Equation~(\ref{eq_Fnoon}) shows that, in the limit of unit fidelity, the first stage must generate the Fock components $n_1\in\{0,N\}$ with equal weights, while the second stage must produce $N$ photons for the component $n_1=0$ and leave waveguide 2 in the vacuum state for the component $n_1=N$. In terms of the probabilities of Fig.~\ref{Fig3}b,c, $F_{\rm max}=(1/2)[\sqrt{P(0)P(N|0)}+\sqrt{P(N)P(0|N)}]^2$.

\section{Numerical optimization and dimensions of the proposed configurations}\label{app_params}

In this appendix, we describe the calculation of the optical state and optimization of its fidelity to the designated Fock and NOON states (Appendix~\ref{app_numerics}). We also provide the optimized parameters of the configurations in Figs.~\ref{Fig2} and \ref{Fig3}, along with their physical dimensions (Appendix~\ref{app_distances}).

\subsection{Numerical optimization}\label{app_numerics}

For a monochromatic electron of kinetic energy $\mathcal{E}_0$, we obtain the amplitudes $A_n(0)$ from Eq.~(\ref{eq_An}) by successively applying the displacement and Kerr operators to the vacuum state and multiplying by the corresponding phase factor. We take advantage of the fact that the matrix elements of the displacement operators $\langle n|\Dh(|\beta_m|)|n'\rangle$ are real (Appendix~\ref{app_displacement}), while the Kerr operators are diagonal in the Fock basis. The fidelity with respect to a Fock state $|N\rangle$ reduces to $F=P_N=|A_N(0)|^2$ [Eq.~(\ref{eq_rho_mono})], whereas the maximum fidelity with respect to a NOON state is given by Eq.~(\ref{eq_Fnoon}), which involves only the amplitudes $A^{(1)}_0(0)$, $A^{(1)}_N(0)$, $A^{(2)}_N(0)$, and $A^{(2)}_0(-N)$ associated with the two waveguides.

For Fock states, we maximize $P_N$ with respect to coupling strengths in the range $0.1\leq|\beta_m|\leq1.5$, as well as the dispersive phases $\theta_m$ and Ramsey phases $\chi_m$, using the L-BFGS-B quasi-Newton method \cite{BLN1995} with gradients obtained from finite differences. We impose no bounds on the phases, given the $2\pi$ periodicity of $P_N$ with respect to both $\theta_m$ and $\chi_m$. We sample 512 initial configurations from a scrambled Sobol sequence \cite{O1998} within the ranges $0.1\leq|\beta_m|\leq1.5$ and $0\leq\theta_m,\chi_m<2\pi$. For $M\geq2$, we consider an additional initial configuration obtained from the optimum for $M-1$ interaction regions by splitting the most strongly coupled region into two of equal coupling strength separated by a vanishing distance [$\Dh(|\beta|/2)\Kh(0,0)\Dh(|\beta|/2)=\Dh(|\beta|)$]. If the resulting couplings satisfy the bounds, this configuration yields the same optical state.

We perform 30 L-BFGS-B iterations for each initial configuration, followed by full L-BFGS-B optimization of the 16 configurations yielding the largest values of $P_N$, as well as the configuration obtained from the optimum for $M-1$ interaction regions. We refine the four best configurations using the Nelder--Mead simplex method \cite{NM1965}, while retaining the bounds on the coupling strengths, and select the one yielding the largest value of $P_N$.

For NOON states in the sequential configuration of Fig.~\ref{Fig3}, we maximize the objective function $J=F_{\rm max}-w\Delta^2$, where $F_{\rm max}$ is given by Eq.~(\ref{eq_Fnoon}), $\Delta=P(N,0)-P(0,N)$ is the difference between the populations of the two designated Fock components, and we take $w=10$. The penalty term thus favors configurations in which the two NOON-state components have nearly equal populations. We follow the above optimization procedure, but sample the parameters of both waveguides and employ analytical gradients obtained using the adjoint method \cite{KRK2005}. We consider configurations with $(M_1,M_2)=(1,1)$, $(2,2)$, $(3,3)$, and $(4,4)$, in each case including the configuration obtained from the preceding optimum by splitting the most strongly coupled region in each waveguide.

Using the factorization in Eq.~(\ref{eq_Fnoon}), we also consider initial configurations obtained by separately optimizing the two waveguides. Specifically, we optimize $J$ for each waveguide assuming the other waveguide to produce the designated state with unit fidelity, taking $|A^{(2)}_N(0)|=|A^{(2)}_0(-N)|=1$ when optimizing the first waveguide, and $|A^{(1)}_0(0)|=|A^{(1)}_N(0)|=1/\sqrt2$ when optimizing the second waveguide. We then perform a full L-BFGS-B optimization of the 128 best configurations obtained from the initial 30 iterations. We combine the 16 best distinct configurations for each waveguide and use the 16 combinations yielding the largest values of $J$ as additional initial configurations for the joint optimization. This procedure yields the highest-fidelity configurations.

For monochromatic incident electrons, the dispersive phase $\thg$ accumulated between the two waveguides does not affect $F_{\rm max}$, so we take $\thg=0$. The phase introduced by propagation across a finite gap can be compensated by readjusting the relative optical phase, although it introduces an additional dependence of this phase on the incident electron energy (Appendix~\ref{app_offset}). We subsequently adjust the relative optical phase to produce a NOON state with $\varphi_0=0$ [Eq.~(\ref{eq_psi0_noon})]. Specifically, shifting all coupling phases in the second waveguide by $\vartheta$ changes $\varphi_0$ by $-N\vartheta$, so that the desired NOON state is obtained for $N$ values of $\vartheta$ separated by $2\pi/N$.

For monochromatic incident electrons of kinetic energy $\mathcal{E}_0$ ($s=0$), the transformations $\theta_m\to\theta_m+\pi$ and $\chi_m\to\chi_m+\pi$ leave the Kerr operators unchanged. In addition, the simultaneous transformations $\theta_m\to\pi-\theta_m$ and $\chi_m\to\pi-\chi_m$ for all interaction regions of a waveguide amount to replacing the Kerr operators by their complex conjugates in the Fock basis, thus preserving the photon-number probabilities. These properties also hold for integer values of $s$, and thus yield alternative configurations with the same $F_{\rm max}$ for the NOON states, provided that the relative NOON-state phase is readjusted. We take advantage of these properties to select configurations satisfying $0\leq\theta_m<\pi$. These transformations do not generally preserve the fidelity of the generated states for noninteger electron energy offsets, as illustrated in Fig.~\ref{FigS_flights}. For the NOON state, applying the second transformation independently to either waveguide yields four configurations with the same maximum fidelity for monochromatic electrons, but generally different tolerances to variations in the incident electron energy.

We have verified these results by direct simulations in a basis of products of electron energy eigenstates and optical Fock states. In calculating the scattering amplitudes, we retain photon numbers up to $n_{\rm max}=95$ for the NOON states and at least up to $n_{\rm max}=39$ for the Fock states, for which we enlarge the basis until the norm lost by truncation is below $10^{-12}$. Increasing these cutoffs to $n_{\rm max}=159$ and to at least $n_{\rm max}=99$, respectively, changes the calculated fidelities by less than $10^{-14}$. We apply the interaction and propagation operators in Eqs.~(\ref{eq_Ua}) and (\ref{eq_W}), respectively, and subsequently trace out the electron degrees of freedom. For the highest-fidelity five-photon configurations in Figs.~\ref{Fig2} and \ref{Fig3}, replacing the quadratic electron propagation phase in Eq.~(\ref{eq_W}) by the exact relativistic phase changes the fidelities by less than $10^{-5}$ for 100\,keV electrons and 0.8\,eV photons.

\begin{table*}[t]
\scriptsize
\renewcommand{\arraystretch}{0.75}
\caption{Optimized parameters of the configurations considered in Fig.~\ref{Fig2}b. For each designated Fock state $|N\rangle$ and number $M$ of interaction regions, we list the optimized probability $P_N$, the coupling strengths $|\beta_m|$, and, for propagation between regions $m$ and $m+1$, the dispersive phase $\theta_m$, the Ramsey phase $\chi_m$ (both expressed in radians), and the corresponding propagation distance $d_{m,m+1}$ for 100\,keV electrons and 0.8\,eV photons ($z_T=557.6535$\,mm). The propagation distances are determined by the relation $d_{m,m+1}=\theta_mz_T/2\pi$ [Eq.~(\ref{eq_theta})], whereas the Ramsey phases depend on both the phase accumulated by the light and the electron propagation time between regions. Given the large difference between the wavelength of the guided light and $z_T$, the Ramsey phases can be adjusted nearly independently of the dispersive phases (see main text). We consider configurations satisfying $0\leq\theta_m<\pi$. The probabilities $P_N$ are calculated using the optimized parameters prior to rounding.}
\label{tab_fock_params}
\begin{ruledtabular}
\begin{tabular}{cccccccc}
$N$ & $M$ & $P_N$ & $m$ & $|\beta_m|$ & $\theta_m$ & $\chi_m$ & $d_{m,m+1}$ (mm) \\
\hline
1 & 1 & 0.367879 & 1 & 1.0000 &        &        &         \\
\cline{2-8}
  & 2 & 0.810737 & 1 & 1.0027 & 1.1271 & 0.8635 & 100.030 \\
  &   &          & 2 & 0.4878 &        &        &         \\
\cline{2-8}
  & 3 & 0.991462 & 1 & 0.9216 & 2.4394 & 2.6695 & 216.508 \\
  &   &          & 2 & 0.3910 & 2.2938 & 2.4649 & 203.586 \\
  &   &          & 3 & 0.4007 &        &        &         \\
\cline{2-8}
  & 4 & 0.999948 & 1 & 0.7336 & 1.3658 & 1.9979 & 121.221 \\
  &   &          & 2 & 0.3132 & 0.2608 & 5.5352 &  23.151 \\
  &   &          & 3 & 0.4042 & 1.3630 & 1.6224 & 120.971 \\
  &   &          & 4 & 0.2841 &        &        &         \\
\cline{2-8}
  & 5 & 0.999998 & 1 & 0.6065 & 2.6070 & 2.6457 & 231.379 \\
  &   &          & 2 & 0.4161 & 2.8376 & 2.8236 & 251.849 \\
  &   &          & 3 & 0.4626 & 2.9527 & 4.5967 & 262.060 \\
  &   &          & 4 & 0.5047 & 1.7539 & 6.0280 & 155.668 \\
  &   &          & 5 & 0.2421 &        &        &         \\
\hline
2 & 1 & 0.270671 & 1 & 1.4142 &        &        &         \\
\cline{2-8}
  & 2 & 0.734558 & 1 & 1.4390 & 2.5325 & 2.2126 & 224.767 \\
  &   &          & 2 & 0.5190 &        &        &         \\
\cline{2-8}
  & 3 & 0.965980 & 1 & 1.5000 & 0.3027 & 5.9036 &  26.865 \\
  &   &          & 2 & 0.5894 & 1.3167 & 5.2359 & 116.858 \\
  &   &          & 3 & 0.2874 &        &        &         \\
\cline{2-8}
  & 4 & 0.999499 & 1 & 1.3060 & 0.1860 & 5.8677 &  16.513 \\
  &   &          & 2 & 0.6110 & 0.2873 & 0.1034 &  25.503 \\
  &   &          & 3 & 0.4269 & 1.3805 & 5.9530 & 122.527 \\
  &   &          & 4 & 0.2553 &        &        &         \\
\cline{2-8}
  & 5 & 0.999968 & 1 & 0.9426 & 0.4357 & 0.5794 &  38.673 \\
  &   &          & 2 & 0.7327 & 0.1947 & 5.3205 &  17.280 \\
  &   &          & 3 & 0.4101 & 1.9265 & 1.9972 & 170.983 \\
  &   &          & 4 & 0.3752 & 0.7654 & 0.6342 &  67.931 \\
  &   &          & 5 & 0.1745 &        &        &         \\
\hline
5 & 1 & 0.050649 & 1 & 1.5000 &        &        &         \\
\cline{2-8}
  & 2 & 0.337072 & 1 & 1.5000 & 0.2320 & 0.7161 &  20.588 \\
  &   &          & 2 & 0.8184 &        &        &         \\
\cline{2-8}
  & 3 & 0.780132 & 1 & 1.5000 & 2.9550 & 3.0909 & 262.264 \\
  &   &          & 2 & 1.0486 & 0.6784 & 4.6700 &  60.210 \\
  &   &          & 3 & 0.3162 &        &        &         \\
\cline{2-8}
  & 4 & 0.982514 & 1 & 1.5000 & 0.1400 & 0.3033 &  12.423 \\
  &   &          & 2 & 1.0131 & 0.1837 & 0.3478 &  16.307 \\
  &   &          & 3 & 0.5477 & 1.4307 & 2.0512 & 126.980 \\
  &   &          & 4 & 0.1940 &        &        &         \\
\cline{2-8}
  & 5 & 0.997601 & 1 & 1.1593 & 0.2311 & 1.6193 &  20.507 \\
  &   &          & 2 & 1.3220 & 0.0815 & 5.7531 &   7.230 \\
  &   &          & 3 & 0.9330 & 0.0934 & 5.7296 &   8.294 \\
  &   &          & 4 & 0.7413 & 1.5088 & 3.5035 & 133.909 \\
  &   &          & 5 & 0.1820 &        &        &         \\
\end{tabular}
\end{ruledtabular}
\end{table*}

\subsection{Optimized parameters and propagation distances}\label{app_distances}

Tables~\ref{tab_fock_params} and \ref{tab_noon_params} list the optimized parameters of the configurations in Figs.~\ref{Fig2}b and \ref{Fig3}, along with the distances $d_{m,m+1}$ separating consecutive interaction regions for 100\,keV electrons and 0.8\,eV photons. For these energies, the dispersive phases $\theta_m=2\pi d_{m,m+1}/z_T$ change by one radian upon varying the electron propagation distance by $\approx88.75$\,mm. In contrast, the contribution to the Ramsey phase associated with the electron propagation time changes by one radian upon varying that distance by just $\approx135$\,nm. This large difference in length scales allows us to adjust the Ramsey and dispersive phases nearly independently by controlling the optical phases at the interaction regions. For example, the distances listed in Tables~\ref{tab_fock_params} and \ref{tab_noon_params} are reduced by a factor of $\approx0.558$ for 150\,keV electrons and 1.5\,eV photons, as considered in Appendix~\ref{app_waveguide}.

\begin{table*}[t]
\caption{Optimized parameters of the configuration considered in Fig.~\ref{Fig3} to generate a NOON state with $N=5$ photons and $M_1=M_2=4$ interaction regions ($F\approx0.930$). For each interaction region $m$ of waveguide $\nu=1,2$, we list the coupling strength $|\beta^{(\nu)}_m|$, the dispersive and Ramsey phases $\theta^{(\nu)}_m$ and $\chi^{(\nu)}_m$ associated with propagation to the next interaction region (both expressed in radians), and the corresponding electron propagation distance $d^{(\nu)}_{m,m+1}$ for 100\,keV electrons and 0.8\,eV photons, as in Table~\ref{tab_fock_params}. For monochromatic incident electrons, the dispersive phase $\thg$ associated with the inter-waveguide distance $d_{\rm g}$, as well as the overall phase of the coupling coefficients associated with either waveguide, can be adjusted to control the relative NOON-state phase without affecting the populations. Here, we neglect the dispersive phase accumulated between the last interaction region of the first waveguide and the first interaction region of the second one ($\thg=0$), and take $\varphi^{(2)}_1-\varphi^{(1)}_1=6.2273$ to obtain the relative phase $\varphi_0=0$ of the designated NOON state in Fig.~\ref{Fig3}e. The fidelity is calculated using the optimized parameters prior to rounding.}
\label{tab_noon_params}
\begin{ruledtabular}
\begin{tabular}{cccccc}
$\nu$ & $m$ & $|\beta_m^{(\nu)}|$ & $\theta_m^{(\nu)}$
& $\chi_m^{(\nu)}$ & $d_{m,m+1}^{(\nu)}$ (mm) \\
\hline
1 & 1 & 1.3700 & 1.7599 & 3.8011 & 156.201 \\
  & 2 & 0.8646 & 0.1917 & 0.4474 &  17.014 \\
  & 3 & 0.4248 & 1.6960 & 4.1900 & 150.527 \\
  & 4 & 0.1669 &        &        &         \\
\hline
\multicolumn{3}{c}{Gap ($\thg$, $d_{\rm g}$)}
  & 0.0000 & & 0.000 \\
\hline
2 & 1 & 1.1932 & 0.1740 & 5.9527 &  15.440 \\
  & 2 & 1.3178 & 0.3036 & 1.9306 &  26.942 \\
  & 3 & 0.4649 & 1.3276 & 0.5424 & 117.825 \\
  & 4 & 0.2002 &        &        &         \\
\end{tabular}
\end{ruledtabular}
\end{table*}

The dispersive and Ramsey phases associated with propagation between consecutive interaction regions can be written as
\begin{align}\nonumber
\theta_m&=\frac{2\pi d_{m,m+1}}{z_T},
\\\nonumber
\chi_m&=\Delta\Phi_m(\omega_0)-\frac{\omega_0d_{m,m+1}}{v}\quad({\rm mod}\ 2\pi),
\end{align}
where $\Delta\Phi_m(\omega)$ accounts for the optical phase accumulated between the interaction regions, including the phase shifts introduced by the connecting elements. In addition, the optical propagation time needs to satisfy the condition
\begin{align}\nonumber
\frac{\partial\Delta\Phi_m(\omega_0)}{\partial\omega}=\frac{d_{m,m+1}}{v}
\end{align}
to ensure that the electron interacts repeatedly with the same optical wavepacket (Appendix~\ref{app_mode_overlap}).

More generally, electron-optics elements can be introduced between consecutive interaction regions to control the electron propagation time $T_m^{\rm e}$ \cite{TN1990,PCG2016}. The above condition for group-delay matching is then replaced by $\partial_\omega\Delta\Phi_m(\omega_0)=T_m^{\rm e}$, whereas the Ramsey phase is $\chi_m=\Delta\Phi_m(\omega_0)-\omega_0T_m^{\rm e}$ (modulo $2\pi$). The dispersive phase is determined by the energy dependence of the electron propagation time,
\begin{align}
\theta_m=-\frac{\hbar\omega_0^2}{2}
\frac{\partial T_m^{\rm e}}{\partial\mathcal{E}_0}.
\end{align}
For free propagation over a distance $d_{m,m+1}$, the latter expression reduces to Eq.~(\ref{eq_theta}). Electron-optics elements can thus be used in combination with the connecting waveguides to attain the required group delays and phases. Here, we assume that the electron-optics elements preserve the electron coherence and refocus the different electron energy components into the same transverse mode at the interaction regions.

\begin{figure} \centering\includegraphics[width=\columnwidth]{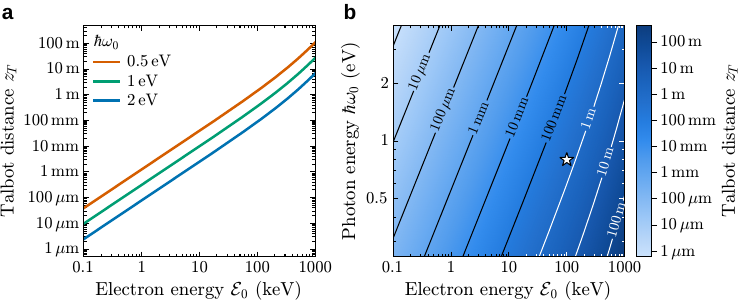}
\caption{\textbf{Talbot distance as a function of the electron and photon energies.} \textbf{a},~Talbot distance $z_T=4\pi\me\gamma^3v^3/\hbar\omega_0^2$ [Eq.~(\ref{eq_theta})] as a function of the electron kinetic energy $\mathcal{E}_0$ for photon energies $\hbar\omega_0=0.5$, 1, and 2\,eV. \textbf{b},~$z_T$ as a function of both $\mathcal{E}_0$ and $\hbar\omega_0$, with contours corresponding to the indicated values of $z_T$. The star indicates the parameters considered in Tables~\ref{tab_fock_params} and \ref{tab_noon_params} (100\,keV electrons and 0.8\,eV photons), for which $z_T\approx558$\,mm. Within the single-mode description, the optimized dimensionless parameters yield propagation distances proportional to $z_T$, which can thus be substantially reduced by decreasing the electron energy or increasing the photon energy. A reduction in $z_T$, however, imposes more stringent conditions on the interaction lengths over which recoil can be neglected (Appendix~\ref{app_length}).}
\label{FigS_Talbot}
\label{FigS1}
\end{figure}

\section{Effect of the incident electron energy distribution}\label{app_trace}

Appendices~\ref{app_ladder} and \ref{app_two} deal with monochromatic incident electrons, and the configurations in Figs.~\ref{Fig2} and \ref{Fig3} are optimized for an electron kinetic energy $\mathcal{E}_0$. In practice, the mean incident energy can depart from $\mathcal{E}_0$ by an amount $\delta\mathcal{E}$, while the electron energy distribution can have a finite width. In this note, we examine both effects while retaining the coupling coefficients and propagation distances optimized for monochromatic electrons of energy $\mathcal{E}_0$. We first derive the optical density matrix for an arbitrary incident electron state (Appendices~\ref{app_energyform} and \ref{app_two_any}), and then examine the tolerance of Fock and NOON states to variations in the incident electron energy (Appendix~\ref{app_offset} and Fig.~\ref{FigS_flights}).

\subsection{Optical density matrix for a single optical mode}\label{app_energyform}

We consider an incident electron described by a density matrix $\rhoe=\int ds\,ds'\,\rho_{\rm e}(s,s')\,|s\rangle\langle s'|$, corresponding to either a pure or mixed state, with an energy distribution $p_0(s)=\rho_{\rm e}(s,s)$. Since each $|s\rangle\otimes|0\rangle$ evolves into $\sum_nA_n(s)\,|s-n\rangle\otimes|n\rangle$ [Eq.~(\ref{eq_joint})], Eq.~(\ref{eq_rho_def}) gives
\begin{align}\nonumber
\rho_{nn'}=&\int_{-\infty}^\infty ds\int_{-\infty}^\infty ds'\;\rho_{\rm e}(s,s')\,A_n(s)\,A_{n'}^*(s')\,\langle s'-n'|s-n\rangle
\\\nonumber
=&\int_{-\infty}^\infty ds'\;\rho_{\rm e}(s'+n-n',s')\,A_n(s'+n-n')\,A_{n'}^*(s').
\end{align}
Taking advantage of the orthogonality of final electron states, $\langle s'-n'|s-n\rangle=\delta(s-n-s'+n')$, we retain only those contributions associated with the same final electron energy. For $n\neq n'$, the integrand involves coherences between incident electron states of energies differing by $(n-n')\hbar\omega_0$. For an incident energy distribution much narrower than $\hbar\omega_0$, the optical density matrix is nearly diagonal in the Fock basis. Regardless of the incident electron energy spread, its diagonal elements reduce to
\begin{align}\label{eq_Pn_general}
P_n=\rho_{nn}=\int_{-\infty}^\infty ds\;p_0(s)\,|A_n(s)|^2,
\end{align}
which depend only on the incident electron energy distribution. Equation~(\ref{eq_Pn_general}) accounts for both a systematic energy offset and a finite energy spread. For a monochromatic electron of energy offset $\bar s$, we have $p_0(s)=\delta(s-\bar s)$ and $P_n=|A_n(\bar s)|^2$. For a finite energy spread, $P_n$ is obtained by averaging $|A_n(s)|^2$ over the incident electron energy distribution.

\subsection{Optical density matrix for two optical modes}\label{app_two_any}

Following the derivation in Appendix~\ref{app_energyform} with $A_n(s)\to\psi_s(n_1,n_2)$ and $|s-n\rangle\to|s-n_1-n_2\rangle$, we obtain the optical density matrix elements
\begin{widetext}
\begin{align}\nonumber
\langle n_1,n_2|\rhol|n'_1,n'_2\rangle=&\int_{-\infty}^\infty ds'\;\rho_{\rm e}(s'+N-N',s')
\;\psi_{s'+N-N'}(n_1,n_2)\,\psi_{s'}^*(n'_1,n'_2),
\end{align}
\end{widetext}
where $N=n_1+n_2$ and $N'=n'_1+n'_2$ are the total photon numbers of the respective Fock components. For an incident energy distribution much narrower than $\hbar\omega_0$, the optical density matrix is again nearly block-diagonal with respect to the total photon number. Its elements are negligibly small for $n_1+n_2\neq n'_1+n'_2$, while for $n_1+n_2=n'_1+n'_2$ we obtain the exact expression
\begin{align}\label{eq_rho2_block}
\langle n_1,n_2|\rhol|n'_1,n'_2\rangle=\int_{-\infty}^\infty ds\,p_0(s)\,\psi_s(n_1,n_2)\,\psi^*_s(n'_1,n'_2).
\end{align}
Each incident electron energy offset $s$ contributes a rank-one term to a given photon-number block, with weight $p_0(s)$ and amplitudes $\psi_s(n_1,n_2)$, without interference between different incident energies. In contrast to the monochromatic case, each block is generally associated with a mixed state, although coherences between configurations with the same total photon number, such as $|N,0\rangle$ and $|0,N\rangle$, can still survive.

\subsection{Tolerance to variations in the incident electron energy}\label{app_offset}

For a monochromatic electron of kinetic energy $\mathcal{E}_0+\delta\mathcal{E}$ (i.e., with an energy offset $s=\delta\mathcal{E}/\hbar\omega_0$), we retain the coupling coefficients and propagation distances optimized for an electron of kinetic energy $\mathcal{E}_0$. As in the main text, we neglect the small variations in the coupling coefficients and dispersive phases $\theta_m$ with the electron energy, so that, by Eq.~(\ref{eq_An_ramsey}), the energy offset shifts the Ramsey phases, $\chi_m\to\chi_m+2\theta_m s$, and introduces an overall phase in the single-waveguide amplitude [Eq.~(\ref{eq_An_ramsey})].

For the sequential two-waveguide configuration, application of Eq.~(\ref{eq_An_ramsey}) to each of the two stages yields the amplitudes of the two NOON-state components for an incident electron of energy offset $s$:
\begin{align}\nonumber
\psi_s(N,0)&=\ee^{-\ii\Theta s^2}\,\tilde A^{(1)}_N(s)\,\ee^{-\ii(\thg+\Theta_2)N^2}\,\ee^{2\ii N(\thg+\Theta_2)s}\,\tilde A^{(2)}_0(s-N),
\\\label{eq_psi_offset}
\psi_s(0,N)&=\ee^{-\ii\Theta s^2}\,\tilde A^{(1)}_0(s)\,\tilde A^{(2)}_N(s),
\end{align}
with $\Theta_\nu=\sum_m\theta^{(\nu)}_m$ and the total dispersive phase $\Theta=\Theta_1+\thg+\Theta_2$. At $s=0$, Eq.~(\ref{eq_psi_offset}) reduces to Eq.~(\ref{eq_psi0_noon}).

\begin{figure*}[tbp] \centering\includegraphics[width=\textwidth]{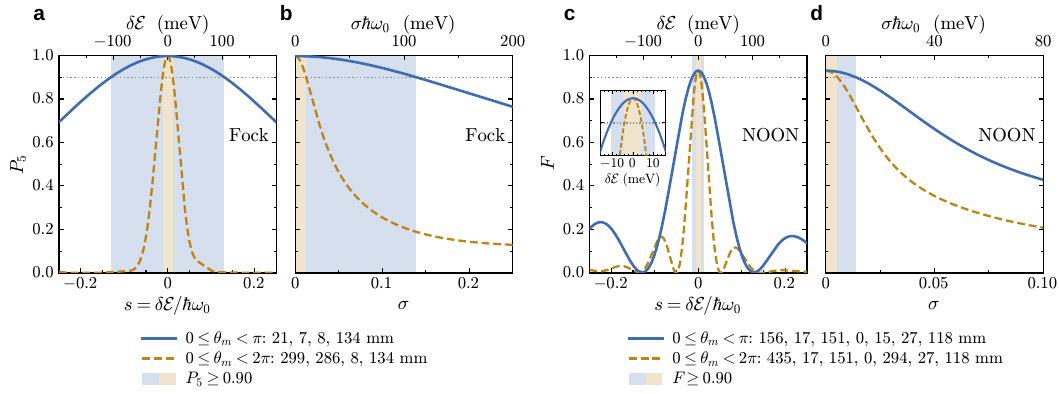}
\caption{\textbf{Tolerance of equivalent configurations to variations in the incident electron energy.} Each panel compares two configurations that yield the same photon-number probability (Fock state) or fidelity (NOON state) for monochromatic electrons of kinetic energy $\mathcal{E}_0$. Starting from the propagation distances obtained through optimization over the full period $0\leq\theta_m<2\pi$ (dashed curves), we construct a second configuration (solid curves) by shortening the distances for which $\theta_m\geq\pi$ by half the Talbot distance, $z_T/2$. This amounts to folding the dispersive phases into the interval $0\leq\theta_m<\pi$ while also shifting the associated Ramsey phases $\chi_m$ by $\pi$ and, for the NOON state, suitably adjusting the relative phase between the two optical modes. The legends give the propagation distances in the order in which the electron encounters them, with the shorter configurations corresponding to those in Tables~\ref{tab_fock_params} and \ref{tab_noon_params} (the fourth distance for the NOON state corresponds to the gap between the two waveguides, with $\thg=0$). Shortening the propagation distances generally increases the tolerance to variations in the incident electron energy because an energy offset $s$ introduces a shift $2\theta_ms$ in the Ramsey phases [Eq.~(\ref{eq_An_ramsey})].
\textbf{a},~Probability $P_5$ of generating five photons for the configuration of Fig.~\ref{Fig2} with $N=M=5$, as a function of the energy offset $s=\delta\mathcal{E}/\hbar\omega_0$ of a monochromatic electron.
\textbf{b},~$P_5$ for a Gaussian electron energy distribution $p_0(s)$ centered at $s=0$, as a function of its standard deviation $\sigma$ [Eq.~(\ref{eq_Pn_general})].
\textbf{c},\textbf{d},~Same as \textbf{a} and \textbf{b}, respectively, but showing the fidelity $F$ with respect to the $N=5$ NOON state for the configuration of Fig.~\ref{Fig3} ($M_1=M_2=4$), with the target relative phase $\varphi_0$ fixed at the optimum value for $s=0$ [Eqs.~(\ref{eq_Ffix}) and (\ref{eq_noon_spread})]. The inset in \textbf{c} shows a close-up of the fidelity maximum. Shaded regions indicate the ranges over which $P_5$ or $F$ exceeds or equals $0.90$ (horizontal dotted lines). For the configurations with shorter propagation distances, fidelities above 0.90 are maintained for electron energy widths (full width at half maximum) of up to $\sim260$ and $\sim26$\,meV for the Fock and NOON states, respectively. The upper horizontal axes give the energy offset $\delta\mathcal{E}=s\hbar\omega_0$ and energy spread $\sigma\hbar\omega_0$ in meV for $\hbar\omega_0=0.8$\,eV. We calculate the propagation distances for $\mathcal{E}_0=100$\,keV, yielding $z_T=557.7$\,mm.}
\label{FigS_flights}
\end{figure*}

For a monochromatic electron of kinetic energy $\mathcal{E}_0+s\hbar\omega_0$, the fidelity with respect to the designated NOON state $(|N,0\rangle+\ee^{\ii\varphi_0}|0,N\rangle)/\sqrt2$ is given by
\begin{align}\label{eq_Ffix}
F(s)=\frac12\big|\psi_s(N,0)+\ee^{-\ii\varphi_0}\psi_s(0,N)\big|^2,
\end{align}
where $\varphi_0$ maximizes the fidelity at $s=0$ and remains fixed as the electron energy varies. For an incident electron energy distribution $p_0(s)$, Eq.~(\ref{eq_rho2_block}) yields the fidelity
\begin{align}\label{eq_noon_spread}
F=\int_{-\infty}^\infty ds\,p_0(s)\,F(s).
\end{align}
We use the trapezoidal rule to evaluate the integrals in Eqs.~(\ref{eq_Pn_general}) and (\ref{eq_noon_spread}) for Gaussian electron energy distributions. Fig.~\ref{FigS_flights} shows the results for the five-photon Fock- and NOON-state configurations of the main text.

\section{Interaction with several optical modes}\label{app_mm}

Appendices~\ref{app_model}-\ref{app_trace} describe the interaction of the electron with the light in each waveguide in terms of a single mode under the conditions discussed in Appendix~\ref{app_length}. A waveguide, however, supports a continuum of modes to which the electron can couple under phase-matching conditions. We now relax the single-mode approximation and examine the generation of Fock and NOON states by electrons described by an arbitrary longitudinal density matrix. We consider given sets of mode-resolved coupling coefficients, without specifying the waveguide geometry or dispersion.

\subsection{Optical modes and electron--light coupling coefficients}\label{app_mm_modes}

We label the waveguide modes by an index $j$ that specifies the band, the direction of propagation, and the frequency $\omega_j$. Mode $j$ is characterized by an annihilation operator $\ah_j$, with $[\ah_j,\ahd_k]=\delta_{jk}$, a photon-number operator $\nh_j=\ahd_j\ah_j$, and a single-photon electric field ${\bf E}_j(\rb)$. The modes extend over the entire waveguide, so that optical propagation between regions is accounted for by the values of ${\bf E}_j$ at the interaction regions. For convenience, we retain a discrete set of modes obtained by taking a finite quantization length. The continuum limit follows by increasing this length and using the corresponding field and operator normalization. We then have
\begin{widetext}
\begin{align}\label{eq_mm_H}
\Hh=\sum_j\hbar\omega_j\,\nh_j+\mathcal{E}(\qh)+\sum_j\frac{\ii ev}{\omega_j}\Big[\Ec^*_{z,j}(\Rb_0,\zh)\,\ahd_j-\Ec_{z,j}(\Rb_0,\zh)\,\ah_j\Big]
\end{align}
\end{widetext}
for the generalization of the minimal-coupling Hamiltonian in Eq.~(\ref{eq_H}).

We use a reference frequency $\omega_0$ (e.g., the central frequency of the phase-matched modes) to set the unit of electron energy offsets. The electron states $|s\rangle$ are defined in Eq.~(\ref{eq_s_states}), with energy $\mathcal{E}_0+s\hbar\omega_0$, while $\theta_m$ and $z_T$ are defined by Eq.~(\ref{eq_theta}) at $\omega_0$. The operator
\begin{align}\label{eq_mm_b}
\bh_j=\ee^{-\ii\omega_j\zh/v},\qquad \bh_j\,|s\rangle=|s-\omega_j/\omega_0\rangle
\end{align}
lowers the electron energy by $\hbar\omega_j$, and from Eq.~(\ref{eq_s_states}), it multiplies $\langle z|s\rangle$ by $\ee^{-\ii\omega_jz/v}=\ee^{\ii(\omega_j/\omega_0)\phi}$. In contrast to the single-mode case, the changes in the electron energy offsets are not necessarily integers. The operators $\bh_j$ and $\bh_k^\dagger$ are all functions of $\zh$, so that they commute with each other, and $\bh_j\bh_j^\dagger=1$.

We now introduce $\nv=\{n_1,n_2,\dots\}$ to specify an optical configuration through the photon numbers of all modes, of which only a finite number are nonzero, and $|\nv\rangle=\bigotimes_j|n_j\rangle_j$. The total photon number and emitted energy (in units of $\hbar\omega_0$) are then given by
\begin{align}\nonumber
N_\nv=\sum_jn_j,\qquad \mathcal N_\nv=\sum_j\frac{\omega_j}{\omega_0}\,n_j,
\end{align}
which are the eigenvalues of $\Nh=\sum_j\nh_j$ and $\hat{\mathcal N}=\sum_j(\omega_j/\omega_0)\,\nh_j$. For a single mode of frequency $\omega_0$, $\mathcal N_\nv=N_\nv=n$. With $\bh^\nv=\prod_j\bh_j^{n_j}$, Eq.~(\ref{eq_mm_b}) gives $\bh^\nv|s\rangle=|s-\mathcal N_\nv\rangle$. Finally, the operator
\begin{align}\label{eq_mm_T}
\Th(\tau)=\ee^{\ii\omega_0\tau\hat{\mathcal N}}=\prod_j\ee^{\ii\omega_j\tau\nh_j},\qquad \Th(\tau)\,\ahd_j\,\Th^\dagger(\tau)=\ee^{\ii\omega_j\tau}\ahd_j
\end{align}
produces a delay $\tau$ in the light by shifting the phase of each mode in proportion to its frequency. For a single mode of frequency $\omega_0$, we recover the rotation operator introduced in Appendix~\ref{app_product}, $\Th(\tau)=\Rh(\omega_0\tau)$.

\subsection{Multimode scattering and propagation operators}\label{app_mm_regions}

In the interaction picture, $\ah_j\to\ah_j\,\ee^{-\ii\omega_jt}$ and $\zh\to\zh+vt$, so that the interaction term in Eq.~(\ref{eq_mm_H}) becomes $\Hh_I(t)=\hbar\sum_j[g_j(t)\,\ahd_j+g_j^\dagger(t)\,\ah_j]$, with the electron operators
\begin{align}\nonumber
g_j(t)=\frac{\ii ev}{\hbar\omega_j}\,\Ec^*_{z,j}(\Rb_0,\zh+vt)\,\ee^{\ii\omega_jt}.
\end{align}
These operators depend only on $\zh$ and commute, as do optical operators associated with different modes. Consequently, the commutator
\begin{align}\nonumber
\Big[\Hh_I(t),\Hh_I(t')\Big]=\hbar^2\sum_j\Big[g_j^\dagger(t)\,g_j(t')-g_j(t)\,g_j^\dagger(t')\Big]
\end{align}
depends only on $\zh$ and commutes with $\Hh_I$ at all times. As a result, all terms beyond the second order in the Magnus expansion vanish. Following the derivation in Appendix~\ref{app_region} for each mode, we find that the second-order term yields the overall phase $\ee^{\ii\sum_j\Phi_j}$, where $\Phi_j$ is the phase $\Phi$ of Appendix~\ref{app_region} for mode $j$. The first-order term yields the interaction operator
\begin{widetext}
\begin{subequations}\label{eq_mm_U}
\begin{align}\label{eq_mm_Ua}
\Uh_m&=\exp\Big\{\sum_j\big(\beta_{m,j}^*\,\bh_j\ahd_j-\beta_{m,j}\,\bh_j^\dagger\ah_j\big)\Big\}=\prod_j\exp\big\{\beta_{m,j}^*\,\bh_j\ahd_j-\beta_{m,j}\,\bh_j^\dagger\ah_j\big\},
\\\label{eq_mm_Ub}
\beta_{m,j}&=\frac{e}{\hbar\omega_j}\int_{{\rm region}\;m}\!dz\;\Ec_{z,j}(\Rb_0,z)\,\ee^{-\ii\omega_jz/v}.
\end{align}
\end{subequations}
The factors in Eq.~(\ref{eq_mm_Ua}) commute because the electron operators $\bh_j$ and $\bh_k^\dagger$, as well as optical operators associated with different modes, have vanishing commutators. We assume that $\sum_j|\beta_{m,j}|^2$, the mean number of photons generated upon interaction in region $m$ alone with initially unpopulated optical modes, is finite. For a guided mode with $\Ec_{z,j}=\Ec_{\perp,j}(\Rb_0)\,\ee^{\ii k_jz}$ over a region of length $\Lint$, $|\beta_{m,j}|$ is given by Eq.~(\ref{eq_beta_sinc}) with $\omega_0$, $\Ec_\perp$, and $k_\parallel$ replaced by $\omega_j$, $\Ec_{\perp,j}$, and $k_j$ [i.e., with the mismatch $\Delta\kappa(\omega_j)$ of Eq.~(\ref{eq_mismatch})], so that the electron couples appreciably in region $m$ only to modes within its phase-matching bandwidth [Eq.~(\ref{eq_bandwidth})].

We apply Eq.~(\ref{eq_mm_Ua}) to product states in the position representation, as in Appendix~\ref{app_product}. For an electron at $z$ with arrival phase $\phi=-\omega_0z/v$, $\bh_j$ reduces to the scalar factor $\ee^{\ii(\omega_j/\omega_0)\phi}$, and Eq.~(\ref{eq_mm_Ua}) becomes the multimode displacement $\prod_j\Dh_j(\beta^*_{m,j}\ee^{\ii\omega_j\phi/\omega_0})$. With $\Dh_j(\beta\ee^{\ii\alpha})=\Rh_j(\alpha)\Dh_j(\beta)\Rh_j^\dagger(\alpha)$ and $\Rh_j(\alpha)=\ee^{\ii\alpha\nh_j}$, the matrix elements of the multimode displacement operator are
\begin{align}\nonumber
\langle\nv'|\prod_j\Dh_j\big(\beta^*_{m,j}\ee^{\ii\omega_j\phi/\omega_0}\big)|\nv\rangle=\ee^{\ii(\mathcal N_{\nv'}-\mathcal N_\nv)\phi}\,\langle\nv'|\Dh(\bm\beta_m^*)|\nv\rangle,\qquad \Dh(\bm\beta_m^*)=\prod_j\Dh_j(\beta^*_{m,j}),
\end{align}
where $\Dh(\bm\beta_m^*)$ displaces the modes by $\bm\beta_m^*$, with $\bm\beta_m=\{\beta_{m,1},\beta_{m,2},\dots\}$ and $\langle\nv'|\Dh(\bm\beta_m^*)|\nv\rangle=\prod_j\langle n'_j|\Dh_j(\beta^*_{m,j})|n_j\rangle$ given by Eq.~(\ref{eq_Dmn}). As in Eq.~(\ref{eq_shift_z}), the phase $\ee^{\ii\Delta\phi}$ transforms $\langle z|s\rangle$ into $\langle z|s-\Delta\rangle$, where $\Delta=\mathcal N_{\nv'}-\mathcal N_\nv$ is not necessarily an integer. Inserting $1=\int dz\,|z\rangle\langle z|$, we obtain
\begin{align}\nonumber
\Uh_m\,|s\rangle\otimes|\nv\rangle
&=\sum_{\nv'}\langle\nv'|\Dh(\bm\beta_m^*)|\nv\rangle\int_{-\infty}^\infty dz\;\ee^{\ii(\mathcal N_{\nv'}-\mathcal N_\nv)\phi}\,\langle z|s\rangle\;|z\rangle\otimes|\nv'\rangle
\\\label{eq_mm_Uprod}
&=\sum_{\nv'}\langle\nv'|\Dh(\bm\beta_m^*)|\nv\rangle\;|s-(\mathcal N_{\nv'}-\mathcal N_\nv)\rangle\otimes|\nv'\rangle.
\end{align}
\end{widetext}
The scattering amplitudes are given by products of matrix elements of single-mode displacement operators, with the electron losing the energy $\hbar\omega_0(\mathcal N_{\nv'}-\mathcal N_\nv)$ gained by the light. The derivation of the electron propagation phase in Appendix~\ref{app_flight} holds for arbitrary real energy offsets, so that Eq.~(\ref{eq_W_product}) still applies and $\Wh(\theta_m)\,|s\rangle\otimes|\nv\rangle=\ee^{-\ii\theta_ms^2}\,|s\rangle\otimes|\nv\rangle$.

\subsection{Multimode electron--photon scattering amplitudes}\label{app_mm_amplitudes}

We apply the sequence of operators in Eq.~(\ref{eq_S}) to $|s\rangle\otimes|0\rangle$, as in Appendix~\ref{app_amplitudes}, and denote by $\nv^{(m)}$ the configuration after region $m$. Interaction in the first region yields $\sum_{\nv^{(1)}}\langle\nv^{(1)}|\Dh(\bm\beta_1^*)|0\rangle\,|s-\mathcal N_{\nv^{(1)}}\rangle\otimes|\nv^{(1)}\rangle$. The ensuing propagation multiplies each term by $\ee^{-\ii\theta_1(s-\mathcal N_{\nv^{(1)}})^2}$. Interaction in each subsequent region is described by Eq.~(\ref{eq_mm_Uprod}). After the last interaction region, we obtain
\begin{align}\label{eq_mm_joint}
\Sh\,|s\rangle\otimes|0\rangle=\sum_\nv A_\nv(s)\,|s-\mathcal N_\nv\rangle\otimes|\nv\rangle,
\end{align}
with the amplitudes
\begin{align}\nonumber
A_\nv(s)=&\sum_{\nv^{(1)},\dots,\nv^{(M-1)}}\prod_{m=1}^{M}\langle\nv^{(m)}|\Dh(\bm\beta_m^*)|\nv^{(m-1)}\rangle\prod_{m=1}^{M-1}\ee^{-\ii\theta_m(s-\mathcal N_{\nv^{(m)}})^2}
\\\label{eq_mm_An}
=&\;\langle\nv|\Dh(\bm\beta_M^*)\,\ee^{-\ii\theta_{M-1}(s-\hat{\mathcal N})^2}\cdots\Dh(\bm\beta_2^*)\,\ee^{-\ii\theta_1(s-\hat{\mathcal N})^2}\,\Dh(\bm\beta_1^*)|0\rangle,
\end{align}
where $\nv^{(0)}=0$ and $\nv^{(M)}=\nv$. These expressions generalize Eqs.~(\ref{eq_joint}) and (\ref{eq_An_sum}) by considering multimode displacements and replacing the photon number by the emitted energy. The electron energy loss is thus determined by the energy transferred to the light rather than the number of generated photons, so that only configurations of equal total optical energy leave a monochromatic electron in the same final state. By expanding the quadratic term in the exponent of the propagation operator in Eq.~(\ref{eq_mm_An}) and using Eq.~(\ref{eq_mm_T}), we obtain the propagation operator within the energy-conserving subspace as
\begin{widetext}
\begin{align}\nonumber
\ee^{-\ii\theta(s-\hat{\mathcal N})^2}=\ee^{-\ii\theta s^2}\,\Th(2\theta s/\omega_0)\,\ee^{-\ii\theta\hat{\mathcal N}^2},\qquad \hat{\mathcal N}^2=\sum_{j,k}\frac{\omega_j\omega_k}{\omega_0^2}\,\nh_j\nh_k.
\end{align}
The last factor contains self-Kerr phases for each mode and cross-Kerr phases for each mode pair, with strengths proportional to the product of their photon energies. For a single mode of frequency $\omega_0$, $\Th(2\theta s/\omega_0)=\Rh(2\theta s)$ corresponds to the shift $2\theta s$ of the Ramsey phase in Eq.~(\ref{eq_flight_kerr}). 

With $\beta_{m,j}=|\beta_{m,j}|\ee^{\ii\varphi_{m,j}}$, we write $\Dh_j(\beta^*_{m,j})=\Rh_j(-\varphi_{m,j})\Dh_j(|\beta_{m,j}|)\Rh_j(\varphi_{m,j})$, as in Appendix~\ref{app_amplitudes}. Noticing that the rotation operators commute with the propagation operators, which are diagonal in the multimode Fock basis, so that those on either side of the propagation operator following region $m$ combine into $\prod_j\Rh_j(\chi_{m,j})$, with the Ramsey phases $\chi_{m,j}=\varphi_{m+1,j}-\varphi_{m,j}$. In addition, the rotations $\Rh_j(\varphi_{1,j})$ leave the optical vacuum unchanged, and $\prod_j\Rh_j(-\varphi_{M,j})$ constitutes a final rotation. Equation~(\ref{eq_mm_An}) thus becomes
\begin{align}\label{eq_mm_An_kerr}
A_\nv(s)=\ee^{-\ii\Theta s^2}\,\ee^{-\ii\sum_j\varphi_{M,j}n_j}\,\langle\nv|\Dh(|\bm\beta_M|)\,\Kh_{M-1}(s)\cdots\Dh(|\bm\beta_2|)\,\Kh_1(s)\,\Dh(|\bm\beta_1|)|0\rangle,
\end{align}
\end{widetext}
with $|\bm\beta_m|=\{|\beta_{m,1}|,|\beta_{m,2}|,\dots\}$ and the multimode Kerr operators
\begin{align}\label{eq_mm_Kerr}
\Kh_m(s)=\exp\Big\{\ii\sum_j\Big(\chi_{m,j}+2\theta_ms\,\frac{\omega_j}{\omega_0}\Big)\nh_j-\ii\theta_m\hat{\mathcal N}^2\Big\}.
\end{align}
For a single mode of frequency $\omega_0$, these expressions reduce to Eqs.~(\ref{eq_An}) and (\ref{eq_Kerr}).

In contrast to the single-mode case, the periodicity with respect to $\theta_m$ discussed in Appendix~\ref{app_numerics} does not generally hold for nondegenerate optical modes.

\subsection{Optical density matrix and electron arrival time}\label{app_mm_light}

Proceeding as in Appendix~\ref{app_energyform} and using Eq.~(\ref{eq_mm_joint}), we consider an incident electron described by a density matrix $\rhoe=\int ds\,ds'\,\rho_{\rm e}(s,s')\,|s\rangle\langle s'|$ and obtain the optical density matrix
\begin{widetext}
\begin{align}\label{eq_mm_rho_energy}
\rho_{\nv\nv'}=&\int_{-\infty}^\infty ds'\;\rho_{\rm e}(s'+\mathcal N_\nv-\mathcal N_{\nv'},s')
\;A_\nv(s'+\mathcal N_\nv-\mathcal N_{\nv'}) \;A_{\nv'}^*(s'),
\end{align}
where only emission pathways leading to the same final electron energy can interfere upon tracing out the electron. When considering several modes, the total energies of two optical configurations can differ by much less than $\hbar\omega_0$. Optical coherence between configurations of different total energies then depends on the coherence of the incident electron between energy states separated by the corresponding energy difference \cite{HEK2023,paper433}.

According to Eq.~(\ref{eq_s_states}), the state $|\tau\rangle_{\rm e}=\int ds\,\ee^{\ii s\omega_0\tau}|s\rangle$ has the arrival phase $\phi=\omega_0\tau$, and thus describes an electron arriving at $\tau$, with ${}_{\rm e}\langle\tau'|\tau\rangle_{\rm e}=(2\pi/\omega_0)\,\delta(\tau-\tau')$. Using Eq.~(\ref{eq_mm_b}), we find $\bh^\nv|\tau\rangle_{\rm e}=\ee^{\ii\omega_0\tau\mathcal N_\nv}|\tau\rangle_{\rm e}$.

For a pure electron state, we write $|\psi_{\rm e}\rangle=\int ds\,\psi(s)\,|s\rangle=\int d\tau\,f(\tau)\,|\tau\rangle_{\rm e}$, with $\psi(s)=\int d\tau\,f(\tau)\,\ee^{\ii s\omega_0\tau}$, so that the arrival-time distribution is $P_{\rm e}(\tau)=(2\pi/\omega_0)|f(\tau)|^2$. We incorporate the factor $\ee^{-\ii\Theta s^2}$ in Eq.~(\ref{eq_mm_An_kerr}), which is common to all configurations, into a transformed electron wave function
$|\psi_{\rm e}^{(\Theta)}\rangle=\int ds\,\ee^{-\ii\Theta s^2}\psi(s)|s\rangle=\int d\tau\,f_\Theta(\tau)|\tau\rangle_{\rm e}$. We assume the electron energy width to be sufficiently small as to dismiss the remaining dependence of $A_\nv(s)$ on $s$, through the phases $2\theta_ms\,\omega_jn_j/\omega_0$ of Eq.~(\ref{eq_mm_Kerr}), over the width of $\psi(s)$ for the populated optical configurations. Then, writing $|s-\mathcal N_\nv\rangle=\bh^\nv|s\rangle$ in Eq.~(\ref{eq_mm_joint}), we find
\begin{align}\nonumber
\Sh\,|\psi_{\rm e}\rangle\otimes|0\rangle\approx\sum_\nv A_\nv(0)\,\bh^\nv|\psi_{\rm e}^{(\Theta)}\rangle\otimes|\nv\rangle=\int_{-\infty}^\infty d\tau\,f_\Theta(\tau)\,|\tau\rangle_{\rm e}\otimes\Th(\tau)|a\rangle,\qquad |a\rangle=\sum_\nv A_\nv(0)\,|\nv\rangle.
\end{align}
\end{widetext}
Here, $|a\rangle$ is an auxiliary vector in the optical Hilbert space, rather than the state of the generated light. Tracing out the electron, we obtain the optical density matrix
\begin{align}\nonumber
\rhol\approx\int_{-\infty}^\infty d\tau\,P_{\rm e}^{(\Theta)}(\tau)\;\Th(\tau)\,|a\rangle\langle a|\,\Th^\dagger(\tau),
\end{align}
where $P_{\rm e}^{(\Theta)}(\tau)=(2\pi/\omega_0)|f_\Theta(\tau)|^2$ is the arrival-time distribution associated with the transformed electron wave function after free propagation over the total dispersive length of the configuration, referred to a frame moving with velocity $v$. Within this approximation, for a uniform distribution $P_{\rm e}^{(\Theta)}(\tau)=1/\tau_{\rm w}$ over the interval $-\tau_{\rm w}/2\leq\tau\leq\tau_{\rm w}/2$ and zero otherwise, the optical density matrix elements reduce to
\begin{align}\nonumber
\rho_{\nv\nv'}=&A_\nv(0)\,A^*_{\nv'}(0)\,\frac{1}{\tau_{\rm w}}\int_{-\tau_{\rm w}/2}^{\tau_{\rm w}/2}d\tau\;\ee^{\ii\omega_0\tau(\mathcal N_\nv-\mathcal N_{\nv'})}
\\\nonumber
=&A_\nv(0)\,A^*_{\nv'}(0)\,{\rm sinc}\bigg[\frac{\omega_0\tau_{\rm w}}{2}(\mathcal N_\nv-\mathcal N_{\nv'})\bigg]
\\\label{eq_mm_rho_mono}
&\xrightarrow{\tau_{\rm w}\to\infty}\;A_\nv(0)\,A^*_{\nv'}(0)\;\delta_{\mathcal N_\nv,\mathcal N_{\nv'}}. 
\end{align}
For a discrete set of optical modes, the limit $\tau_{\rm w}\to\infty$ reproduces the optical density matrix obtained directly by tracing out a monochromatic electron in Eq.~(\ref{eq_mm_joint}). This density matrix is block-diagonal with respect to the total emitted energy, and coherence is preserved only between configurations of equal energy. For a single mode of frequency $\omega_0$, $\mathcal N_\nv=n$, and in this limit Eq.~(\ref{eq_mm_rho_mono}) reduces to Eq.~(\ref{eq_rho_mono}). For a continuum of optical frequencies, we use Eq.~(\ref{eq_mm_rho_energy}) with a normalizable incident electron state and take the continuum limit in the optical mode sums. We thus find that coherence between optical configurations of different total energies requires coherence between the corresponding incident electron energy states.

\subsection{Generation of multimode Fock states}\label{app_mm_fock}

For a monochromatic incident electron of kinetic energy $\mathcal{E}_0$, Eq.~(\ref{eq_mm_rho_mono}) yields the probability $\langle\nv|\rhol|\nv\rangle=|A_\nv(0)|^2$ of generating a given Fock configuration $\nv$. The probability of generating a total number $N$ of photons is then
\begin{align}\label{eq_mm_PN}
P_N=\sum_{\nv:\,N_\nv=N}|A_\nv(0)|^2.
\end{align}
More generally, for an arbitrary incident electron state, Eq.~(\ref{eq_mm_rho_energy}) yields
\begin{align}\nonumber
P_N=\int_{-\infty}^\infty ds\,p_0(s)\sum_{\nv:\,N_\nv=N}|A_\nv(s)|^2,
\end{align}
irrespective of the coherence between different incident electron energy states. For a monochromatic incident electron of kinetic energy $\mathcal{E}_0$, the probability of finding all $N$ photons in mode $j$, with all other modes empty, is
\begin{align}\label{eq_mm_PNj}
P_N^{(j)}=|A_{N{\bf e}_j}(0)|^2,
\end{align}
corresponding to the term in Eq.~(\ref{eq_mm_PN}) with the configuration $N{\bf e}_j$, in which $n_j=N$ and $n_k=0$ for $k\neq j$.
We note that $P_N$ accounts for all optical configurations containing $N$ photons, irrespective of their spectral coherence. For a continuum of optical modes, the generation of a pure Fock state in a designated optical wavepacket additionally requires that correlations between the optical frequencies and the final electron energy do not substantially reduce coherence within the wavepacket, as described by Eq.~(\ref{eq_mm_rho_energy}).

\subsection{Generation of multimode NOON states}\label{app_mm_noon}

We consider two waveguides, $\nu=1,2$, supporting modes $\ah_{\nu,j}$ of matched frequencies $\omega_j$, with $j$ identifying the corresponding modes in the two waveguides. Appendices~\ref{app_mm_regions}-\ref{app_mm_light} can be applied upon replacing $j$ by $(\nu,j)$, that is, a configuration $(\nv_1,\nv_2)$ specifies the photon numbers in both waveguides, $\hat{\mathcal N}=\sum_{\nu,j}(\omega_j/\omega_0)\,\nh_{\nu,j}$, $\Th(\tau)$ introduces the same time delay in both waveguides, and the optical density matrix for a monochromatic incident electron of kinetic energy $\mathcal{E}_0$ follows from Eq.~(\ref{eq_mm_rho_mono}) as
\begin{align}\nonumber
\langle\nv_1,\nv_2|\rhol|\nv'_1,\nv'_2\rangle
=&\;\psi_0(\nv_1,\nv_2)\,
\psi_0^*(\nv'_1,\nv'_2)\;\delta_{\mathcal N_{\nv_1}+\mathcal N_{\nv_2},
\mathcal N_{\nv'_1}+\mathcal N_{\nv'_2}},
\end{align}
where $\psi_s(\nv_1,\nv_2)$ are the scattering amplitudes for the two-waveguide configuration.

Proceeding as in Appendix~\ref{app_seq} with Eq.~(\ref{eq_mm_Uprod}), the first stage yields $\sum_{\nv_1}A^{(1)}_{\nv_1}(s)\,|s-\mathcal N_{\nv_1}\rangle\otimes|\nv_1,0\rangle$, propagation across the gap contributes the phase factor $\ee^{-\ii\thg(s-\mathcal N_{\nv_1})^2}$, while the second stage leaves $\nv_1$ unchanged and acts on each component as for a single waveguide and incident electron energy offset $s-\mathcal N_{\nv_1}$. We thus obtain
\begin{align}\label{eq_mm_seq}
\psi_s(\nv_1,\nv_2)=A^{(1)}_{\nv_1}(s)\,\ee^{-\ii\thg(s-\mathcal N_{\nv_1})^2}A^{(2)}_{\nv_2}(s-\mathcal N_{\nv_1}),
\end{align}
where $A^{(\nu)}_\nv$ are the amplitudes of Eq.~(\ref{eq_mm_An}) for waveguide $\nu$. Equation~(\ref{eq_seq}) thus generalizes to a configuration in which the total photon energy in the first waveguide, rather than just the photon number, controls the interaction with the second waveguide.

A designated NOON state shared by two multimode waveguides can be written as
\begin{align}\label{eq_mm_noon_target}
|T_\Phi\rangle=\frac{|\Phi\rangle_1|0\rangle_2+\ee^{\ii\varphi}\,|0\rangle_1|\Phi\rangle_2}{\sqrt2},
\end{align}
where $|\Phi\rangle$ is a normalized $N$-photon state in either waveguide. To characterize the generation of NOON states irrespective of the spectral distribution of the photons, we introduce the probabilities of finding all $N$ photons in either waveguide, with the other one in the vacuum state, that is,
\begin{align}\nonumber
P(N,0)&=\sum_{\nv:\,N_\nv=N}\langle\nv,0|\rhol|\nv,0\rangle,
\\\nonumber
P(0,N)&=\sum_{\nv:\,N_\nv=N}\langle0,\nv|\rhol|0,\nv\rangle.
\end{align}
Because we consider matched mode frequencies in the two waveguides, the configurations $|\nv,0\rangle$ and $|0,\nv\rangle$ carry the same total optical energy and thus leave a monochromatic electron in the same final state. Consequently, coherence between these configurations can survive the trace over the electron. Summing over the spectral configurations, we obtain the fidelity with respect to a NOON state in the path degrees of freedom, maximized over the relative phase $\varphi$, as
\begin{align}\nonumber
F_{\rm path}=\frac12\Big[P(N,0)+P(0,N)+2|C_N|\Big],
\end{align}
where
\begin{align}\nonumber
C_N=\sum_{\nv:\,N_\nv=N}\langle\nv,0|\rhol|0,\nv\rangle.
\end{align}
This fidelity provides a measure of the coherence between the two waveguides, irrespective of the degree of coherence between different spectral configurations. Here, we retain the original normalization of the optical density matrix, without post-selection of the photon number or distribution between waveguides. For monochromatic incident electrons of kinetic energy $\mathcal{E}_0$, we find
\begin{align}\nonumber
P(N,0)&=\sum_{\nv:\,N_\nv=N}|\psi_0(\nv,0)|^2,
\\\nonumber
P(0,N)&=\sum_{\nv:\,N_\nv=N}|\psi_0(0,\nv)|^2,
\\\nonumber
C_N&=\sum_{\nv:\,N_\nv=N}\psi_0(\nv,0)\psi_0^*(0,\nv).
\end{align}
The path fidelity $F_{\rm path}$ constitutes an upper bound to the fidelity with respect to any designated state of the form given by Eq.~(\ref{eq_mm_noon_target}).

For a designated NOON state $|T_j\rangle$ with all $N$ photons in mode $j$ [Eq.~(\ref{eq_mm_noon_target}) with $|\Phi\rangle=|N{\bf e}_j\rangle$], both Fock components carry the same energy $N\hbar\omega_j$. Consequently, for monochromatic incident electrons of kinetic energy $\mathcal{E}_0$, the fidelity obtained from the optical density matrix and maximized over $\varphi$ reduces to
\begin{align}\label{eq_mm_Fnoonj}
F^{(j)}=\max_\varphi\langle T_j|\rhol|T_j\rangle=\frac12\Big[|\psi_0(N{\bf e}_j,0)|+|\psi_0(0,N{\bf e}_j)|\Big]^2.
\end{align}
For the sequential configuration, Eq.~(\ref{eq_mm_seq}) at $s=0$ gives
\begin{align}\nonumber
P(N,0)&=\sum_{\nv:\,N_\nv=N}\big|A^{(1)}_\nv(0)\big|^2\,\big|A^{(2)}_0(-\mathcal N_\nv)\big|^2,
\\\nonumber
P(0,N)&=\big|A^{(1)}_0(0)\big|^2\sum_{\nv:\,N_\nv=N}\big|A^{(2)}_\nv(0)\big|^2,
\\\nonumber
C_N&=\big[A^{(1)}_0(0)\big]^*\sum_{\nv:\,N_\nv=N}A^{(1)}_\nv(0)\;\ee^{-\ii\thg\mathcal N_\nv^2}\,A^{(2)}_0(-\mathcal N_\nv)\,\big[A^{(2)}_\nv(0)\big]^*.
\end{align}
In the same way, Eq.~(\ref{eq_mm_Fnoonj}) becomes
\begin{align}\nonumber
F^{(j)}=\frac12\Big[|A^{(1)}_0(0)|\,|A^{(2)}_{N{\bf e}_j}(0)|+|A^{(1)}_{N{\bf e}_j}(0)|\,|A^{(2)}_0(-N\omega_j/\omega_0)|\Big]^2,
\end{align}
which, for one mode of frequency $\omega_0$ per waveguide, reduces to Eq.~(\ref{eq_Fnoon}).

\section{Effect of optical losses during propagation}\label{app_losses}

We now account for optical losses during propagation between consecutive interaction regions by introducing a master equation for the combined electron--photon state, thus relaxing assumption {\it (ii)} of Appendix~\ref{app_assump}. Besides reducing the photon population, optical losses modify the relation between the electron energy and the number of photons remaining in the waveguide, therefore affecting interference between electron--photon scattering pathways upon subsequent interaction. Throughout this Appendix, we assume perfect spectral overlap of the optical modes sampled at consecutive interaction regions, so that propagation losses reduce the population of the same optical mode without modifying its normalized spectral profile.

\subsection{Optical loss operators}\label{app_loss_channel}

To reach interaction region $m+1$ together with the electron, the light emitted at region $m$ must travel along the guide for the electron propagation time $t_m=d_{m,m+1}/v$ [i.e., over the length $L_m=(v_{\rm d}/v)\,d_{m,m+1}$, where $v_{\rm d}$ is the group velocity in this guide]. In a frame moving with velocity $v$ (Appendix~\ref{app_flight}), the electron evolves between interaction regions under the quadratic term of its dispersion relation, $\Hh_{\rm f}=\hbar^2(\qh-q_0)^2/2m^*=\hbar\,(\theta_m/t_m)\,\sh^2$, which produces $\Wh(\theta_m)$ (Appendix~\ref{app_flight}), while the population of the guided mode decays at a rate $\kappa$ through coupling to a reservoir whose thermal population is negligible at room temperature for $\hbar\omega_0=0.8$\,eV. In the Born-Markov approximation, the joint electron-photon density matrix $\hat\varrho$ obeys
\begin{align}\nonumber
\frac{d\hat\varrho}{dt}=-\frac{\ii}{\hbar}\big[\Hh_{\rm f},\hat\varrho\big]+\kappa\Big(\ah\hat\varrho\ahd-\frac12\,\nh\hat\varrho-\frac12\,\hat\varrho\nh\Big)\equiv\mathcal L_{\rm f}\hat\varrho+\mathcal L_\kappa\hat\varrho.
\end{align}
Since $\mathcal L_{\rm f}$ acts only on the electron and $\mathcal L_\kappa$ only on the light, the two generators commute, and $\ee^{(\mathcal L_{\rm f}+\mathcal L_\kappa)t_m}=\ee^{\mathcal L_\kappa t_m}\ee^{\mathcal L_{\rm f}t_m}$. Counting $t$ from the exit of interaction region $m$, propagation $m$ therefore gives
\begin{align}\nonumber
\hat\varrho(t_m)=\Lambda_m\big[\Wh(\theta_m)\,\hat\varrho(0)\,\Wh^\dagger(\theta_m)\big]
\end{align}
[i.e., lossless propagation, $\ee^{\mathcal L_{\rm f}t_m}\hat\varrho=\Wh(\theta_m)\hat\varrho\,\Wh^\dagger(\theta_m)$, followed by the optical loss channel $\Lambda_m=\ee^{\mathcal L_\kappa t_m}$].

To obtain $\Lambda_m=\ee^{\mathcal L_\kappa t_m}$, we split the dissipator, $\ee^{\mathcal L_\kappa t}=\ee^{(\mathcal L_0+\mathcal L_1)t}$, defining
\begin{align}\nonumber
\mathcal L_0\hat\varrho=-\frac{\kappa}{2}\big(\nh\hat\varrho+\hat\varrho\nh\big),\qquad\mathcal L_1\hat\varrho=\kappa\,\ah\hat\varrho\ahd.
\end{align}
The term $\mathcal L_0$ does not change the photon number. It gives $\ee^{\mathcal L_0\tau}\hat\varrho=\ee^{-\kappa\tau\nh/2}\hat\varrho\,\ee^{-\kappa\tau\nh/2}$, so that the population of $|n\rangle$ decays as $\ee^{-\kappa n\tau}$. The term $\mathcal L_1$ transfers the population of $|n\rangle$ to $|n-1\rangle$ at the rate $\kappa n$ (i.e., it describes the escape of one photon, which is a quantum jump). Treating $\mathcal L_1\hat\varrho$ as a source term in $d\hat\varrho/dt=\mathcal L_0\hat\varrho+\mathcal L_1\hat\varrho$, the solution $\hat\varrho(t)=\ee^{(\mathcal L_0+\mathcal L_1)t}\hat\varrho(0)$ obeys
\begin{align}\nonumber
\hat\varrho(t)=\ee^{\mathcal L_0t}\hat\varrho(0)+\int_0^td\tau\;\ee^{\mathcal L_0(t-\tau)}\mathcal L_1\hat\varrho(\tau),
\end{align}
as can be directly verified by differentiation. Inserting this expression for $\hat\varrho(\tau)$ into its own right-hand side gives
\begin{widetext}
\begin{align}\nonumber
\hat\varrho(t)=\ee^{\mathcal L_0t}\hat\varrho(0)+\int_0^td\tau_1\,\ee^{\mathcal L_0(t-\tau_1)}\mathcal L_1\,\ee^{\mathcal L_0\tau_1}\hat\varrho(0)+\int_0^td\tau_2\int_0^{\tau_2}d\tau_1\,\ee^{\mathcal L_0(t-\tau_2)}\mathcal L_1\,\ee^{\mathcal L_0(\tau_2-\tau_1)}\mathcal L_1\,\hat\varrho(\tau_1).
\end{align}
The first two terms contain only $\hat\varrho(0)$, and each further insertion into the last term adds one jump, with ordered times $0<\tau_1<\tau_2<\cdots<t$. Repeating the insertion, we obtain
\begin{align}\label{eq_loss_dyson}
\ee^{(\mathcal L_0+\mathcal L_1)t}=\sum_{k\ge0}\int_{0<\tau_1<\cdots<\tau_k<t}d\tau_1\cdots d\tau_k\;\ee^{\mathcal L_0(t-\tau_k)}\mathcal L_1\,\ee^{\mathcal L_0(\tau_k-\tau_{k-1})}\mathcal L_1\cdots\ee^{\mathcal L_0(\tau_2-\tau_1)}\mathcal L_1\,\ee^{\mathcal L_0\tau_1},
\end{align}
\end{widetext}
where the term $k=0$ is $\ee^{\mathcal L_0t}$. Read from right to left, the $k$th term describes the histories in which $k$ photons escape, at the times $\tau_1<\cdots<\tau_k$, including the attenuation undergone between consecutive quantum jumps. The expansion is exact, and for a state with at most $n$ photons, the terms with $k>n$ vanish.

To evaluate Eq.~(\ref{eq_loss_dyson}), we rearrange the operators by placing all quantum-jump operators to the right of the attenuation operators. For any function $f$, $\ah f(\nh)=f(\nh+1)\,\ah$, since both sides give $f(n)\sqrt{n}\,|n-1\rangle$ when applied to $|n\rangle$, and, taking the adjoint, $f(\nh)\,\ahd=\ahd f(\nh+1)$. With $f(\nh)=\ee^{-\kappa\tau\nh/2}$, we find
\begin{align}\label{eq_loss_swap}
\mathcal L_1\ee^{\mathcal L_0\tau}\hat\varrho=\ee^{-\kappa\tau}\,\ee^{\mathcal L_0\tau}\mathcal L_1\hat\varrho.
\end{align}
In the $k$th term of Eq.~(\ref{eq_loss_dyson}), we first use Eq.~(\ref{eq_loss_swap}) to move the jump at $\tau_1$ through $\ee^{\mathcal L_0\tau_1}$, which gives the factor $\ee^{-\kappa\tau_1}$. The resulting attenuation operators are then placed to the right of the quantum-jump operator at $\tau_2$, which is moved in the same way with the factor $\ee^{-\kappa\tau_2}$, and so on, until all attenuations merge into $\ee^{\mathcal L_0t}$.

The $k$th term is therefore $\ee^{\mathcal L_0t}\mathcal L_1^k$ times the integral of $\ee^{-\kappa(\tau_1+\cdots+\tau_k)}$ over the ordered times. Since this integrand is symmetric in the $\tau_j$, each of the $k!$ orderings of the times gives the same contribution to its integral ($k$ times) over $[0,t]$, so that the integral over the ordered times is $(1/k!)\left(\int_0^td\tau\,\ee^{-\kappa\tau}\right)^k$ and
\begin{align}\nonumber
\ee^{\mathcal L_\kappa t}=\ee^{\mathcal L_0t}\sum_{k\ge0}\frac{1}{k!}\left(\frac{1-\ee^{-\kappa t}}{\kappa}\right)^k\mathcal L_1^k.
\end{align}
Defining the transmission $\eta_m=\ee^{-\kappa t_m}$, we have $\ee^{\mathcal L_0t_m}\hat\varrho=\eta_m^{\nh/2}\hat\varrho\,\eta_m^{\nh/2}$ and $\mathcal L_1^k\hat\varrho=\kappa^k\ah^k\hat\varrho\,\hat a^{\dagger k}$, so that the factors $\kappa^k$ cancel and $\Lambda_m$ takes the Kraus form \cite{ISS2011}
\begin{widetext}
\begin{align}\label{eq_loss_kraus}
\Lambda_m[\hat\varrho]=\ee^{\mathcal L_\kappa t_m}\hat\varrho=\sum_{k\ge0}\hat J^{(m)}_k\,\hat\varrho\,\hat J^{(m)\dagger}_k,\qquad \hat J^{(m)}_k=\sqrt{\frac{(1-\eta_m)^k}{k!}}\;\eta_m^{\nh/2}\,\ah^k,\qquad \langle n-k|\hat J^{(m)}_k|n\rangle=\sqrt{\binom{n}{k}\,\eta_m^{n-k}(1-\eta_m)^k},
\end{align}
\end{widetext}
so that each photon is transmitted independently with probability $\eta_m$, $k$ being the number of lost photons. For a propagation loss $a$ (in dB per unit length), $\eta_m=10^{-aL_m/10}$, with $L_m=(v_{\rm d}/v)(z_T/2\pi)\,\theta_m$. Since the light travels the length $L_m=v_{\rm d}t_m$ during the free electron propagation, $\ee^{-\kappa t_m}=10^{-aL_m/10}$ [i.e., $\kappa=(\ln10/10)\,a\,v_{\rm d}$]. In what follows, we denote by $\epsilon_m=1-\eta_m$ the probability of losing a photon during propagation between interaction regions $m$ and $m+1$.

\subsection{Generation of Fock states in the presence of losses}\label{app_loss_fock}

The electron traverses alternating regions of interaction and free propagation. Denoting by $\hat\varrho_m$ the joint state after region $m$, we have $\hat\varrho_1=\Uh(\beta_1)\big(\rhoe\otimes|0\rangle\langle0|\big)\Uh^\dagger(\beta_1)$ and
\begin{align}\nonumber
\hat\varrho_{m+1}=\Uh(\beta_{m+1})\,\Lambda_m\big[\Wh(\theta_m)\,\hat\varrho_m\,\Wh^\dagger(\theta_m)\big]\,\Uh^\dagger(\beta_{m+1})
\end{align}
where $\Lambda_m$ accounts for optical losses during propagation $m$ (Appendix~\ref{app_loss_channel}). The density matrix of the light is obtained by tracing out the electron after the last interaction region, $\rhol={\rm Tr}_{\rm e}\,\hat\varrho_M$. Without losses ($\Lambda_m=1$), this is Eq.~(\ref{eq_rho_def}), with the scattering operator $\Sh$ of Eq.~(\ref{eq_S}). For a monochromatic electron, the interaction regions and the free propagations conserve the sum $s+n$ of the electron energy offset and the photon number [Eqs.~(\ref{eq_U_product}) and (\ref{eq_W_product})], whereas a loss lowers $n$ at fixed $s$.  When $\ell$ photons have been lost, and $n$ photons are in the guide, the electron, which enters with $s=0$, has therefore lost $\ell+n$ quanta (i.e., it is in the state $|{-\ell-n}\rangle$). Moreover, every Kraus operator lowers the ket and the bra by the same number of photons, so that histories with different numbers $\ell$ of lost photons never interfere. The joint state therefore takes the form
\begin{align}\label{eq_loss_blocks}
\hat\varrho=\sum_{\ell\ge0}\;\sum_{n,n'\ge0}\rho^{(\ell)}_{nn'}\,|{-\ell-n}\rangle\langle{-\ell-n'}|\otimes|n\rangle\langle n'|,
\end{align}
where $\rhol^{(\ell)}$ is an auxiliary matrix with elements $\rho^{(\ell)}_{nn'}$ representing the block of the combined electron--photon density matrix associated with the loss of $\ell$ photons. Its trace gives the probability of losing $\ell$ photons. We stress that $\rhol^{(\ell)}$ is not the optical density matrix obtained upon tracing out the electron. Applied to the states $|{-\ell-n}\rangle\otimes|n\rangle$ of block $\ell$, Eqs.~(\ref{eq_U_product}) and (\ref{eq_W_product}) with $s=-\ell-n$ show that interaction within a given block is represented by the matrix elements of $\Dh(\beta^*)$, while subsequent electron propagation introduces a phase factor $\ee^{-\ii\theta(\ell+n)^2}$. In contrast, $\hat J_k$ lowers the photon number by $k$ without changing the electron: it takes $|{-\ell-n}\rangle\otimes|n\rangle$ to $|{-(\ell+k)-(n-k)}\rangle\otimes|n-k\rangle$ (i.e., from block $\ell$ to block $\ell+k$). Each operation therefore preserves the form of Eq.~(\ref{eq_loss_blocks}), with
\begin{widetext}
\begin{align}\label{eq_loss_rec}
\rhol^{(\ell)}\xrightarrow{\;\mathcal U_m\;}\Dh(\beta_m^*)\,\rhol^{(\ell)}\,\Dh^\dagger(\beta_m^*),\qquad
\rhol^{(\ell)}\xrightarrow{\;\mathcal W_m\;}\ee^{-\ii\theta_m(\ell+\nh)^2}\,\rhol^{(\ell)}\,\ee^{\ii\theta_m(\ell+\nh)^2},\qquad
\rhol^{(\ell)}\xrightarrow{\;\Lambda_m\;}\sum_{k=0}^{\ell}\hat J^{(m)}_k\,\rhol^{(\ell-k)}\,\hat J^{(m)\dagger}_k,
\end{align}
where $\mathcal U_m$ and $\mathcal W_m$ denote interaction region $m$ and free propagation $m$, respectively, starting from $\rhol^{(0)}=|0\rangle\langle0|$. Tracing out the electron in Eq.~(\ref{eq_loss_blocks}), we use $\langle{-\ell-n'}|{-\ell-n}\rangle=\delta_{nn'}$ to obtain the optical density matrix $\rhol=\sum_nP_n|n\rangle\langle n|$, with $P_n=\sum_\ell\langle n|\rhol^{(\ell)}|n\rangle$ after the last interaction region.

The propagation phase depends on $\ell+n$, the total number of quanta emitted by the electron, including photons that have subsequently been lost during optical propagation. In block $\ell$, the electron energy during propagation $m$ is $-\ell-n$, as for a lossless electron with offset $s=-\ell$, so that Eq.~(\ref{eq_flight_kerr}) with $s=-\ell$ gives $\ee^{-\ii\theta_m(\ell+\nh)^2}=\ee^{-\ii\theta_m\ell^2}\,\Kh(\theta_m,-2\theta_m\ell)$. The phase $\ee^{-\ii\theta_m\ell^2}$ is the same for all photon numbers and cancels between the ket and the bra in $\rhol^{(\ell)}$. As in Appendix~\ref{app_amplitudes}, we then move the phases of the couplings into the Kerr operators, which remains possible with losses. Using again $\ah f(\nh)=f(\nh+1)\,\ah$, we have $\hat J_k\Rh(\varphi)=\ee^{\ii k\varphi}\Rh(\varphi)\hat J_k$, and the factor $\ee^{\ii k\varphi}$ cancels between the ket and the bra in $\hat J_k\rhol^{(\ell)}\hat J_k^\dagger$. Free propagation $m$ thus acts in block $\ell$ as the Kerr operator $\Kh(\theta_m,\chi_m-2\theta_m\ell)=\Kh_m(-\ell)$. In other words, the effective Kerr operator in a block with $\ell$ lost photons is that obtained for an incident electron of energy offset $s=-\ell$ in the absence of losses [Eq.~(\ref{eq_An_ramsey})]. Physically, the electron has emitted $\ell$ more quanta than the guide contains, so it is slower and reaches subsequent interaction regions later, shifting the Ramsey phases of subsequent free propagations by $-2\theta_m\ell$ and detuning the interference that builds up the designated state.

Expanding every channel $\Lambda_m$ in its Kraus operators allows us to express the evolution as a sum over different sequences of photon loss events, labeled by ${\bf k}=(k_1,\dots,k_{M-1})$, where $k_m$ is the number of photons lost during free propagation $m$. We obtain the joint probability $|A^{\bf k}_n|^2$ for the loss record ${\bf k}$ combined with $n$ surviving photons, with
\begin{align}\nonumber
A^{\bf k}_n=\langle n|\Dh(|\beta_M|)\,\hat J^{(M-1)}_{k_{M-1}}\Kh_{M-1}(-\ell_{M-2})\cdots\Dh(|\beta_2|)\,\hat J^{(1)}_{k_1}\Kh_1(0)\,\Dh(|\beta_1|)|0\rangle.
\end{align}
\end{widetext}
In this expression, interaction region $m$ applies $\Dh(|\beta_m|)$, the phases of the couplings being in the Kerr operators, and free propagation $m$ applies the Kerr operator $\Kh_m(-\ell_{m-1})$, shifted by the number $\ell_{m-1}=k_1+\dots+k_{m-1}$ of photons lost in the previous free propagations (with $\ell_0=0$), followed by the loss $\hat J^{(m)}_{k_m}$ of $k_m$ photons. Different histories add incoherently, so that
\begin{align}\nonumber
P_n=\sum_{\bf k}\big|A^{\bf k}_n\big|^2.
\end{align}
In writing $A_n^{\bf k}$, we have dismissed phases that do not affect these probabilities.

\subsection{Generation of NOON states in the presence of losses}\label{app_loss_noon}

We now consider the sequential two-waveguide configuration of Appendix~\ref{app_seq}, in which the electron first crosses the $M_1$ interaction regions of stage 1, which couple it to guide 1, and then the $M_2$ regions of stage 2, which couple it to guide 2. Each guide has its own loss channel, given by Eq.~(\ref{eq_loss_kraus}) with $\ah\to\ah_\nu$ and with the transmissions $\eta^{(\nu)}_m$ of the sections of guide $\nu$, and $\ell$ now counts the photons lost from both guides. The interaction regions and the free propagations conserve $s+n_1+n_2$ (Appendix~\ref{app_two_ladder}), whereas a loss from either guide lowers $n_1+n_2$ at fixed $s$. As in Eq.~(\ref{eq_loss_blocks}), the joint state therefore takes the form
\begin{widetext}
\begin{align}\label{eq_loss_blocks2}
\hat\varrho=\sum_{\ell\ge0}\;\sum_{n_1,n_2,n'_1,n'_2}\rho^{(\ell)}_{n_1n_2,n'_1n'_2}\,|{-\ell-n_1-n_2}\rangle\langle{-\ell-n'_1-n'_2}|\otimes|n_1,n_2\rangle\langle n'_1,n'_2|,
\end{align}
\end{widetext}
where the auxiliary matrix $\rhol^{(\ell)}$ of elements $\rho^{(\ell)}_{n_1n_2,n'_1n'_2}$ represents the block of the combined electron--photon density matrix associated with the loss of $\ell$ photons. As in Eq.~(\ref{eq_loss_rec}), an interaction region $m$ within stage $\nu$ applies $\Dh_\nu(\beta^{(\nu)*}_m)$ to guide $\nu$, free propagation $m$ of stage $\nu$ multiplies each state by $\ee^{-\ii\theta^{(\nu)}_m(\ell+n_1+n_2)^2}$, and the loss of $k$ photons from guide $\nu$ applies $\hat J_k$ to this guide and takes block $\ell$ to block $\ell+k$, starting from $\rhol^{(0)}=|0,0\rangle\langle0,0|$.

During stage 1, guide 2 is empty, so that the free-propagation phase reduces to $\ee^{-\ii\theta^{(1)}_m(\ell+n_1)^2}$ and guide 1 evolves as the single guide of Appendix~\ref{app_loss_fock}. The free gap propagation multiplies each state by $\ee^{-\ii\thg(\ell+n_1)^2}$. With losses, $\thg$ therefore affects $F$ through the phase $\ee^{-\ii\thg(N^2+2N\ell)}$ between $n_1=N$ and $n_1=0$. We take $\thg=0$ (Table~\ref{tab_noon_params}). During stage 2, guide 1 is no longer coupled to the electron. A photon lost from guide 1 then lowers $n_1$ by one and raises $\ell$ by one, which leaves $\ell+n_1$, and hence the free-propagation phases, unchanged. These losses therefore commute with all subsequent operations and are equivalent to losses at the output. For guide 2, $(\ell+n_1+n_2)^2=(\ell+n_1)^2+2(\ell+n_1)n_2+n_2^2$, so that free propagation $m$ of stage 2 acts on guide 2 as the Kerr operator $\Kh\big[\theta^{(2)}_m,\chi^{(2)}_m-2\theta^{(2)}_m(\ell+n_1)\big]$, up to the phase $\ee^{-\ii\theta^{(2)}_m(\ell+n_1)^2}$, which does not depend on $n_2$ but differs between $n_1=N$ and $n_1=0$ by $\ee^{-\ii\theta^{(2)}_m(N^2+2N\ell)}$, so that, like the free gap propagation, it enters the coherence of the two NOON components. As in Eq.~(\ref{eq_seq}), interaction with waveguide 2 in a block characterized by $\ell$ and $n_1$ is described by the effective operators for an electron of energy offset $-(\ell+n_1)$. Loss of a photon from waveguide 2 therefore introduces an additional shift $-2\theta^{(2)}_m$ in the Ramsey phases of subsequent interactions, whereas loss from waveguide 1 again leaves the sum $\ell+n_1$ unchanged.

Tracing out the electron in Eq.~(\ref{eq_loss_blocks2}), the electron states $|{-\ell-n_1-n_2}\rangle$ and $|{-\ell-n'_1-n'_2}\rangle$ are orthogonal unless $n_1+n_2=n'_1+n'_2$, so that the reduced light density matrix
\begin{align}\nonumber
\rhol=\sum_{\ell\ge0}\;\sum_{n_1+n_2=n'_1+n'_2}\rho^{(\ell)}_{n_1n_2,n'_1n'_2}\,|n_1,n_2\rangle\langle n'_1,n'_2|
\end{align}
preserves coherence only between states of the same total photon number, as in the absence of losses (Appendix~\ref{app_two_ladder}). Both components of the designated state $|T\rangle=(|N,0\rangle+\ee^{\ii\varphi}|0,N\rangle)/\sqrt2$ have $N$ photons, so that coherence between them within a given loss block can survive the trace over the electron. We thus obtain
\begin{align}\nonumber
\langle T|\rhol|T\rangle=\frac12\big[P(N,0)+P(0,N)\big]+{\rm Re}\big\{\ee^{\ii\varphi}C\big\},
\end{align}
where $P(N,0)=\langle N,0|\rhol|N,0\rangle$ and $P(0,N)=\langle0,N|\rhol|0,N\rangle$ are the populations of the two components, and $C=\langle N,0|\rhol|0,N\rangle$ is their coherence. Maximizing over the relative phase $\varphi$ of the target, as in Appendix~\ref{app_noon}, gives
\begin{widetext}
\begin{align}\label{eq_loss_Fnoon}
F_{\rm max}=\frac12\big[P(N,0)+P(0,N)\big]+|C|,\qquad P(N,0)=\sum_\ell\rho^{(\ell)}_{N0,N0},\quad P(0,N)=\sum_\ell\rho^{(\ell)}_{0N,0N},\quad C=\sum_\ell\rho^{(\ell)}_{N0,0N},
\end{align}
\end{widetext}
with the elements $\rho^{(\ell)}_{n_1n_2,n'_1n'_2}$ taken after the last interaction region. We characterize the coherence between the two designated Fock components through the normalized quantity
\begin{align}\nonumber
g=|C|/[P(N,0)\,P(0,N)]^{1/2},
\end{align}
which satisfies $0\leq g\leq1$ when both populations are nonzero. Without losses, the $N$-photon block of the optical density matrix is associated with a pure state, so that $g=1$ and Eq.~(\ref{eq_loss_Fnoon}) reduces to Eq.~(\ref{eq_Fnoon}).

\begin{figure*}[tbp] \centering\includegraphics[width=\textwidth]{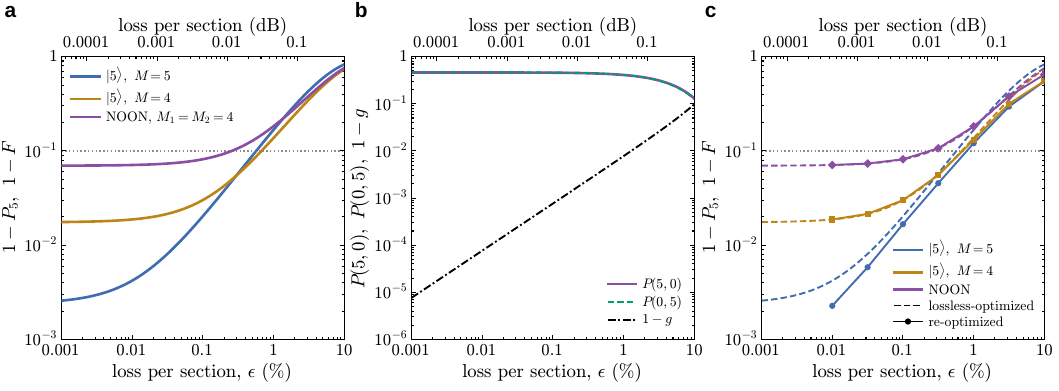}
\caption{\textbf{Effect of optical losses during propagation between interaction regions.}
\textbf{a},~Infidelities $1-P_5$ for the five-photon Fock states generated in the configurations of Table~\ref{tab_fock_params} with $M=5$ (blue) and $M=4$ (gold), and $1-F$ for the five-photon NOON state generated in the configuration of Table~\ref{tab_noon_params} (purple), as a function of the photon loss probability $\epsilon$, taken to be the same in all propagation sections. For the NOON state, we maintain the relative phase between the two guided modes at the value optimized in the absence of losses. In all cases, we neglect losses after the last interaction region of each waveguide.
\textbf{b},~Populations $P(5,0)$ (solid curve) and $P(0,5)$ (dashed curve) of the two designated NOON-state components, along with the departure from unit normalized coherence, $1-g$ (dash-dotted curve), where $g=|C|/\sqrt{P(5,0)P(0,5)}$, with $C$ given by Eq.~(\ref{eq_loss_Fnoon}).
\textbf{c},~Same as \textbf{a}, but comparing the configurations optimized in the absence of losses (dashed curves) with those re-optimized for each value of $\epsilon$ (symbols), including adjustment of the relative phase between the guided modes for the NOON state. The optimization follows the procedure described in Appendix~\ref{app_numerics}, now incorporating optical losses.
The upper horizontal axes give the optical loss per propagation section in dB, $-10\log_{10}(1-\epsilon)$. Horizontal dotted lines in \textbf{a} and \textbf{c} indicate a fidelity of 0.90.}
\label{FigS_losses}
\end{figure*}

Fig.~\ref{FigS_losses} shows the probability $P_5$ and the fidelity $F$ obtained in this way for the devices of Tables~\ref{tab_fock_params} and \ref{tab_noon_params}, with the same loss $\epsilon$ in all sections, together with those of devices re-optimized at each $\epsilon$. For a uniform attenuation per unit length, this choice overestimates the losses in the shorter sections if $\epsilon$ is taken to be the loss in the longest one. At small losses, the reduction in NOON-state fidelity mainly originates in the decrease in the populations of the two designated Fock components, which retain a high degree of mutual coherence (Fig.~\ref{FigS_losses}b).

\section{Tolerance to parameter variations and recoil within interaction regions}\label{app_robust}

We examine the tolerance of the configurations in Tables~\ref{tab_fock_params} and \ref{tab_noon_params} to variations in the optimized interaction parameters and further assess the effect of electron recoil within interaction regions of finite length.

\subsection{Tolerance to variations in the interaction parameters}\label{app_robust_dev}

We describe departures from the optimized parameters of Tables~\ref{tab_fock_params} and \ref{tab_noon_params} by writing $\mathbf x=\mathbf x^{(0)}+\bm\xi$, where $\mathbf x$ comprises the parameters $\ln|\beta_m|$, $\chi_m$, and $\theta_m$, while $\mathbf x^{(0)}$ contains their optimized values. We use $\ln|\beta_m|$ rather than $|\beta_m|$ because the phase-matched field decays outside the guide approximately as $\ee^{-b/\zeta}$, with the length $\zeta=v\gamma/\omega_0$ (Appendix~\ref{app_length}), so that $\ln|\beta_m|=-b_m/\zeta+{\rm const}$, where $b_m$ is the electron-waveguide separation in interaction region $m$. According to Eq.~(\ref{eq_Ub}), the Ramsey phase depends on the optical phase accumulated between regions $m$ and $m+1$ and on the electron propagation time. For a uniform connecting waveguide of length $L_m$ and propagation constant (optical wave vector) $k_{\rm d}$, we write $\chi_m=k_{\rm d}L_m-\omega_0d_{m,m+1}/v+{\rm const}$, where the last term accounts for additional optical phases associated with the interaction regions and connecting elements. The propagation length also sets $\theta_m=2\pi d_{m,m+1}/z_T$. A variation in $d_{m,m+1}$ generally modifies both $\theta_m$ and $\chi_m$. In examining the tolerance to variations in $\theta_m$ alone, we assume that the accompanying variation in $\chi_m$ is compensated by adjusting the optical phase (see Appendix~\ref{app_distances}). Every parameter is thus linear in lengths of the device, so that Gaussian errors of these lengths give Gaussian deviations $\xi_j$. We take the deviations $\xi_j$ of one kind of parameter, in all the interaction regions or free propagations of the device, as independent Gaussian variables of root-mean-square value $\sigma$, keep the other parameters at their design values, and average the probability $P_N(\mathbf x)=|A_N(0)|^2$ of Eq.~(\ref{eq_An}) over the deviations,
\begin{align}\label{eq_rob_avg}
\langle P_N\rangle=\int d\bm\xi\;p_\sigma(\bm\xi)\,P_N(\mathbf x^{(0)}+\bm\xi),\qquad p_\sigma(\bm\xi)=\prod_j\frac{\ee^{-\xi_j^2/2\sigma^2}}{\sqrt{2\pi}\,\sigma},
\end{align}
where $j$ runs over the varied parameters. For the NOON state, we replace $P_N$ in Eq.~(\ref{eq_rob_avg}) by the maximum fidelity $F_{\rm max}$ of Eq.~(\ref{eq_Fnoon}), calculated upon introducing departures from the optimized parameters of both waveguides. Here, we assume that the relative phase between the two designated NOON-state components can be readjusted for each configuration by introducing a suitable optical phase shift in either waveguide.

\begin{figure*}[tbp] \centering\includegraphics[width=\textwidth]{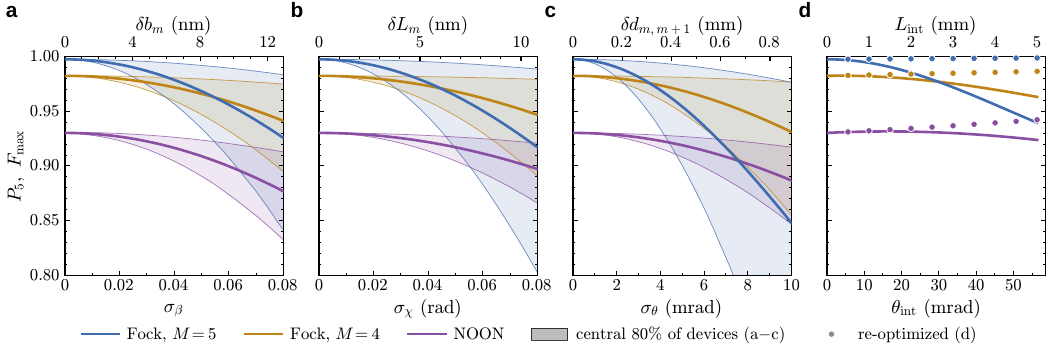}
\caption{\textbf{Tolerance to variations in the interaction parameters and finite interaction lengths.}
\textbf{a--c},~Five-photon generation probability $P_5$ for the configurations of Table~\ref{tab_fock_params} with $M=5$ (blue) and $M=4$ (gold), and maximum fidelity $F_{\rm max}$ with respect to the five-photon NOON state for the configuration of Table~\ref{tab_noon_params} (purple), upon introducing independent Gaussian deviations from the optimized parameters. We vary the logarithms of the coupling strengths, $|\beta_m|\to|\beta_m|\ee^{\xi_m}$ (\textbf{a}), the Ramsey phases $\chi_m$ (\textbf{b}), and the dispersive phases $\theta_m$ (\textbf{c}), with respective standard deviations $\sigma_\beta$, $\sigma_\chi$, and $\sigma_\theta$, while retaining the optimized values of the remaining parameters. Solid curves show the averages over $4\times10^3$ configurations [Eq.~(\ref{eq_rob_avg})], while shaded regions span the interval between the 10th and 90th percentiles. For the NOON state, we assume readjustment of the relative phase between the two guided modes for each configuration.
\textbf{d},~$P_5$ and $F_{\rm max}$ upon including electron dispersion within interaction regions of finite length $\Lint$ [Eqs.~(\ref{eq_rec_An}) and (\ref{eq_rec_F})], as a function of $\theta_{\rm int}=2\pi\Lint/z_T$. We retain the optimized parameters of Tables~\ref{tab_fock_params} and \ref{tab_noon_params} in the solid curves and re-optimize them for each interaction length in the symbols, taking $d_{m,m+1}$ to be the distance between the centers of consecutive interaction regions.
The upper horizontal axes in \textbf{a--c} give the corresponding standard deviations in the electron--waveguide separations $\delta b_m$, optical propagation lengths $\delta L_m$, and electron propagation distances $\delta d_{m,m+1}$ for 100\,keV electrons and 0.8\,eV photons. In \textbf{b}, we assume a phase velocity $v$ in the connecting waveguides, while in \textbf{c} we assume compensation of the accompanying variations in the Ramsey phases. The upper horizontal axis in \textbf{d} gives $\Lint$.}
\label{FigS_robust}
\end{figure*}

We evaluate Eq.~(\ref{eq_rob_avg}) by Monte Carlo sampling of $K=4\times10^3$ configurations around the optimized parameters of Tables~\ref{tab_fock_params} and \ref{tab_noon_params}, before rounding. For each type of parameter, we generate $K$ vectors $\mathbf z_k$ of independent standard normal variables and evaluate the scattering amplitudes for $\mathbf x=\mathbf x^{(0)}+\sigma\mathbf z_k$, retaining the same vectors for all values of $\sigma$. We allow the resulting coupling strengths to depart from the bounds imposed during optimization. The averages $\langle P_5\rangle$ and $\langle F_{\rm max}\rangle$ are then obtained from the corresponding values calculated using Eqs.~(\ref{eq_An}) and (\ref{eq_Fnoon}), and plotted in Fig.~\ref{FigS_robust}. In addition, the shaded regions in Fig.~\ref{FigS_robust} span the interval between the 10th and 90th percentiles. We characterize the tolerance to parameter variations by the value of $\sigma$ at which the average fidelity decreases by 0.01 relative to the optimized value.

The variations in the dimensionless parameters correspond to root-mean-square deviations $\delta b_m=\zeta\sigma_\beta$ in the electron--waveguide separations, $\delta L_m=\sigma_\chi/k_{\rm d}$ in the optical propagation lengths, and $\delta d_{m,m+1}=z_T\sigma_\theta/2\pi$ in the electron propagation distances, with $\zeta=162$\,nm and $z_T/2\pi=88.8$\,mm for 100\,keV electrons and $\hbar\omega_0=0.8$\,eV. For a connecting waveguide with phase velocity $v$, we have $1/k_{\rm d}=v/\omega_0=135$\,nm. For the designs of Tables~\ref{tab_fock_params} and \ref{tab_noon_params}, the tolerances lie in the ranges $0.029-0.039$ for $\ln|\beta_m|$ ($\delta b_m=4.7-6.3$\,nm), $0.027-0.043$\,rad for $\chi_m$ ($\delta L_m=3.7-5.9$\,nm), and $2.4-4.7$\,mrad for $\theta_m$ ($\delta d_{m,m+1}=0.21-0.42$\,mm) (Fig.~\ref{FigS_robust}a-c). For the configuration considered in Appendix~\ref{app_waveguide}, the corresponding characteristic lengths are $\zeta\approx108$\,nm, $z_T/2\pi\approx49.5$\,mm, and $v/\omega_0\approx83.4$\,nm, resulting in more stringent tolerances in the physical dimensions. These results suggest that the electron--waveguide separations need to be controlled with nanometer precision, while optical phase stabilization or tunable optical elements can be used to compensate for deviations in the propagation lengths.

\subsection{Effect of finite interaction lengths}\label{app_robust_recoil}

Equation~(\ref{eq_Ua}) neglects electron dispersion within each interaction region [assumption {\it (i)} of Appendix~\ref{app_assump}]. During propagation across a region of length $\Lint$, an electron component of energy offset $s$ acquires a dispersive phase $-\theta_{\rm int}s^2$, with $\theta_{\rm int}=2\pi\Lint/z_T$. We now retain this contribution to the evolution of the combined electron--photon state within the interaction region.

For a uniform, phase-matched region of length $\Lint$, the same for all regions (see main text), the integrand of Eq.~(\ref{eq_Ub}) is constant, so that each element of length $dz$ of the region contributes the fraction $dz/\Lint$ of the exponent of Eq.~(\ref{eq_Ua}). In addition, we keep the quadratic term of the electron dispersion, which contributes $-\ii(2\pi\,dz/z_T)\,\sh^2$ over the same length, as in the free propagations [Eq.~(\ref{eq_W})]. For a uniform interaction region, the generator of the combined evolution is independent of $z$, so that we can directly write
\begin{align}\label{eq_rec_U}
\Uh_{\rm int}(\beta_m)=\exp\big(\beta_m^*\bh\ahd-\beta_m\bhd\ah-\ii\theta_{\rm int}\sh^2\big),
\end{align}
which reduces to Eq.~(\ref{eq_Ua}) for $\theta_{\rm int}\to0$ and to the free propagation $\Wh(\theta_{\rm int})$ for $\beta_m\to0$.

As in Appendix~\ref{app_amplitudes}, we express the interaction operator in the basis of combined electron--photon states belonging to a subspace of fixed total energy. For an electron with the offset $s-n$ and $n$ photons in the guide, Eq.~(\ref{eq_b_action}) gives, for the three terms in the exponent of Eq.~(\ref{eq_rec_U}),
\begin{align}\nonumber
\bh\ahd\,|s-n\rangle\otimes|n\rangle&=\sqrt{n+1}\;|s-n-1\rangle\otimes|n+1\rangle,
\\\nonumber
\bhd\ah\,|s-n\rangle\otimes|n\rangle&=\sqrt{n}\;|s-n+1\rangle\otimes|n-1\rangle,
\\\nonumber
\sh^2\,|s-n\rangle\otimes|n\rangle&=(s-n)^2\,|s-n\rangle\otimes|n\rangle.
\end{align}
Each term thus maps the states $|s-n\rangle\otimes|n\rangle$, $n=0,1,2,\dots$, in which the electron energy loss relative to its incident energy is $n\hbar\omega_0$, onto states of the same form, and acts on the photon number as $\ahd$, $\ah$, and $(s-\nh)^2$ act on $|n\rangle$. The same holds for every power of the exponent, and hence for its exponential:
\begin{widetext}
\begin{align}\nonumber
\Uh_{\rm int}(\beta_m)\sum_nc_n\,|s-n\rangle\otimes|n\rangle&=\sum_n\big[\hat{\mathcal V}_m(s)\,\mathbf c\big]_n\,|s-n\rangle\otimes|n\rangle,
\\\nonumber
\hat{\mathcal V}_m(s)&=\exp\big[\beta_m^*\ahd-\beta_m\ah-\ii\theta_{\rm int}(s-\nh)^2\big],
\end{align}
where $\mathbf c$ contains the amplitudes $c_n$ of the combined electron--photon state. The operator $\hat{\mathcal V}_m(s)$ thus represents the evolution within the subspace of fixed total energy $\mathcal{E}_0+s\hbar\omega_0$, using the photon number to label its basis states. As in Eq.~(\ref{eq_U_product}), this representation does not imply coherence between different Fock components of the optical density matrix obtained upon tracing out a monochromatic electron. In addition, we move the coupling phase outside $\hat{\mathcal V}_m(s)$. With $\beta_m=|\beta_m|\ee^{\ii\varphi_m}$ and $\Rh(\varphi)=\ee^{\ii\varphi\nh}$, we have $\Rh(-\varphi_m)\,\ahd\,\Rh(\varphi_m)=\ee^{-\ii\varphi_m}\ahd$ and $\Rh(-\varphi_m)\,\ah\,\Rh(\varphi_m)=\ee^{\ii\varphi_m}\ah$, so that $\Rh(-\varphi_m)\,|\beta_m|(\ahd-\ah)\,\Rh(\varphi_m)=\beta_m^*\ahd-\beta_m\ah$, whereas $(s-\nh)^2$ commutes with $\Rh(\varphi_m)$. Since $\Rh(-\varphi)\,\ee^{\hat A}\,\Rh(\varphi)=\exp[\Rh(-\varphi)\,\hat A\,\Rh(\varphi)]$ for any operator $\hat A$, we obtain
\begin{align}\label{eq_rec_D}
\hat{\mathcal V}_m(s)=\Rh(-\varphi_m)\,\ee^{\hat X_m+\hat B}\,\Rh(\varphi_m),\qquad \hat X_m=|\beta_m|(\ahd-\ah),\qquad \hat B=-\ii\theta_{\rm int}(s-\nh)^2,
\end{align}
\end{widetext}
which generalizes $\Dh(\beta_m^*)=\Rh(-\varphi_m)\,\Dh(|\beta_m|)\,\Rh(\varphi_m)$ of Appendix~\ref{app_amplitudes}. Here, $\ee^{\hat X_m}=\Dh(|\beta_m|)$ represents the interaction in the nonrecoil approximation, while $\ee^{\hat B}$ accounts for electron dispersion over the length of the region. Equation~(\ref{eq_rec_D}) includes both effects simultaneously. In the limit of point regions, the phase factors contributed by the rotation operators $\Rh(\pm\varphi_m)$ can be absorbed into the propagation operators, thus yielding the Ramsey phases $\chi_m=\varphi_{m+1}-\varphi_m$ (Appendix~\ref{app_amplitudes}).

We denote by $\tilde\theta_m$ the phases of the free propagations between consecutive interaction regions. Following Appendix~\ref{app_amplitudes} with $\Dh(\beta_m^*)$ replaced by $\hat{\mathcal V}_m(s)$, an electron with offset $s$ leaves the device in the state $\sum_nA_n(s)\,|s-n\rangle\otimes|n\rangle$ [Eq.~(\ref{eq_joint})], now with
\begin{align}\label{eq_rec_An}
A_n(s)=\langle n|\hat{\mathcal V}_M(s)\,\ee^{-\ii\tilde\theta_{M-1}(s-\nh)^2}\cdots\hat{\mathcal V}_2(s)\,\ee^{-\ii\tilde\theta_1(s-\nh)^2}\,\hat{\mathcal V}_1(s)|0\rangle,
\end{align}
which generalizes Eq.~(\ref{eq_An_sum}). Tracing out a monochromatic electron of incident energy $\mathcal{E}_0$, we obtain $P_n=|A_n(0)|^2$.

For the two-waveguide configuration, interaction with the second waveguide is described by the same formalism, but with the incident energy offset replaced by $s-n_1$, where $n_1$ is the number of photons generated in the first waveguide (Appendix~\ref{app_seq}). Consequently, Eqs.~(\ref{eq_psi0_noon}) and (\ref{eq_Fnoon}) yield
\begin{align}\label{eq_rec_F}
F_{\rm max}=\frac12\Big[|A^{(1)}_0(0)|\,|A^{(2)}_N(0)|+|A^{(1)}_N(0)|\,|A^{(2)}_0(-N)|\Big]^2,
\end{align}
with the amplitudes of Eq.~(\ref{eq_rec_An}). Here, $A^{(2)}_0(-N)$ (in the second waveguide) is evaluated with $\hat{\mathcal V}^{(2)}_m(-N)$.

When the distances $d_{m,m+1}$ are measured between the centers of consecutive interaction regions of length $\Lint$, the intervening free electron propagation introduces the dispersive phases $\tilde\theta_m=\theta_m-\theta_{\rm int}$, with the condition $d_{m,m+1}\geq\Lint$ imposed to prevent the interaction regions from overlapping. To compare Eq.~(\ref{eq_rec_An}) with the results for point regions, we split the recoil phase of each region into two halves, one on each side of the displacement:
\begin{align}\label{eq_rec_split}
\ee^{\hat X_m+\hat B}\simeq\ee^{\hat B/2}\,\ee^{\hat X_m}\,\ee^{\hat B/2}.
\end{align}
By expanding both sides of Eq.~(\ref{eq_rec_split}) in powers of $\hat X_m$ and $\hat B$, we readily find that they reduce to $1+\hat X_m+\hat B+(1/2)(\hat X_m+\hat B)^2$ up to second order, so that the leading corrections in an expansion in powers of both operators contain the double commutators $[\hat X_m,[\hat X_m,\hat B]]\propto\theta_{\rm int}|\beta_m|^2$ and $[\hat B,[\hat B,\hat X_m]]\propto\theta_{\rm int}^2|\beta_m|$ and grow with the photon number and with the offset. Neglecting these terms, we can thus describe the interaction region as a point region placed at its center and preceded and followed by free electron propagation over half of the interaction length. In Eq.~(\ref{eq_rec_An}), we can combine the dispersive phases associated with free propagation $m$ and the two adjacent half regions, since all three are functions of $\nh$, such that
\begin{align}\nonumber
\ee^{\hat B/2}\,\ee^{-\ii\tilde\theta_m(s-\nh)^2}\,\ee^{\hat B/2}=\ee^{-\ii(\tilde\theta_m+\theta_{\rm int})(s-\nh)^2}=\ee^{-\ii\theta_m(s-\nh)^2},
\end{align}
which is the free propagation between the point regions. Equation~(\ref{eq_rec_An}) thus becomes $\langle n|\ee^{\hat B/2}\,\Oh(s)\,\ee^{\hat B/2}|0\rangle$, with $\Oh(s)$ defined in Eq.~(\ref{eq_An_sum}). The rightmost operator $\ee^{\hat B/2}$ contributes an overall phase upon acting on the photonic vacuum state, whereas the leftmost one introduces a photon-number-dependent phase in each Fock component $|n\rangle$, so that, within the approximation of Eq.~(\ref{eq_rec_split}), the probabilities $P_n$ and the maximum NOON-state fidelity are those obtained by neglecting electron dispersion within the interaction regions. For the two-waveguide configuration, we define the gap $d_{\rm g}$ as the distance between the facing edges of the last interaction region of the first waveguide and the first interaction region of the second waveguide. Within the approximation of Eq.~(\ref{eq_rec_split}), the effective dispersive phase between these regions is thus $\thg+\theta_{\rm int}$. For monochromatic incident electrons, this contribution can be compensated by adjusting the relative phase between the two guided modes, so that it does not affect $F_{\rm max}$. Within the approximation of Eq.~(\ref{eq_rec_split}), the optimized dispersive phases $\theta_m$ therefore account for propagation between the centers of consecutive interaction regions, including the two adjacent half regions. Measuring the distances $d_{m,m+1}$ between the facing edges instead would introduce an additional dispersive phase $\theta_{\rm int}$ between consecutive displacements.

For the configurations considered in Tables~\ref{tab_fock_params} and \ref{tab_noon_params}, with the distances measured between the centers of the interaction regions, $P_5$ decreases by 0.01 for $\Lint=1.8$\,mm ($M=5$) and 3.5\,mm ($M=4$), whereas $F_{\rm max}$ changes by less than 0.007 up to $\Lint=5$\,mm (Fig.~\ref{FigS_robust}d). With all the parameters re-optimized for the regions of Eq.~(\ref{eq_rec_D}), maximizing the same quantities as for the designs (Appendix~\ref{app_numerics}), $P_5$ and $F_{\rm max}$ lie above the values for point regions at all the lengths considered (markers in Fig.~\ref{FigS_robust}d). These results indicate that electron dispersion within the interaction regions does not pose a severe limitation over the range of lengths considered, particularly when it is incorporated into the optimization. These results rely on the single-mode description discussed in Appendix~\ref{app_length}. For extended waveguides supporting a continuum of modes, the effect of electron recoil on the spectral distribution of the generated light also needs to be considered, along with the spectral overlap of the optical modes sampled at consecutive interaction regions (see Appendix~\ref{app_mm}).

For the grazing trajectories considered in Appendix~\ref{app_waveguide}, the longitudinal coupling envelope is approximately Gaussian rather than uniform. The effect of electron dispersion within these regions can be evaluated by retaining the spatial dependence of the interaction term in Eq.~(\ref{eq_Ua}) and combining it with the electron propagation operator over successive infinitesimal propagation distances.

\section{Electron--light coupling and quantum-state generation in dielectric waveguides}\label{app_waveguide}

\begin{figure*}[tbp] \centering\includegraphics[width=\textwidth]{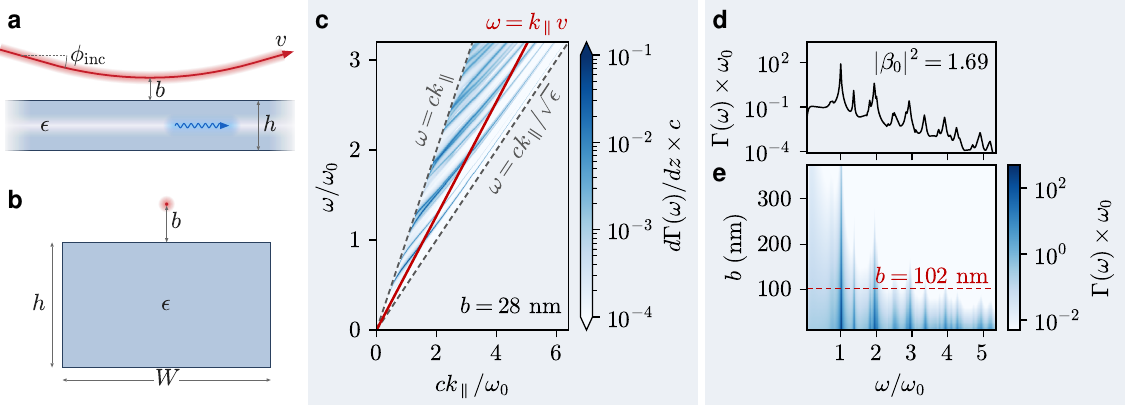}
\caption{\textbf{Electron--light coupling strengths and mode selectivity for grazing electron trajectories.}
\textbf{a},~Side view of an electron incident at a grazing angle $\phi_{\rm inc}$ on a dielectric waveguide of height $h$ and relative permittivity $\eps$. A static electric field normal to the top surface of the waveguide deflects the electron, resulting in a minimum electron--waveguide separation $b$. The electron moves with a velocity $v$, generating light that propagates along the waveguide (blue).
\textbf{b},~Cross section of the waveguide, indicating its width $W$ and height $h$, as well as the electron position (red dot) at the point of closest approach.
\textbf{c},~Dispersion relations of the guided branches, as revealed by the electron energy-loss probability per unit angular frequency and unit path length, calculated for electrons moving parallel to the waveguide at a separation $b=28$\,nm and with velocities in the range $0.50\leq v/c\leq0.995$. Dashed lines indicate the light lines in vacuum and in the bulk dielectric. The red line corresponds to 150\,keV electrons ($v\approx0.634\,c$), for which phase matching to the dominant guided branch occurs at frequency $\omega_0$.
\textbf{d},~Electron energy-loss spectrum $\Gamma(\omega)$ for the grazing trajectory of Eq.~(\ref{eq_trajectory}) with a minimum electron--waveguide separation $b=102$\,nm, an applied static electric field $\EDC=147$\,kV/m, and an incidence angle $\phi_{\rm inc}=0.47$\,mrad, as obtained from Eq.~(\ref{eq_Gamma}) for 150\,keV electrons. Integration over the dominant peak yields a mean number of 1.69 photons emitted into the corresponding guided branch.
\textbf{e},~Dependence of the electron energy-loss spectrum on the minimum electron--waveguide separation $b$ for the remaining parameters as in \textbf{d}. The red dashed line indicates the separation considered in \textbf{d}.
Throughout this figure, we take $\eps=4$, $W=556$\,nm, $h=333$\,nm, and $\hbar\omega_0=1.5$\,eV. The loss spectra in \textbf{c--e} are calculated using a small imaginary part of the dielectric permittivity to resolve the contributions of different guided branches.}
\label{FigS_coupling}
\end{figure*}

We estimate the attainable electron--light coupling strengths and examine the selectivity of the interaction with different guided branches. We consider a self-standing dielectric waveguide of rectangular cross section, with width $W$, height $h$, and relative permittivity $\eps$, oriented along $z$ (Fig.~\ref{FigS_coupling}a,b). An electron incident at a grazing angle $\phi_{\rm inc}$ moves in the $xz$ plane ($y=0$) and is deflected by a static electric field of magnitude $\EDC$ directed toward the top surface of the waveguide \cite{paper455,PAV2026}. We take $x=0$ at this surface and $z=0$ at the point of closest approach, where $x=b$. In the limit $\phi_{\rm inc}\ll1$, we neglect variations in the longitudinal velocity $v$ and the Lorentz factor $\gamma=1/\sqrt{1-v^2/c^2}$. Assuming a uniform electric field and neglecting the image force, the electron follows a parabolic trajectory given by \cite{paper455}
\begin{align}\label{eq_trajectory}
\xe(z)=b+\frac{e\EDC z^2}{2\me\gamma v^2},
\end{align}
where $x_e(z)$ gives the electron--waveguide distance as a function of propagation distance $z$. For an electron entering the region of uniform static field at a height $x_{\rm i}$, the incidence angle and minimum separation are related through $x_{\rm i}-b=\me\gamma v^2\phi_{\rm inc}^2/(2e\EDC)$ in the small-angle approximation.

For an electron moving parallel to the waveguide at a distance $x$ from its top surface, we calculate the electron energy-loss probability per unit angular frequency and unit path length, $d\Gamma(x,\omega)/dz$, from the self-induced electric field acting on the electron \cite{paper149}. We use the boundary-element method for structures possessing translational invariance along $z$ \cite{paper040}, rounding the corners of the waveguide cross section with a radius $W/50$. We introduce a small imaginary part in the permittivity to resolve the guided branches as peaks of finite spectral width, while approximately preserving their integrated intensities \cite{paper455}. This numerical broadening is unrelated to the physical bandwidth of the emitted light, which is discussed in Appendix~\ref{app_length}.

By varying the velocity of an electron moving parallel to the waveguide, we map the dispersion relations of the guided branches (Fig.~\ref{FigS_coupling}c) \cite{paper455}. For a given electron velocity $v$, efficient coupling takes place at the intersections of the electron line $\omega=\kpar v$ with the guided branches, with the corresponding coupling strengths determined by the longitudinal electric field sampled by the electron. For the grazing trajectory of Eq.~(\ref{eq_trajectory}), we neglect the transverse velocity in the electron--light interaction and approximate the local energy-loss probability per unit path length by that of an electron moving parallel to the waveguide at the same separation \cite{paper455,PAV2026}. Integration along the trajectory then yields the approximate loss spectrum
\begin{align}\label{eq_Gamma}
\Gamma(\omega)=\int dz\,\frac{d\Gamma[\xe(z),\omega]}{dz}.
\end{align}
In the absence of material absorption, the energy loss associated with the guided branches accounts for the emission of photons into those branches. For a single interaction with initially unpopulated optical modes, the total number of photons emitted into branch $j$ follows a Poisson distribution within the nonrecoil approximation (Appendix~\ref{app_mm}). We thus obtain the mean number of photons emitted into that branch by integrating the corresponding peak in Fig.~\ref{FigS_coupling}d \cite{paper455,PAV2026},
\begin{align}\label{eq_beta_j}
|\beta_j|^2=\int_j d\omega\,\Gamma(\omega),
\end{align}
where the integral extends over the peak associated with branch $j$, with $j=0$ labeling the dominant lowest-energy branch. Here, $|\beta_j|^2$ accounts for the coupling to all optical modes belonging to branch $j$, rather than to an individual mode.

The coupling to the guided branches decreases with increasing electron--waveguide separation (Fig.~\ref{FigS_coupling}e). For frequencies within the peak associated with branch $j$, we approximate the dependence of $d\Gamma(x,\omega)/dz$ on the electron position by an exponential $\ee^{-2(x-b)/\lambda_{\perp,j}}$ relative to its value at $x=b$, where $\lambda_{\perp,j}$ is the characteristic decay length of the field amplitude, extracted from the dependence of the integrated peak intensity on $x$ \cite{paper455,PAV2026}. Inserting Eq.~(\ref{eq_trajectory}) into this exponential and evaluating the integral over $z$ in Eq.~(\ref{eq_Gamma}), we obtain
\begin{align}\label{eq_beta_Leff}
|\beta_j|^2=L^{\rm eff}_j\int_j d\omega\,\frac{d\Gamma(b,\omega)}{dz},
\end{align}
with the effective interaction length \cite{paper455}
\begin{align}\nonumber
L^{\rm eff}_j=\sqrt{\frac{\pi\me\gamma v^2\lambda_{\perp,j}}{e\EDC}}.
\end{align}
The resulting mean number of photons emitted into branch $j$ is thus the same as for an electron moving parallel to the waveguide over a distance $L^{\rm eff}_j$ at a separation $b$. Within the above approximation, the coupling strength scales as $|\beta_j|\propto\EDC^{-1/4}\ee^{-b/\lambda_{\perp,j}}$. The coupling strengths can be controlled through both the minimum electron--waveguide separation $b$ and the effective interaction length, the latter depending on the applied static electric field.

For 150\,keV electrons and a nondispersive dielectric of relative permittivity $\eps=4$, we use the scale invariance of Maxwell's equations to place the phase-matching frequency of the dominant guided branch at $\hbar\omega_0=1.5$\,eV by choosing $W=556$\,nm and $h=333$\,nm. For a minimum electron--waveguide separation $b=102$\,nm and an applied field $\EDC=147$\,kV/m, we obtain a coupling strength $|\beta_0|=1.3$. The electron trajectory is characterized by an incidence angle $\phi_{\rm inc}=0.47$\,mrad, while the dominant branch has a characteristic field decay length $\lambda_{\perp,0}=100$\,nm and a corresponding effective interaction length $L^{\rm eff}_0=0.75$\,mm. The resulting mean number of photons emitted into this branch (1.69) accounts for 88.5\% of the photons emitted into all resolved guided branches.

The above estimates rely on the nonrecoil approximation. For 150\,keV electrons and 1.5\,eV photons, an electron component of energy offset $|s|=5$ accumulates a dispersive phase of one radian over a propagation distance of 2.0\,mm, which is larger than the effective interaction length $L^{\rm eff}_0=0.75$\,mm. The effect of electron dispersion within interaction regions of finite length can be accounted for by generalizing the formalism of Appendix~\ref{app_robust_recoil} to the longitudinal field profile sampled by the electron along the trajectory of Eq.~(\ref{eq_trajectory}).

We stress that the coupling strengths obtained in this Appendix account for the integrated photon yield in each guided branch. The applicability of the single-mode description further requires suppression of the remaining branches, adequate spectral overlap of the optical modes sampled at consecutive interaction regions, and sufficiently small correlations between the optical frequencies and the final electron energy (Appendices~\ref{app_length} and \ref{app_mm}).

\subsection{Effect of optical mode overlap and coupling to undesired guided branches}\label{app_branches}

The configurations of Figs.~\ref{Fig2} and \ref{Fig3} are optimized for an electron that interacts with a single optical mode. In the waveguide considered in this Appendix, the electron also emits into other guided branches. Here, we quantify the effect of this residual coupling on the generation of five-photon Fock and NOON states by 150\,keV electrons with $\hbar\omega_0=1.5$\,eV, and we reoptimize the configurations accordingly. We retain the dominant branch ($j=0$) and the five branches $j=1$--5 whose group velocities can be extracted from Fig.~\ref{FigS_coupling}c. The light in branch 0 constitutes the designated optical mode, while the emission of photons into branches $j\ge1$ reduces the fidelity with respect to the designated state. Therefore, we calculate the probability and fidelity of the designated states in branch 0 with all other branches in their vacuum state. Light emitted into a branch $j\ge1$ in one interaction region propagates along the waveguide and can be reabsorbed in subsequent regions, or stimulate further emission there, only to the extent that it overlaps, both in time and in phase, with the optical modes sampled by the electron in those regions. We assume the propagation times of the electron and the light of branch 0 to be matched, for example, by introducing suitable connecting waveguides or electron-optics elements, while preserving the spectral profile of the light, so that all regions sample the same optical mode of this branch. The other branches propagate with different group velocities, so that their light reaches subsequent regions delayed with respect to the electron, and with phases that are not controlled when the Ramsey phases of branch 0 are adjusted. We consider three different approximations for the overlap between the optical modes of each branch sampled in different interaction regions, while maintaining the same coupling strengths and designated optical states [Eq.~(\ref{eq_br_Gram})].
\begin{itemize}
\item[{\it (L)}] {\it Loss channels associated with orthogonal optical modes in undesired branches.}---The light emitted into branches $j\ge1$ does not overlap with the modes sampled in subsequent interaction regions. Each region then interacts with initially unpopulated modes of these branches, and the light emitted into them does not participate in subsequent interactions. Emission into these modes reduces the probability of generating the designated state. The fidelity is the single-mode value multiplied by the probability that no photon is emitted into them [Eq.~(\ref{eq_br_PL})]. 
\item[{\it (GV)}] {\it Mode overlaps determined by optical group velocities.}---The overlaps are calculated from the delays accumulated by the light of each branch with respect to the electron and from the durations of the emitted light pulses [see Eq.~(\ref{eq_br_Gamma}) below]. The Ramsey phases of branches $j\ge1$ are taken as independent random variables uniformly distributed in $[0,2\pi)$. 
\item[{\it (C)}] {\it Coherent return by perfect mode overlap in all branches.}--The electron interacts with the same optical mode of each guided branch at all interaction regions, as in the multimode description of Appendix~\ref{app_mm}, and the Ramsey phases of branches $j\ge1$ are optimized together with the remaining parameters. This model requires matched group delays and control of the phases of all branches, and it provides an idealized scenario with independently controllable optical phases and perfect mode overlap in all branches.
\end{itemize}
We optimize the configurations in models L and C, and we evaluate all configurations in the three models.

\begin{table*}[t]
\caption{Guided branches retained in Appendix~\ref{app_branches} for the waveguide of Fig.~\ref{FigS_coupling} and 150\,keV electrons. We list the photon energies $\hbar\omega_j$ and their ratios to $\hbar\omega_0=1.5$\,eV, the decay lengths $\lambda_{\perp,j}$ of the field amplitude, the mean numbers of emitted photons $|\beta_j^{\rm ref}|^2$ at the minimum separation $b_{\rm ref}=102.33$\,nm with $\EDC=146.7$\,kV/m, the exponents $r_j$ of Eq.~(\ref{eq_br_law}), the group velocities $v_{{\rm g},j}$, the durations $\Delta t_j$ of the emitted pulses [Eq.~(\ref{eq_br_g}); i.e., the widths of the amplitude envelopes $\propto\exp\{-t^2/(2\Delta t_j^2)\}$], and the propagation distances $d_j$ over which the overlap of branch $j$ with the mode sampled in the subsequent interaction region decreases to $1/\ee$ [Eq.~(\ref{eq_br_overlap})].}
\label{tab_br_branches}
\begin{ruledtabular}
\begin{tabular}{ccccccccc}
$j$ & $\hbar\omega_j$ (eV) & $\omega_j/\omega_0$ & $\lambda_{\perp,j}$ (nm) & $|\beta_j^{\rm ref}|^2$ & $r_j$ & $v_{{\rm g},j}/c$ & $\Delta t_j$ (ps) & $d_j$ (mm)\\
\hline
0 & 1.5000 & 1      & 99.61 & 1.690   & 1     & 0.428 & 1.076 & --    \\
1 & 2.9115 & 1.9410 & 53.71 & 0.1511  & 1.855 & 0.414 & 0.876 & 9.45  \\
2 & 2.0429 & 1.3619 & 58.04 & 0.03608 & 1.716 & 0.418 & 0.880 & 14.36 \\
3 & 4.3794 & 2.9196 & 35.88 & 0.01400 & 2.776 & 0.410 & 0.735 & 6.21  \\
4 & 2.7185 & 1.8123 & 38.62 & 0.00823 & 2.579 & 0.420 & 0.710 & 13.81 \\
5 & 3.7882 & 2.5255 & 34.65 & 0.00593 & 2.875 & 0.406 & 0.743 & 5.10  \\
\end{tabular}
\end{ruledtabular}
\end{table*}

Table~\ref{tab_br_branches} lists the parameters of the retained branches. The photon energies $\hbar\omega_j$, the field decay lengths $\lambda_{\perp,j}$, the group velocities $v_{{\rm g},j}=d\omega_j/d\kpar$, and the mean numbers of photons $|\beta_j^{\rm ref}|^2$ emitted into each branch at the minimum separation $b_{\rm ref}=102.33$\,nm [Eq.~(\ref{eq_beta_j})] correspond to the configuration of Fig.~\ref{FigS_coupling}d ($\EDC=146.7$\,kV/m, $\phi_{\rm inc}=0.47$\,mrad, and $|\beta_0^{\rm ref}|=1.3$). For 150\,keV electrons ($v=0.6343\,c$, $\gamma=1.2935$) and $\hbar\omega_0=1.5$\,eV, the Talbot distance [Eq.~(\ref{eq_theta})] is $z_T=311.10$\,mm, so that $d_{m,m+1}=49.51\,{\rm mm}\times\theta_m$.

As discussed in the main text, we adjust the coupling strengths through the minimum electron--waveguide separations $b_m$ while retaining the same applied field $\EDC$, so that all interaction regions share the same longitudinal coupling profile. According to Eq.~(\ref{eq_beta_Leff}), $|\beta_j|\propto\ee^{-b/\lambda_{\perp,j}}$ for fixed $\EDC$, and therefore
\begin{widetext}
\begin{align}\label{eq_br_law}
|\beta_{m,j}|=|\beta_j^{\rm ref}|\,\ee^{-(b_m-b_{\rm ref})/\lambda_{\perp,j}}=|\beta_j^{\rm ref}|\bigg(\frac{|\beta_{m,0}|}{|\beta_0^{\rm ref}|}\bigg)^{r_j},\qquad r_j=\frac{\lambda_{\perp,0}}{\lambda_{\perp,j}},\qquad b_m=b_{\rm ref}+\lambda_{\perp,0}\ln\frac{|\beta_0^{\rm ref}|}{|\beta_{m,0}|},
\end{align}
\end{widetext}
where $|\beta_{m,j}|^2$ is the mean number of photons emitted into branch $j$ upon interaction in region $m$ alone with initially unpopulated modes. Each region is thus characterized by the single parameter $|\beta_{m,0}|$, which plays the role of $|\beta_m|$ in the main text. We denote by
\begin{align}\label{eq_br_mu}
\mu_m=\sum_{j=1}^{5}|\beta_{m,j}|^2,
\end{align}
the mean number of photons emitted into branches 1--5 upon interaction in region $m$ alone with initially unpopulated optical modes. We further define $\mu=\sum_m\mu_m$, which coincides with the mean number of photons generated in these branches after all interactions in model L, but not generally in models GV and C.

Each branch $j$ comprises a continuum of guided modes, with annihilation operators $\ah_{j,k}$ and frequencies $\omega_{j,k}$ within its phase-matching bandwidth [Eq.~(\ref{eq_bandwidth})] around the frequency $\omega_j$ at which $\kpar(\omega_j)=\omega_j/v$, and with coupling coefficients $\beta_{m,j,k}$ given by Eq.~(\ref{eq_mm_Ub}). We adopt the following assumptions:
\begin{itemize}
\item[{\it (a)}] We retain the frequency dependence of the optical coupling coefficients and propagation phases within each branch, but approximate the electron energy loss per photon by $\hbar\omega_j$. Specifically, we replace the electron ladder operators of Eq.~(\ref{eq_mm_b}) by $\bh_{j,k}\to\bh_j$. This approximation enables us to examine the effect of optical mode overlap on photon statistics while neglecting correlations between the electron energy and the optical frequencies within each branch.
\item[{\it (b)}] The field amplitude of branch $j$ decays as $\ee^{-(x-b)/\lambda_{\perp,j}}$ away from the top surface of the waveguide, and the electron follows the trajectory of Eq.~(\ref{eq_trajectory}) with the same $\EDC$ in all interaction regions.
\item[{\it (c)}] Within the bandwidth, the dispersion relation of branch $j$ is approximately linear, $\kpar(\omega)\simeq\omega_j/v+(\omega-\omega_j)/v_{{\rm g},j}$, while the transverse field profile and the density of modes are constant.
\item[{\it (d)}] The connecting waveguides and electron-optics elements
are taken to compensate for the group delay of branch 0 relative to the electron. To estimate the residual delays of the remaining branches without specifying the detailed geometry of these elements,
we further assume that the ratios of the optical propagation times of the different branches remain the same as in the interaction waveguide. Thus, for propagation between regions $m$ and $m+1$, the optical group delay of branch $j$ is taken to be $T_m^{\rm e}(v_{{\rm g},0}/v_{{\rm g},j})$, with $T_m^{\rm e}=d_{m,m+1}/v$ for the configurations considered here.
\end{itemize}
Under assumption {\it (a)}, we can describe the interaction in each region in terms of one normalized optical wavepacket per guided branch \cite{HEK2023,RW2020}, so that the interaction operator of Eq.~(\ref{eq_mm_Ua}) becomes
\begin{widetext}
\begin{align}\label{eq_br_U}
\Uh_m=\prod_{j}\exp\Big[|\beta_{m,j}|\big(\bh_j\hat A^\dagger_{m,j}-\bhd_j\hat A_{m,j}\big)\Big],\qquad
\hat A_{m,j}=\frac{1}{|\beta_{m,j}|}\sum_k\beta_{m,j,k}\,\ah_{j,k},\qquad |\beta_{m,j}|^2=\sum_k|\beta_{m,j,k}|^2,
\end{align}
\end{widetext}
where $\hat A_{m,j}$ annihilates a photon in the normalized optical wavepacket of branch $j$ sampled by the electron in region $m$ (see also Ref. \cite{HEK2023}), with $[\hat A_{m,j},\hat A^\dagger_{m,j}]=1$, and $|\beta_{m,j}|^2$ is the integrated photon yield of Eq.~(\ref{eq_beta_j}). Optical operators of different branches commute, and so do all electron operators $\bh_j$ and $\bhd_{j'}$ [Eq.~(\ref{eq_mm_b})]. The modes sampled in different regions are generally neither identical nor orthogonal, and the evolution of branch $j$ is determined by the overlap matrix
\begin{align}\label{eq_br_Gram}
\mathcal G^{(j)}_{mm'}=\big[\hat A_{m,j},\hat A^\dagger_{m',j}\big]=\frac{\sum_k\beta_{m,j,k}\,\beta^*_{m',j,k}}{|\beta_{m,j}|\,|\beta_{m',j}|},
\end{align}
which satisfies $\mathcal G^{(j)}_{mm}=1$ and, by the Cauchy--Schwarz inequality, $|\mathcal G^{(j)}_{mm'}|\le1$, with equality only if the coefficients $\beta_{m,j,k}$ and $\beta_{m',j,k}$ are proportional to each other. The matrix $\mathcal G^{(j)}$ is Hermitian and positive semidefinite, as follows directly from its definition as a Gram matrix. Since $\mathcal G^{(j)}_{mm'}=\langle{\rm vac}|\hat A_{m,j}\hat A^\dagger_{m',j}|{\rm vac}\rangle$, where $|{\rm vac}\rangle$ denotes the optical vacuum, it represents the overlap between the mode of branch $j$ sampled in region $m$ and a photon emitted into that branch in region $m'$. It determines the amplitude with which a photon emitted in region $m'$ is reabsorbed, or stimulates further emission, in region $m$ [see Eq.~(\ref{eq_br_rules}) below], and the three models differ only in this matrix: for $j\ge1$, model L assumes orthogonal modes, $\mathcal G^{(j)}_{mm'}=\delta_{mm'}$, model C assumes identical modes, $|\mathcal G^{(j)}_{mm'}|=1$, and model GV uses Eq.~(\ref{eq_br_Gamma}) (see below).

We now calculate $\mathcal G^{(j)}_{mm'}$ under assumptions {\it (b)}--{\it (d)}. In the plane $y=0$ of the electron trajectory, we write the longitudinal field of mode $k$ of branch $j$ as $\Ec_{z,j,k}=\Ec_{\perp,j,k}(x)\,\ee^{\ii\kpar(\omega_{j,k})Z}$, where $Z$ is the coordinate along the waveguide and $\Ec_{\perp,j,k}(x)$ is the transverse profile. Within region $m$, the waveguide runs parallel to the electron path. We denote by $z_m$ and $Z_m$ the positions of the point of closest approach along the electron path and along the waveguide, respectively, so that $Z=Z_m+(z-z_m)$ inside the region. According to Eq.~(\ref{eq_trajectory}), the electron passes at a height $\xe(z)=b_m+(z-z_m)^2/2R$ above the surface, with $R=\me\gamma v^2/e\EDC=1.813$\,m. Since $\Ec_{\perp,j,k}(x)=\Ec_{\perp,j,k}(b_m)\,\ee^{-(x-b_m)/\lambda_{\perp,j}}$ by assumption {\it (b)}, the field along the trajectory is
\begin{align}\label{eq_br_field}
\Ec_{z,j,k}\big(\xe(z),z\big)=\Ec_{\perp,j,k}(b_m)\;\ee^{-(z-z_m)^2/2R\lambda_{\perp,j}}\;\ee^{\ii\kpar(\omega_{j,k})[Z_m+(z-z_m)]},
\end{align}
where $\Ec_{\perp,j,k}(b_m)\propto\ee^{-b_m/\lambda_{\perp,j}}$ is the field at the point of closest approach. The electron thus samples the field through a Gaussian envelope of width $\sqrt{R\lambda_{\perp,j}}$ centered at this point. 

We insert Eq.~(\ref{eq_br_field}) into Eq.~(\ref{eq_mm_Ub}) and use $u=z-z_m$ as the integration variable, yielding
\begin{widetext}
\begin{align}\nonumber
\beta_{m,j,k}=\frac{e\,\Ec_{\perp,j,k}(b_m)}{\hbar\omega_{j,k}}\;\ee^{\ii\varphi_{m,j}(\omega_{j,k})}\int du\;\ee^{-u^2/2R\lambda_{\perp,j}}\;\ee^{\ii[\kpar(\omega_{j,k})-\omega_{j,k}/v]\,u},\qquad
\varphi_{m,j}(\omega)=\Phi_{m,j}(\omega)-\omega t_m,
\end{align}
where $\Phi_{m,j}(\omega)$ is the optical phase accumulated from a common reference point along the waveguide to the point of closest electron--waveguide approach in interaction region $m$, while $\omega t_m$ accounts for the phase associated with electron propagation, with $t_m$ denoting the central electron arrival time, which is equal to $z_m/v$ for straight trajectories. Here, $\varphi_{m,j}(\omega)$ is the phase of the field at the point of closest approach when the electron passes this point. By assumption {\it (c)}, the phase mismatch in the integrand is $\kpar(\omega)-\omega/v=-\Delta\kappa(\omega)$, with $\Delta\kappa(\omega)=(\omega-\omega_j)(1/v-1/v_{{\rm g},j})$ [cf.\ Eq.~(\ref{eq_mismatch})]. Neglecting the truncation of the parabolic trajectory at the boundaries of the region of static field, we extend the integration over $u$ to the entire real axis. The Gaussian integral $\int du\,\ee^{-u^2/(2a)}\,\ee^{-\ii\Delta\kappa u}=\sqrt{2\pi a}\,\ee^{-a\Delta\kappa^2/2}$, with $a=R\lambda_{\perp,j}$, then gives
\begin{align}\label{eq_br_beta}
\beta_{m,j,k}=\frac{e}{\hbar\omega_j}\sqrt{2\pi R\lambda_{\perp,j}}\;\Ec_{\perp,j}(b_m)\,f_j(\omega_{j,k})\;\ee^{\ii\varphi_{m,j}(\omega_{j,k})},\qquad f_j(\omega)=\ee^{-(\omega-\omega_j)^2\Delta t_j^2/2},
\end{align}
\end{widetext}
with
\begin{align}\label{eq_br_g}
\Delta t_j=\sqrt{R\lambda_{\perp,j}}\;\bigg|\frac{1}{v_{{\rm g},j}}-\frac1v\bigg|,
\end{align}
where we have neglected the variation of $\omega_{j,k}$ and $\Ec_{\perp,j,k}$ over the bandwidth in the prefactor [assumption {\it (c)}]. The prefactor depends on the interaction region only through $b_m$, while the spectral envelope $f_j(\omega)$ is the same in all regions because $R$ and $\lambda_{\perp,j}$ are independent of $m$. In contrast, the phase $\varphi_{m,j}(\omega)$ accounts for the relative propagation phases of the electron and the light.

The spectral intensity $|f_j(\omega)|^2$ has a standard deviation $\sigma_{\omega,j}=1/(\sqrt2\,\Delta t_j)$ and a full width at half maximum $\Delta\omega_{{\rm FWHM},j}=2\sqrt{\ln2}/\Delta t_j$. For branch 0, we obtain $\hbar\Delta\omega_{{\rm FWHM},0}\approx1.02$\,meV.

We insert Eq.~(\ref{eq_br_beta}) into Eq.~(\ref{eq_br_Gram}) and replace the sum over modes by an integral over frequency with the constant density of modes of assumption {\it (c)}. Since $\Ec_{\perp,j}(b_m)/\Ec_{\perp,j}(b_{m'})=\ee^{-(b_m-b_{m'})/\lambda_{\perp,j}}$ is real and positive, the prefactors cancel against the normalization, and we obtain
\begin{align}\label{eq_br_Gram_avg}
\mathcal G^{(j)}_{mm'}=\frac{\int d\omega\;f_j^2(\omega)\;\ee^{\ii[\varphi_{m,j}(\omega)-\varphi_{m',j}(\omega)]}}{\int d\omega\;f_j^2(\omega)}.
\end{align}
To evaluate this integral, we consider $m>m'$. The point of closest approach of interaction region $m$ lies a distance $Z_m-Z_{m'}=\sum_{l=m'}^{m-1}L_l$ further along the waveguide and a distance $z_m-z_{m'}=\sum_{l=m'}^{m-1}d_{l,l+1}$ further along the electron path, where $L_l$ is the effective length of waveguide between the points of closest approach of regions $l$ and $l+1$ [assumption {\it (d)}]. Expanding $\kpar(\omega)\simeq\kpar(\omega_j)+(\omega-\omega_j)/v_{{\rm g},j}$ [assumption {\it (c)}], the phase difference becomes
\begin{align}\label{eq_br_phase}
\varphi_{m,j}(\omega)-\varphi_{m',j}(\omega)\simeq\sum_{l=m'}^{m-1}\chi_{l,j}+(\omega-\omega_j)\tau^{(j)}_{mm'}.
\end{align}
The first term does not depend on frequency. Including the additional optical phases associated with the interaction regions and connecting elements, it is the sum of the Ramsey phases of branches $j$, given by $\chi_{l,j}=\kpar(\omega_j)L_l-\omega_jd_{l,l+1}/v+{\rm constant}$ for propagation between regions $l$ and $l+1$, as in Appendix~\ref{app_robust_dev}.
The second term is proportional to the delay
\begin{align}\label{eq_br_tau}
\tau^{(j)}_{mm'}=
\sum_{l=m'}^{m-1}\left(t^{\rm opt}_{l,j}-\frac{d_{l,l+1}}{v}\right)
=\frac1v\left(\frac{v_{{\rm g},0}}{v_{{\rm g},j}}-1\right)\sum_{l=m'}^{m-1}d_{l,l+1},
\end{align}
that is, the time by which a pulse of branch $j$ emitted in region $m'$ reaches region $m$ after the electron. Here, $t^{\rm opt}_{l,j}$ denotes the optical group delay of branch $j$ between regions $l$ and $l+1$, while the second equality follows from assumption {\it (d)}. Inserting Eq.~(\ref{eq_br_phase}) into Eq.~(\ref{eq_br_Gram_avg}) and using the Gaussian average $\int d\omega\,f_j^2(\omega)\,\ee^{\ii(\omega-\omega_j)\tau}\big/\!\int d\omega\,f_j^2(\omega)=\ee^{-\tau^2/4\Delta t_j^2}$, we finally obtain, for $m>m'$,
\begin{align}\label{eq_br_Gamma}
\mathcal G^{(j)}_{mm'}=\exp\bigg(\ii\sum_{l=m'}^{m-1}\chi_{l,j}\bigg)\exp\Bigg[-\frac{\big(\tau^{(j)}_{mm'}\big)^2}{4\Delta t_j^2}\Bigg],
\end{align}
together with $\mathcal G^{(j)}_{m'm}=\mathcal G^{(j)*}_{mm'}$. The modulus of $\mathcal G^{(j)}_{mm'}$ is the overlap of two identical Gaussian pulses of duration $\Delta t_j$ separated by the delay $\tau^{(j)}_{mm'}$. Its phase is the Ramsey phase of branch $j$ accumulated between the two regions.

For the designated branch, assumption {\it (d)} gives $\tau^{(0)}_{mm'}=0$, and therefore $|\mathcal G^{(0)}_{mm'}|=1$. By the equality condition of the Cauchy--Schwarz inequality, the coefficients $\beta_{m,0,k}$ of different interaction regions are then proportional to each other, and $\hat A_{m,0}=\ee^{\ii\sum_{l<m}\chi_{l,0}}\hat A_{1,0}$. All regions thus sample the same mode of branch 0, with the Ramsey phases $\chi_{m,0}\equiv\chi_m$ of the main text. For $j\ge1$, the group velocities in Table~\ref{tab_br_branches} are all smaller than $v_{{\rm g},0}$. The delay accumulated by the light of these branches relative to the electron thus increases along the successive propagation sections, and $|\mathcal G^{(j)}_{mm'}|$ decreases with the distance between the regions. Inserting $L_l=(v_{{\rm g},0}/v)\,d_{l,l+1}$ into Eq.~(\ref{eq_br_tau}), we find
\begin{align}\label{eq_br_overlap}
\big|\mathcal G^{(j)}_{mm'}\big|=\exp\Bigg[-\bigg(\frac{1}{d_j}\sum_{l=m'}^{m-1}d_{l,l+1}\bigg)^2\Bigg],\qquad
d_j=\frac{2v\Delta t_j}{|v_{{\rm g},0}/v_{{\rm g},j}-1|},
\end{align}
so that the overlap between consecutive interaction regions, $|\mathcal G^{(j)}_{m+1,m}|=\ee^{-(d_{m,m+1}/d_j)^2}$, decreases to $1/\ee$ over the propagation distance $d_j$.

For a monochromatic electron of energy offset $s_0$ [Eq.~(\ref{eq_s_states})] and initially empty optical modes, the combined state after the last interaction region is $|\Psi\rangle=\Sh\big(|s_0\rangle\otimes|{\rm vac}\rangle\big)$, with $\Sh$ given by Eq.~(\ref{eq_S}) and the interaction operators of Eq.~(\ref{eq_br_U}). For a pure designated optical state $|T\rangle$, the fidelity of the optical density matrix $\rhol={\rm Tr}_{\rm e}\{|\Psi\rangle\langle\Psi|\}$ is
\begin{align}\label{eq_br_fid}
F=\langle T|\rhol|T\rangle=\big\|(\hat 1_{\rm e}\otimes\langle T|)\,|\Psi\rangle\big\|^2,
\end{align}
where $(\hat 1_{\rm e}\otimes\langle T|)|\Psi\rangle$ is an unnormalized electron state. For Fock states, the designated state is $|T\rangle=(\hat A^\dagger_{1,0})^N|{\rm vac}\rangle/\sqrt{N!}$, which contains $N$ photons in the mode of branch 0 sampled by all regions, and all other modes, including those of branches $j\ge1$, are empty. Every photon emitted into branches $j\ge1$ must then have been reabsorbed, so that energy conservation leaves the electron in $|s_0-N\rangle$. We thus have $(\hat 1_{\rm e}\otimes\langle T|)|\Psi\rangle=\mathcal A_N(s_0)\,|s_0-N\rangle$, and the fidelity, equal to the probability of the designated configuration, is $|\mathcal A_N(s_0)|^2$. For incident electrons of kinetic energy $\mathcal{E}_0$ ($s_0=0$), we denote this probability by $P_N=|\mathcal A_N(0)|^2$, which corresponds to $P^{(0)}_N$ in Eq.~(\ref{eq_mm_PNj}) rather than to the total $N$-photon probability of Eq.~(\ref{eq_mm_PN}). 

Since $\bh_j$ is unitary [Eq.~(\ref{eq_mm_b})] and $[\hat A_{m,j},\hat A^\dagger_{m,j}]=1$, the Baker--Campbell--Hausdorff formula gives, for each region $m$ and branch $j$,
\begin{align}\label{eq_br_normal}
\exp\Big[|\beta_{m,j}|\big(\bh_j\hat A^\dagger_{m,j}-\bhd_j\hat A_{m,j}\big)\Big]=\ee^{-|\beta_{m,j}|^2/2}\;\ee^{|\beta_{m,j}|\,\bh_j\hat A^\dagger_{m,j}}\;\ee^{-|\beta_{m,j}|\,\bhd_j\hat A_{m,j}}.
\end{align}
We expand the state of branches $j\ge1$ in the monomials $|\mathbf c\rangle=\prod_{j\ge1}\prod_{m'}(\hat A^\dagger_{m',j})^{c_{j,m'}}|{\rm vac}\rangle$, where the integers $c_{j,m'}$ count the photons of branch $j$ created in region $m'$. These states are neither normalized nor, in general, orthogonal. The commutation relations of Eq.~(\ref{eq_br_Gram}) and $\hat A_{m,j}|{\rm vac}\rangle=0$ yield the exact rules
\begin{align}\label{eq_br_rules}
\hat A_{m,j}|\mathbf c\rangle=\sum_{m'}c_{j,m'}\,\mathcal G^{(j)}_{mm'}\,|\mathbf c-\mathbf e_{j,m'}\rangle,\qquad
\hat A^\dagger_{m,j}|\mathbf c\rangle=|\mathbf c+\mathbf e_{j,m}\rangle,
\end{align}
where $\mathbf e_{j,m'}$ increases $c_{j,m'}$ by one. Before interaction in region $m$, the state only contains excitations associated with the creation operators $\hat A^\dagger_{m',j}$ of previous regions ($m'<m$). Since $\bh_j$ lowers the electron energy offset by $\omega_j/\omega_0$, the combined state remains of the form
\begin{widetext}
\begin{align}\label{eq_br_state}
|\Psi\rangle=\sum_{\mathbf c}\sum_{n\ge0}\Psi_{\mathbf c}(n)\,|s_0-\mathcal N_{\mathbf c,n}\rangle\otimes|n\rangle_0\otimes|\mathbf c\rangle,\qquad
\mathcal N_{\mathbf c,n}=n+\sum_{j\ge1}\sum_{m'}\frac{\omega_j}{\omega_0}\,c_{j,m'},
\end{align}
\end{widetext}
where $n$ is the number of photons in branch 0 and $\mathcal N_{\mathbf c,n}$ is the emitted energy in units of $\hbar\omega_0$. After moving the coupling phases of branch 0 into the propagation operators (Appendix~\ref{app_amplitudes}), interaction region $m$ transforms the coefficients $\Psi_{\mathbf c}(n)$ through the displacement $\Dh(|\beta_{m,0}|)$ acting on $n$ and through the operators of Eq.~(\ref{eq_br_normal}) acting on $\mathbf c$ according to Eq.~(\ref{eq_br_rules}). All these operators commute, so that their order is immaterial. Propagation between regions $m$ and $m+1$ multiplies each coefficient by $\exp[-\ii\theta_m(s_0-\mathcal N_{\mathbf c,n})^2+\ii\chi_{m,0}\,n]$ [Eq.~(\ref{eq_W})]. Since $\langle{\rm vac}|\mathbf c\rangle=\delta_{\mathbf c,\mathbf 0}$, the amplitude after the last region is
\begin{align}\label{eq_br_amp}
\mathcal A_N(s_0)=\ee^{-\ii N\sum_{m=1}^{M-1}\chi_{m,0}}\,\Psi_{\mathbf 0}(N)
\end{align}
up to a global phase.

If the light emitted into branches $j\ge1$ does not overlap with the modes sampled in subsequent interaction regions (model L), then $\mathcal G^{(j)}_{mm'}=\delta_{mm'}$ for $j\ge1$, and photons created in these branches are never reabsorbed. Only the terms of Eq.~(\ref{eq_br_normal}) without photon creation contribute to $\Psi_{\mathbf 0}(n)$, so that each region and branch introduces a factor $\ee^{-|\beta_{m,j}|^2/2}$, while branch 0 evolves as the single mode of Appendix~\ref{app_ladder}. We thus obtain
\begin{align}\label{eq_br_PL}
P_N^{\rm L}=\ee^{-\mu}\,|A_N(0)|^2,
\end{align}
where $A_N(0)$ is given by Eq.~(\ref{eq_An}) with $|\beta_m|\to|\beta_{m,0}|$ and $\chi_m\to\chi_{m,0}$, and $\mu=\sum_m\mu_m$ [Eq.~(\ref{eq_br_mu})]. Equation~(\ref{eq_br_PL}) is thus the product of the single-mode probability and the Poisson probability that no photon is emitted into branches $j\ge1$.

If $|\mathcal G^{(j)}_{mm'}|=1$ for all $j$ (model C), we have $\hat A_{m,j}=\ee^{\ii\sum_{l<m}\chi_{l,j}}\hat A_{1,j}$, that is, all regions interact with the same mode of each branch, with coupling phases $\varphi_{m,j}=\varphi_{1,j}+\sum_{l<m}\chi_{l,j}$. This is the multimode description of Appendix~\ref{app_mm} with one mode per branch, and $|\mathcal A_N(0)|^2$ reduces to Eq.~(\ref{eq_mm_PNj}) for the designated branch, $P_N^{\rm C}=|A_{N{\bf e}_0}(0)|^2$, with the amplitudes of Eqs.~(\ref{eq_mm_An_kerr}) and (\ref{eq_mm_Kerr}). The Ramsey phases $\chi_{m,j}$ of branches $j\ge1$ depend on the optical path between regions on the scale of the corresponding wavelengths. We treat them as free parameters, so that model C provides an idealized scenario with independently controllable optical phases and perfect mode overlap in all branches.

With the matrix of Eq.~(\ref{eq_br_Gamma}) (model GV), we evaluate $P_N^{\rm GV}=|\Psi_{\mathbf 0}(N)|^2$ through Eqs.~(\ref{eq_br_normal})--(\ref{eq_br_amp}). The phases $\chi_{m,j}$ of branches $j\ge1$ are not controlled when the Ramsey phases $\chi_{m,0}$ of branch 0 are adjusted, and we take them as independent random variables uniformly distributed in $[0,2\pi)$. We average the resulting probabilities over $10^3$ realizations. According to Eq.~(\ref{eq_br_overlap}), model GV approaches model L for propagation distances much longer than $d_j$, and model C with random phases for much shorter distances.

For NOON states, we consider two identical waveguides, each supporting branches $j=0$--5, in the sequential two-waveguide configuration of Fig.~\ref{Fig3}. The second stage does not affect the first waveguide, so that the projection onto the vacuum of its branches $j\ge1$ can be performed at the end of the first stage. Following Appendix~\ref{app_mm_noon}, for $s_0=0$ the two designated components leave the electron in the same state $|-N\rangle$, with amplitudes
\begin{widetext}
\begin{align}\nonumber
\psi_0(N,0)=\mathcal A^{(1)}_{N}(0)\,\ee^{-\ii\thg N^2}\,\mathcal A^{(2)}_{0}(-N),\qquad
\psi_0(0,N)=\mathcal A^{(1)}_{0}(0)\,\mathcal A^{(2)}_{N}(0),
\end{align}
where $\mathcal A^{(\nu)}_n(s)$ is the amplitude of $n$ photons in branch 0 of waveguide $\nu$, with all its branches $j\ge1$ empty, for an electron entering stage $\nu$ with energy offset $s$, calculated as described above. Maximizing Eq.~(\ref{eq_br_fid}) over the relative phase $\varphi$ of the designated state
\begin{align}\nonumber
|T\rangle=\frac{1}{\sqrt{2N!}}\left[(\hat A^{(1)\dagger}_{1,0})^N+\ee^{\ii\varphi}(\hat A^{(2)\dagger}_{1,0})^N\right]|{\rm vac}\rangle,
\end{align}
where $\hat A^{(\nu)\dagger}_{1,0}$ creates a photon in the designated mode of waveguide $\nu$ and $|{\rm vac}\rangle$ denotes the vacuum of all optical modes, we obtain
\begin{align}\label{eq_br_Fnoon}
F_{\rm max}=\frac12\big[|\psi_0(N,0)|+|\psi_0(0,N)|\big]^2,\qquad \Delta=|\psi_0(N,0)|^2-|\psi_0(0,N)|^2,
\end{align}
\end{widetext}
which reduce to Eq.~(\ref{eq_Fnoon}) in the absence of branches $j\ge1$. In model L, $F^{\rm L}=\ee^{-\mu^{(1)}-\mu^{(2)}}F_{\rm max}$, where $F_{\rm max}$ is given by Eq.~(\ref{eq_Fnoon}) and $\mu^{(\nu)}$ is the value of $\mu$ for waveguide $\nu$. In model C, Eq.~(\ref{eq_br_Fnoon}) reduces to Eq.~(\ref{eq_mm_Fnoonj}) for $j=0$. As in Appendix~\ref{app_numerics}, the dispersive phase $\thg$ of the gap between the waveguides does not affect $F_{\rm max}$.

\begin{table*}[t]
\caption{Probability $P_5$ of five photons in branch 0 with branches 1--5 empty (Fock states) and fidelity $F_{\rm max}$ with the five-photon NOON state in branch 0 of both waveguides with branches 1--5 empty (NOON states, $M_1=M_2=4$), for 150\,keV electrons and $\hbar\omega_0=1.5$\,eV. We consider the configurations of Tables~\ref{tab_fock_params} and \ref{tab_noon_params} and those optimized in models L and C (Tables~\ref{tab_br_fock} and \ref{tab_br_noon}), evaluated in the absence of branches 1--5 (single mode, as in the main text) and in models L, GV, and C. For model GV, we average $P_5$ and $F_{\rm max}$ over $10^3$ realizations of the random phases $\chi_{m,j}$ ($j\ge1$), allowing for readjustment of the relative NOON-state phase for each realization. For model C, the phases $\chi_{m,j}$ ($j\ge1$) are optimized for each configuration. The last column gives the total mean number $\mu$ of photons emitted into branches 1--5 by the individual interaction regions [Eq.~(\ref{eq_br_mu}), $\mu^{(1)}+\mu^{(2)}$ for NOON states]. Bold values correspond to the quantity optimized in each case. In all cases, $|\Delta|\le0.007$ for the NOON states (mean values in model GV).}
\label{tab_br_results}
\begin{ruledtabular}
\begin{tabular}{lccccc}
Configuration & Single mode & Model L & Model GV & Model C & $\mu$\\
\hline
\multicolumn{6}{l}{Five-photon Fock state, $M=4$}\\
Table~\ref{tab_fock_params} & {\bf 0.9825} & 0.6150 & 0.615 & 0.7948 & 0.469\\
Optimized in model L & 0.9207 & {\bf 0.7414} & 0.745 & 0.9013 & 0.217\\
Optimized in model C & 0.9609 & 0.6007 & 0.624 & {\bf 0.9502} & 0.470\\[3pt]
\multicolumn{6}{l}{Five-photon Fock state, $M=5$}\\
Table~\ref{tab_fock_params} & {\bf 0.9976} & 0.6336 & 0.635 & 0.8966 & 0.454\\
Optimized in model L & 0.9736 & {\bf 0.8769} & 0.879 & 0.9646 & 0.105\\
Optimized in model C & 0.9940 & 0.6820 & 0.696 & {\bf 0.9918} & 0.377\\[3pt]
\multicolumn{6}{l}{Five-photon NOON state, $M_1=M_2=4$}\\
Table~\ref{tab_noon_params} & {\bf 0.9303} & 0.4623 & 0.463 & 0.5907 & 0.699\\
Optimized in model L & 0.8052 & {\bf 0.6488} & 0.649 & 0.7404 & 0.216\\
Optimized in model C & 0.9006 & 0.5734 & 0.573 & {\bf 0.8427} & 0.451\\
\end{tabular}
\end{ruledtabular}
\end{table*}

In models L and C, we maximize $P_5$ for Fock states with $M=4$ and 5 interaction regions, and $J=F_{\rm max}-w\Delta^2$ with $w=10$ for NOON states with $M_1=M_2=4$, following the procedure of Appendix~\ref{app_numerics}. The parameters are the coupling strengths $0.1\leq|\beta_{m,0}|\leq1.5$, which determine all $|\beta_{m,j}|$ and the separations $b_m=88$--358\,nm through Eq.~(\ref{eq_br_law}), the dispersive phases $\theta_m$, and the Ramsey phases $\chi_{m,0}$, as well as $\chi_{m,j}$ ($j=1$--5) in model C. This amounts to 10, 13, and 20 parameters in model L, and to 25, 33, and 50 parameters in model C, for Fock states with $M=4$ and 5 and for NOON states, respectively. We restrict the propagation distances $d_{m,m+1}=\theta_mz_T/2\pi$ to 1.7--100\,mm for Fock states and to 1.7--350\,mm for NOON states, where $1.7\,{\rm mm}\simeq2R\phi_{\rm inc}$ is the length of the electron path in the region of the static field. For each case, we perform local optimizations with analytical gradients from 512 quasi-random initial configurations and from additional ones, including the configurations of Tables~\ref{tab_fock_params} and \ref{tab_noon_params}, and refine the best results. We verify convergence with respect to the maximum photon numbers retained in each guided branch and, in model GV, the truncation of the nonorthogonal optical basis. In model L, we use the transformation $\theta_m\to\theta_m-\pi$, $\chi_{m,0}\to\chi_{m,0}-\pi$ (Appendix~\ref{app_numerics}) to report the shortest equivalent propagation distances. This equivalence does not hold in models GV and C: because the photon energies of branches $j\geq1$ are not multiples of $\hbar\omega_0$, longer propagation distances yield different cross-Kerr phases (Appendix~\ref{app_mm_amplitudes}) and, in model GV, different delays. The values of models GV and C in Table~\ref{tab_br_results} refer to the reported distances.

Table~\ref{tab_br_results} summarizes the results. For the configurations of Tables~\ref{tab_fock_params} and \ref{tab_noon_params}, model L reduces $P_5$ from 0.983 and 0.998 to 0.615 and 0.634 for $M=4$ and 5, respectively, and $F_{\rm max}$ from 0.930 to 0.462, in accordance with the factor $\ee^{-\mu}$ for $\mu=0.45$--0.70 [see Eq.~(\ref{eq_br_PL})]. Reoptimization in model L favors weaker couplings, with separations $b_m=121$--294\,nm (Tables~\ref{tab_br_fock} and \ref{tab_br_noon}), thus reducing the emission of photons into branches $1-5$ at the expense of the fidelity attainable within the single-mode approximation. In model C, the optimized phases $\chi_{m,j}$ allow light emitted into branches 1--5 to be reabsorbed in subsequent interaction regions. Upon optimization of the configurations, we obtain $P_5=0.950$ and 0.992 for $M=4$ and 5, and $F_{\rm max}=0.843$, despite stronger couplings ($\mu=0.470$, 0.377, and 0.451). These values are obtained upon assuming that the electron repeatedly interacts with the same mode of each branch and that the corresponding Ramsey phases can be independently controlled $\chi_{m,j}$. With the phenomenological group-delay model based on the group velocities of Table~\ref{tab_br_branches} and random Ramsey phases (model GV), the same configurations yield mean values of 0.624, 0.696, and 0.573, below those of the model-L optima.

\begin{table*}[t]
\caption{Configurations optimized in models L and C (Appendix~\ref{app_branches}) for five-photon Fock states, using 150\,keV electrons and $\hbar\omega_0=1.5$\,eV. For each interaction region $m$, we list the coupling strength $|\beta_{m,0}|$ to branch 0, the corresponding minimum electron--waveguide separation $b_m$ [Eq.~(\ref{eq_br_law})], and the mean number $\mu_m$ of photons emitted into branches 1--5 in that region [Eq.~(\ref{eq_br_mu})]. For propagation between regions $m$ and $m+1$, we list the dispersive phase $\theta_m$, the Ramsey phase $\chi_{m,0}$ of branch 0, the distance $d_{m,m+1}=\theta_mz_T/2\pi$ between the centers of the regions, and, for model C, the Ramsey phases $\chi_{m,1},\dots,\chi_{m,5}$ of branches 1--5. Phases are expressed in radians. The probabilities are calculated using the optimized parameters prior to rounding.}
\label{tab_br_fock}
\begin{ruledtabular}
\begin{tabular}{cccccccc}
$m$ & $|\beta_{m,0}|$ & $b_m$ (nm) & $\mu_m$ & $\theta_m$ & $\chi_{m,0}$ & $d_{m,m+1}$ (mm) & $\chi_{m,1},\dots,\chi_{m,5}$\\
\hline
\multicolumn{8}{l}{Model L, $M=4$, $P_5^{\rm L}=0.7414$}\\
1 & 1.0744 & 121.3 & 0.1032 & 0.1057 & 0.1625 & 5.23 & \\
2 & 1.0771 & 121.1 & 0.1042 & 0.2196 & 0.7224 & 10.87 & \\
3 & 0.5614 & 186.0 & 0.0090 & 1.3880 & 1.2322 & 68.73 & \\
4 & 0.1947 & 291.5 & 0.0002 &  &  &  & \\[3pt]
\multicolumn{8}{l}{Model C, $M=4$, $P_5^{\rm C}=0.9502$}\\
1 & 1.3131 & 101.3 & 0.2240 & 0.0392 & 5.5139 & 1.94 & 3.64, 3.54, 3.96, 3.59, 3.81\\
2 & 1.3298 & 100.1 & 0.2353 & 0.2243 & 1.1182 & 11.10 & 2.78, 1.33, 0.06, 2.45, 4.93\\
3 & 0.5812 & 182.5 & 0.0103 & 1.3917 & 1.4623 & 68.91 & 3.44, 5.58, 5.41, 5.59, 3.76\\
4 & 0.1993 & 289.1 & 0.0002 &  &  &  & \\[3pt]
\multicolumn{8}{l}{Model L, $M=5$, $P_5^{\rm L}=0.8769$}\\
1 & 0.7963 & 151.1 & 0.0332 & 0.0343 & 0.0202 & 1.70 & \\
2 & 0.7968 & 151.1 & 0.0332 & 0.1166 & 0.2525 & 5.77 & \\
3 & 0.7904 & 151.9 & 0.0323 & 0.2030 & 0.6671 & 10.05 & \\
4 & 0.4959 & 198.3 & 0.0057 & 1.3996 & 1.5880 & 69.30 & \\
5 & 0.1907 & 293.5 & 0.0002 &  &  &  & \\[3pt]
\multicolumn{8}{l}{Model C, $M=5$, $P_5^{\rm C}=0.9918$}\\
1 & 1.1891 & 111.2 & 0.1524 & 0.0343 & 5.6332 & 1.70 & 3.68, 3.61, 3.82, 3.54, 3.70\\
2 & 1.2804 & 103.8 & 0.2030 & 0.0876 & 5.9685 & 4.34 & 5.98, 5.51, 0.59, 5.49, 0.04\\
3 & 0.6951 & 164.7 & 0.0199 & 0.3036 & 2.6843 & 15.03 & 4.52, 2.40, 3.52, 4.49, 1.60\\
4 & 0.3193 & 242.2 & 0.0011 & 1.3476 & 1.1404 & 66.72 & 0.92, 2.08, 4.29, 0.64, 3.03\\
5 & 0.1809 & 298.8 & 0.0001 &  &  &  & \\
\end{tabular}
\end{ruledtabular}
\end{table*}

\begin{table*}[t]
\caption{Configurations optimized in models L and C (Appendix~\ref{app_branches}) for the five-photon NOON state with $M_1=M_2=4$, for 150\,keV electrons and $\hbar\omega_0=1.5$\,eV, with the same quantities as in Table~\ref{tab_br_fock} for each waveguide $\nu=1,2$. For monochromatic incident electrons, the dispersive phase $\thg$ of the gap between the waveguides does not affect $F_{\rm max}$, and the relative phase of the two designated components can be adjusted through the phase of the couplings in the second waveguide, as in Table~\ref{tab_noon_params}. The fidelities are calculated using the optimized parameters prior to rounding.}
\label{tab_br_noon}
\begin{ruledtabular}
\begin{tabular}{ccccccccc}
$\nu$ & $m$ & $|\beta^{(\nu)}_{m,0}|$ & $b^{(\nu)}_m$ (nm) & $\mu^{(\nu)}_m$ & $\theta^{(\nu)}_m$ & $\chi^{(\nu)}_{m,0}$ & $d^{(\nu)}_{m,m+1}$ (mm) & $\chi^{(\nu)}_{m,1},\dots,\chi^{(\nu)}_{m,5}$\\
\hline
\multicolumn{9}{l}{Model L, $F^{\rm L}=0.6488$, $\Delta=-0.0039$}\\
1 & 1 & 0.8561 & 143.9 & 0.0436 & 1.2933 & 2.5808 & 64.03 & \\
 & 2 & 0.8068 & 149.8 & 0.0348 & 0.3684 & 2.3991 & 18.24 & \\
 & 3 & 0.5865 & 181.6 & 0.0106 & 0.4612 & 3.0045 & 22.83 & \\
 & 4 & 0.3521 & 232.4 & 0.0016 &  &  &  & \\[2pt]
2 & 1 & 0.7785 & 153.4 & 0.0305 & 0.3083 & 0.2219 & 15.26 & \\
 & 2 & 1.0036 & 128.1 & 0.0796 & 2.8095 & 1.8454 & 139.11 & \\
 & 3 & 0.6429 & 172.5 & 0.0149 & 1.0279 & 1.9154 & 50.90 & \\
 & 4 & 0.2507 & 266.3 & 0.0005 &  &  &  & \\[3pt]
\multicolumn{9}{l}{Model C, $F^{\rm C}=0.8427$, $\Delta=-0.0017$}\\
1 & 1 & 1.0680 & 121.9 & 0.1009 & 4.8516 & 2.6677 & 240.22 & 2.57, 0.38, 0.41, 5.32, 1.95\\
 & 2 & 1.0548 & 123.1 & 0.0962 & 3.5925 & 6.2783 & 177.88 & 4.79, 3.98, 2.77, 2.97, 5.50\\
 & 3 & 0.4142 & 216.3 & 0.0029 & 5.3457 & 5.1438 & 264.69 & 3.79, 3.71, 1.18, 4.54, 4.14\\
 & 4 & 0.2161 & 281.1 & 0.0003 &  &  &  & \\[2pt]
2 & 1 & 1.0491 & 123.7 & 0.0942 & 6.4887 & 0.0590 & 321.27 & 2.56, 1.66, 2.51, 3.74, 2.04\\
 & 2 & 1.1835 & 111.7 & 0.1497 & 0.2464 & 1.1858 & 12.20 & 2.26, 0.73, 5.85, 2.24, 4.65\\
 & 3 & 0.5253 & 192.6 & 0.0071 & 1.3512 & 0.7067 & 66.90 & 2.00, 2.87, 6.28, 4.57, 4.14\\
 & 4 & 0.2069 & 285.4 & 0.0002 &  &  &  & \\
\end{tabular}
\end{ruledtabular}
\end{table*}

From the above results, we conclude that the generation of the designated multiphoton states can be facilitated by minimizing the coupling to undesired guided branches and ensuring that the electron interacts repeatedly with the same mode of the dominant branch. The achievable fidelities further depend on the residual group delays and group-velocity dispersion of the dominant branch (Appendix~\ref{app_mode_overlap}), as well as on correlations between the optical frequencies and the final electron energy (Appendix~\ref{app_mm_light}), which are neglected in the present subsection.

\begin{figure*}[tbp] \centering\includegraphics[width=0.85\textwidth]{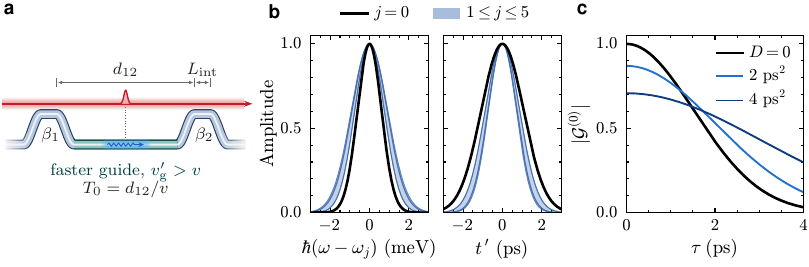}
\caption{\textbf{Group-delay matching and tolerance to optical dispersion.} \textbf{a},~Illustration of group-delay compensation between two electron--light interaction regions of length $\Lint$, characterized by coupling coefficients $\beta_1$ and $\beta_2$ and separated by a center-to-center distance $d_{12}$. The light of the designated branch ($j=0$), which travels slower than the electron within the interaction regions ($v_{{\rm g},0}<v$), propagates through a connecting waveguide with a larger group velocity ($v'_{\rm g}>v$) so that its propagation time between the regions matches that of the electron, $T_0=d_{12}/v$. Alternatively, matching of the propagation times can be achieved by introducing suitable delays and deflections in the electron optics (see main text). \textbf{b},~Normalized spectral amplitudes $f_j(\omega)$ [Eq.~(\ref{eq_br_beta})] and temporal amplitude envelopes $\ee^{-t'^2/2\Delta t_j^2}$ [Eq.~(\ref{eq_ov_pulse})] of the optical modes sampled by the electron in branch 0 (black curves) and branches 1--5 (shaded bands), calculated using the parameters of Table~\ref{tab_br_branches}. The spectral amplitudes are referred to the respective central frequencies $\omega_j$. \textbf{c},~Mode-overlap amplitude $|\mathcal G^{(0)}|$ between the optical modes of branch 0 sampled at two interaction regions as a function of their residual group delay $\tau$ for selected values of the accumulated group-delay dispersion $D$ [Eq.~(\ref{eq_ov_absGamma})], calculated for $\Delta t_0=1.076$\,ps.}
\label{FigS_overlap}
\end{figure*}

\subsection{Group-delay matching and tolerance to optical dispersion}\label{app_mode_overlap}

Within the central-frequency approximation of Appendix~\ref{app_branches}, the electron interacts in region $m$ with the optical mode of branch $j$ created by $\hat A^\dagger_{m,j}=|\beta_{m,j}|^{-1}\sum_k\beta^*_{m,j,k}\,\ahd_{j,k}$ [Eqs.~(\ref{eq_br_U}) and (\ref{eq_br_normal})], whose temporal profile is described by the single-photon amplitude
\begin{widetext}
\begin{align}\nonumber
u_{m,j}(x,Z,t)=\langle{\rm vac}|\hat E^{(+)}_{z,j}(x,Z,t)\,\hat A^\dagger_{m,j}|{\rm vac}\rangle=\frac{1}{|\beta_{m,j}|}\sum_k\beta^*_{m,j,k}\,\Ec_{z,j,k}(x,Z)\,\ee^{-\ii\omega_{j,k}t}.
\end{align}
\end{widetext}
Here, $\hat E^{(+)}_{z,j}(x,Z,t)=\sum_k\Ec_{z,j,k}(x,Z)\,\ah_{j,k}\,\ee^{-\ii\omega_{j,k}t}$ is the positive-frequency part of the longitudinal electric-field operator of branch $j$ [cf.\ Eq.~(\ref{eq_mm_H})], evolving under the free optical Hamiltonian, at a height $x$ above the waveguide and a position $Z$ along it. In the section of waveguide containing region $m$, the field of mode $k$ is $\Ec_{z,j,k}(x,Z)=\Ec_{\perp,j}(x)\,\ee^{\ii[\Phi_{m,j}(\omega_{j,k})+\kpar(\omega_{j,k})(Z-Z_m)]}$, with the optical phase $\Phi_{m,j}$ at the point of closest approach [cf.\ Eq.~(\ref{eq_br_field})] and a transverse profile independent of $k$ [assumption {\it (c)}]. Upon multiplication by the complex conjugate of Eq.~(\ref{eq_br_beta}), in which $\varphi_{m,j}(\omega)=\Phi_{m,j}(\omega)-\omega z_m/v$, the optical phase $\Phi_{m,j}$ cancels, and, replacing the sum over modes by an integral over frequency with the constant density of modes of assumption {\it (c)}, we obtain
\begin{align}\nonumber
u_{m,j}(x,Z,t)=K_{m,j}(x)\int d\omega\;f_j(\omega)\;\ee^{\ii[\kpar(\omega)(Z-Z_m)-\omega(t-t_m)]},
\end{align}
where $t_m=z_m/v$ is the time at which the electron passes the point of closest approach and $K_{m,j}(x)$ does not depend on frequency. With the linear dispersion relation $\kpar(\omega)=\kpar(\omega_j)+(\omega-\omega_j)/v_{{\rm g},j}$ [assumption {\it (c)}] and the retarded time $t'=t-t_m-(Z-Z_m)/v_{{\rm g},j}$, the Gaussian integral $\int d\omega\,\ee^{-(\omega-\omega_j)^2\Delta t_j^2/2-\ii(\omega-\omega_j)t'}=(\sqrt{2\pi}/\Delta t_j)\,\ee^{-t'^2/2\Delta t_j^2}$ yields
\begin{align}\label{eq_ov_pulse}
u_{m,j}(x,Z,t)=K_{m,j}(x)\,\frac{\sqrt{2\pi}}{\Delta t_j}\;\ee^{\ii[\kpar(\omega_j)(Z-Z_m)-\omega_j(t-t_m)]}\;\ee^{-t'^2/2\Delta t_j^2}.
\end{align}
The optical mode sampled by the electron thus has the profile of a transform-limited Gaussian pulse of carrier frequency $\omega_j$ and Gaussian amplitude width $\Delta t_j$ [Eq.~(\ref{eq_br_g})], which propagates with the group velocity $v_{{\rm g},j}$ and passes the point of closest approach together with the electron (Fig.~\ref{FigS_overlap}b). The corresponding temporal intensity has a standard deviation $\Delta t_j/\sqrt2$ and a full width at half maximum of $2\sqrt{\ln2}\,\Delta t_j$.

In the absence of group-delay compensation, the propagation of the light along a uniform waveguide between two interaction regions separated by a distance $d$ introduces a relative delay $\tau=d(1/v_{{\rm g},0}-1/v)$, because, according to Eq.~(\ref{eq_ov_pulse}), the pulse reaches the second region after the time $d/v_{{\rm g},0}$, whereas the electron needs $d/v$. Inserting this delay into Eq.~(\ref{eq_br_Gamma}), with $\Delta t_0$ given by Eq.~(\ref{eq_br_g}), the group velocities cancel, and we obtain
\begin{align}\nonumber
|\mathcal G^{(0)}_{21}|^2=
\exp\bigg\{-\frac{d^2}{2R\lambda_{\perp,0}}\bigg\},
\end{align}
which, with $\sqrt{2R\lambda_{\perp,0}}=0.60$\,mm, is already $\approx3\times10^{-4}$ for $d=1.7$\,mm, the shortest propagation distance considered in Appendix~\ref{app_branches}. Consequently, the modes sampled by the electron in spatially separated interaction regions of a uniform waveguide are nearly orthogonal for the propagation distances considered here. Phase matching within the interaction regions is thus insufficient to ensure successive interaction with the same optical mode.

In order for the electron to interact repeatedly with the same optical mode, the group delay accumulated by the light of the designated branch between the points of closest approach of regions $m$ and $m+1$ needs to match the electron propagation time $T_m^{\rm e}$. For a straight electron trajectory, $T_m^{\rm e}=d_{m,m+1}/v$ (Appendix~\ref{app_distances}). Since $v_{{\rm g},0}=0.428\,c<v=0.634\,c$ in the interaction waveguide, matching the propagation times for straight electron trajectories requires connecting guides in which the light travels faster than the electron, $v'_{\rm g}>v$ [Fig.~\ref{FigS_overlap}a]. Alternatively, the electron propagation time can be increased by introducing suitable delays and deflections through electrostatic or magnetic electron-optics elements \cite{TN1990,PCG2016}. For example, an electron following a trajectory of length $L_{\rm e}$ at constant speed $v$ and a uniform optical waveguide of length $L_{\rm opt}$ satisfy the synchronism condition for $L_{\rm e}/L_{\rm opt}=v/v_{{\rm g},0}\approx1.48$. To assess the tolerance of the configurations under consideration to departures from this condition, as well as to optical group-delay dispersion, we expand the optical phase difference between regions $m$ and $m'<m$ to second order around $\omega_j$,
\begin{widetext}
\begin{align}\nonumber
\Phi_{m,j}(\omega)-\Phi_{m',j}(\omega)=\Phi_{m,j}(\omega_j)-\Phi_{m',j}(\omega_j)+(\omega-\omega_j)\sum_{l=m'}^{m-1}t^{\rm opt}_{l,j}+\frac12(\omega-\omega_j)^2D+O\big((\omega-\omega_j)^3\big),
\end{align}
\end{widetext}
where $\sum_lt^{\rm opt}_{l,j}=\partial_\omega(\Phi_{m,j}-\Phi_{m',j})$ is the optical group delay [cf.\ Eq.~(\ref{eq_br_tau})] and $D=\partial^2_\omega(\Phi_{m,j}-\Phi_{m',j})$ is the group-delay dispersion accumulated between the points of closest approach, both evaluated at $\omega_j$. The electron contributes the phase $-\omega(t_m-t_{m'})$, which is linear in frequency, so that the phase difference entering Eq.~(\ref{eq_br_Gram_avg}) becomes
\begin{align}\label{eq_ov_phase}
\varphi_{m,j}(\omega)-\varphi_{m',j}(\omega)\simeq\sum_{l=m'}^{m-1}\chi_{l,j}+(\omega-\omega_j)\,\tau+\frac12(\omega-\omega_j)^2D,
\end{align}
where $\tau=\sum_l(t^{\rm opt}_{l,j}-T_l^e)$ (with $T_l^e=d_{l,l+1}/v$ for a straight electron trajectory) is the delay of the light with respect to the electron [Eq.~(\ref{eq_br_tau})], which vanishes for perfect group-delay matching (we omit the indices of $\tau$ and $D$). Inserting Eq.~(\ref{eq_ov_phase}) into Eq.~(\ref{eq_br_Gram_avg}), with $f_j^2(\omega)=\ee^{-(\omega-\omega_j)^2\Delta t_j^2}$ from Eq.~(\ref{eq_br_beta}), whose integral over frequency is $\sqrt\pi/\Delta t_j$, we find
\begin{align}\nonumber
\mathcal G^{(j)}_{mm'}=\exp\bigg(\ii\sum_{l=m'}^{m-1}\chi_{l,j}\bigg)\,\frac{\Delta t_j}{\sqrt\pi}\int dy\;\ee^{-ay^2+\ii\tau y},\qquad a=\Delta t_j^2-\frac{\ii D}{2},
\end{align}
with $y=\omega-\omega_j$. Completing the square [i.e., $-ay^2+\ii\tau y=-a(y-\ii\tau/2a)^2-\tau^2/4a$], the integral is $\sqrt{\pi/a}\;\ee^{-\tau^2/4a}$ for ${\rm Re}\{a\}>0$, where we take the principal value of the square root (i.e., the one with positive real part). Hence,
\begin{align}\label{eq_ov_Gamma_D}
\mathcal G^{(j)}_{mm'}=\exp\bigg(\ii\sum_{l=m'}^{m-1}\chi_{l,j}\bigg)\bigg(1-\frac{\ii D}{2\Delta t_j^2}\bigg)^{-1/2}\exp\bigg(-\frac{\tau^2}{4\Delta t_j^2-2\ii D}\bigg),
\end{align}
and, since $|1-\ii D/2\Delta t_j^2|=(1+D^2/4\Delta t_j^4)^{1/2}$ and ${\rm Re}\{1/(4\Delta t_j^2-2\ii D)\}=\Delta t_j^2/(4\Delta t_j^4+D^2)$,
\begin{align}\label{eq_ov_absGamma}
\big|\mathcal G^{(j)}_{mm'}\big|=\bigg(1+\frac{D^2}{4\Delta t_j^4}\bigg)^{-1/4}\exp\bigg(-\frac{\tau^2}{4\Delta t_j^2+D^2/\Delta t_j^2}\bigg),
\end{align}
which reduces to the modulus of Eq.~(\ref{eq_br_Gamma}) for $D=0$. For the designated branch, a mode-overlap amplitude $|\mathcal G^{(0)}_{m+1,m}|\geq0.99$ requires $|\tau|\leq0.22$\,ps for $D=0$ and $|D|\leq0.47$\,ps$^2$ for $\tau=0$ (Fig.~\ref{FigS_overlap}c). In configurations comprising several interaction regions, the accumulated values of $\tau$ and $D$ between nonconsecutive regions also need to be considered. Upon incorporating these quantities into the Gram matrices of Appendix~\ref{app_branches}, we can also assess their effect on the multiphoton-state fidelities.

In addition to reducing the mode overlap, group-delay dispersion modifies its phase relative to the Ramsey phase evaluated at the central frequency [Eq.~(\ref{eq_ov_Gamma_D})]. This phase can also be taken into account when optimizing the interaction parameters.

Incidentally, for straight electron trajectories, the length of the waveguide over which the light propagates at a velocity smaller than that of the electron can impose a lower bound on the separation between consecutive interaction regions. This constraint can be relaxed by resorting to electron-optics elements that increase the electron propagation time.


%

\end{document}